\documentclass[aps,prx,twocolumn,superscriptaddress,showpacs,floatfix,longbibliography]{revtex4-2}
\usepackage{amsmath}
\usepackage{amssymb}
\usepackage{graphics}
\usepackage{graphicx}
\usepackage{float}
\usepackage{braket}
\usepackage{subfigure}
\usepackage{color}
\usepackage{hyperref}
\usepackage{comment}

\usepackage[percent]{overpic}

\begin{document}
\title{Nonlocal measurement in snapshots diagnosing gapped/gapless topology in a 2D Rydberg array}
\author{Fu-Qiang Guo}
\affiliation{Department of Physics, School of Science and Research Center for Industries of the Future, Westlake University, Hangzhou 310030, China}
\affiliation{Institute of Natural Sciences, Westlake Institute for Advanced Study, Hangzhou 310024, China}

\author{Zenan Liu}
\email{liuzenan@scut.edu.cn}
\affiliation{Department of Physics, South China University of Technology, Guangzhou 510640, China}

\author{Hao Zhang}
\affiliation{Quantum Meta Key Computing Co., Ltd, Shanghai 200030, China}

\author{Chunhao Guo}
\affiliation{Department of Physics, School of Science and Research Center for Industries of the Future, Westlake University, Hangzhou 310030, China}
\affiliation{Institute of Natural Sciences, Westlake Institute for Advanced Study, Hangzhou 310024, China}

\author{Yanliang Guo}
\affiliation{Key Laboratory of Quantum State Construction and Manipulation (Ministry of Education), School of Physics, Renmin University of China, Beijing 100872, China}
\affiliation{Quantum Meta Key Computing Co., Ltd, Shanghai 200030, China}

\author{Yan-Cheng Wang}
\email{ycwangphys@buaa.edu.cn}
\affiliation{Hangzhou International Innovation Institute, Beihang University, Hangzhou 311115, China}
\affiliation{Tianmushan Laboratory, Hangzhou 311115, China}

\author{Xiao-Qiang Shao}
\email{xqshao@nenu.edu.cn}
\affiliation{Center for Quantum Sciences and School of Physics, Northeast Normal University, Changchun 130024, China}
\affiliation{Institute of Quantum Science and Technology, Yanbian University, Yanji 133002, China}

\author{Zheng Yan}
\email{zhengyan@westlake.edu.cn}
\affiliation{Department of Physics, School of Science and Research Center for Industries of the Future, Westlake University, Hangzhou 310030, China}
\affiliation{Institute of Natural Sciences, Westlake Institute for Advanced Study, Hangzhou 310024, China}
\affiliation{Quantum Meta Key Computing Co., Ltd, Shanghai 200030, China}

\begin{abstract}
Programmable Rydberg atom arrays provide a promising platform for realizing various topological phases. In this work, we study symmetry-protected topological signatures of a two-dimensional Su-Schrieffer-Heeger spin model in Rydberg arrays using the $U(1)$ disorder operator---a symmetry rotation applied to a spatial subregion. Using quantum Monte Carlo simulations, we contrast its scaling for two subregion cuts---one crossing strong bonds and one crossing weak bonds---across the dimerized phase, the N\'eel phase, and the $(2+1)$D $O(3)$ quantum critical point. 
In the gapped dimerized phase, the twist-angle dependence of the perimeter-law coefficient $a_1(\theta)$ exhibits a cusp at $\theta=\pi$ for subregion boundaries crossing strong bonds, while remaining smooth across weak bonds, signaling a gapped SPT phase. In the N\'eel phase, the disorder operator obeys a logarithmically enhanced perimeter law, with a smooth subleading linear-perimeter coefficient for both cuts.
At the $(2+1)$-dimensional $O(3)$ critical point, we find evidence for a gapless symmetry-protected topological state, in which the bulk is gapless while nontrivial boundary features persist. The suppressed logarithmic scaling along strong-bond cuts is consistent with an effective boundary Luttinger-liquid contribution coupled to the bulk critical modes. A sign-free seam quantum Monte Carlo scheme overcomes the exponential signal-to-noise barrier near $\theta=\pi$. 
These scaling signatures can be extracted through classical post-processing of spin-resolved snapshots, naturally matching the measurement capabilities of programmable Rydberg arrays. Our results provide an experimentally accessible route to probing strongly correlated topological phases and quantum criticality without full quantum state tomography.
\end{abstract}

\date{December 25, 2026}

\maketitle

\textit{Introduction.--}
A central question in the study of symmetry-protected topological (SPT) matter is how its anomalous boundary structure evolves when the bulk gap closes. Unlike conventional symmetry-breaking phases, SPT phases are characterized by nontrivial entanglement structures and symmetry-protected boundary degrees of freedom that cannot be identified through local order parameters~\cite{Pollmann2010Entanglement,Chen2013Symmetry,Else2014Classifying}. While the classification and physical properties of gapped SPT phases have been extensively explored~\cite{Chen2012Symmetry,Chen2013Symmetry,Senthil2015Symmetry,Pollmann2012Symmetry,Vishwanath2013Physics}, recent studies have extended this concept to gapless systems, where nontrivial boundary properties can persist even in the presence of gapless bulk excitations~\cite{Scaffidi2017Gapless,Parker2018Topological,Verresen2021Gapless,Thorngren2021Intrinsically,yu2026topological}. Such gapless SPT (gSPT) states---in which the bulk is gapless while symmetry-protected boundary anomalies persist---provide a particularly intriguing setting for investigating the interplay between topology and quantum criticality: the boundary degrees of freedom may couple to critical bulk fluctuations, making their identification and characterization a challenging problem. Developing experimentally accessible probes of these nonlocal properties is therefore an important step toward exploring topological quantum matter in programmable quantum simulators~\cite{Browaeys2020Many}.

Programmable Rydberg atom arrays offer a promising platform for this purpose, combining tunable interactions and lattice geometries~\cite{Daniel2016An,Manuel2016Atom,Kim2016In,Labuhn2016Tunable,Barredo2018Synthetic,Schymik2020Enhanced} with single-site-resolved measurements of many-body spin configurations~\cite{Ebadi2021Quantum,Scholl2021Quantum,Semeghini2021Probing}. Recent theoretical and experimental advances have demonstrated spin-exchange interactions mediated by dipolar and van der Waals (vdW) couplings, opening routes to realizing interacting quantum magnets in two-dimensional tweezer arrays~\cite{Whitlock2017Simulating,Chen2025Double,Scholl2022Microwave,Emperauger2025Benchmarking,Qiao2025Realization}. Together with demonstrations of one-dimensional SPT phases~\cite{Sylvain2019Observation,Yue2026Average}, these developments motivate the exploration of strongly correlated topological phases in higher-dimensional Rydberg systems. In particular, a two-dimensional Su-Schrieffer-Heeger (SSH) model has been proposed in Rydberg arrays, where earlier work addressed its single-particle band topology~\cite{Svendsen2025Topological}; the many-body SPT regime addressed here remains largely unexplored. A key challenge is thus to identify a nonlocal observable capable of diagnosing many-body topology through experimentally accessible measurements. The $U(1)$ disorder operator offers a promising route towards this goal. Defined as a symmetry rotation over a spatial subregion, its expectation value encodes the corresponding charge fluctuations and nonlocal correlations~\cite{Song2012Bipartite,Wang2021Scaling,Fradkin2017Disorder,Wang2022Scaling,Chen2022Topological,Jiang2023Many,Wang2024Distinguishing,Cai2025Universal,Cai2025Disorder,Wang2025Motzkin}. Its spatial scaling and twist-angle dependence can reveal both universal critical properties~\cite{Wu2021Universal,Wang2021Scaling,Wang2022Scaling,Liang2026Scaling,Wang2026KagomeDQC} and topological boundary signatures~\cite{Ma2025Measurement,Liu2024Measuring,Wang2026StrangeCorrelators,Zhou2022SubsystemSPT}. Importantly, because the $U(1)$ disorder operator is diagonal in the spin-$z$ basis, its expectation value can be reconstructed through classical post-processing of spin-resolved snapshots, without requiring full quantum state tomography.

In this work, we investigate the evolution of symmetry-protected topology across the phase diagram of a two-dimensional SSH spin model and propose its realization in programmable Rydberg arrays. Using quantum Monte Carlo (QMC) simulations, we employ the $U(1)$ disorder operator to establish a unified diagnosis of the gapped dimerized phase (SPT), the N\'eel phase, and the $(2+1)$-dimensional $O(3)$ quantum critical point (gSPT). In the gapped dimerized phase, we find a pronounced contrast between two subregion cuts: the perimeter-law coefficient exhibits a cusp at $\theta=\pi$ when the virtual boundary of the disorder operator crosses strong dimers, but remains smooth when the strong dimers are left intact. This nonanalytic response provides a direct signature of the nontrivial virtual boundary structure of the SPT phase. By contrast, the disorder operator exhibits a logarithmically enhanced perimeter law with smooth angular dependence for both cuts in the N\'eel phase. At the bulk quantum critical point, although the perimeter-law coefficient becomes smooth, the subleading logarithmic contribution retains a distinctive boundary-dependent angular response. For weak-bond cuts, its small-angle behavior is governed by the current central charge $C_J$ of the bulk criticality, whereas strong-bond cuts exhibit a pronounced suppression that is consistent with an effective boundary Luttinger-liquid contribution coupled to the critical bulk fluctuations, providing evidence for gapless symmetry-protected topology. Technically, because $|\langle X_M(\theta)\rangle|$ becomes exponentially small near $\theta=\pi$, we develop a sign-free spin-flip seam QMC scheme that rewrites $|\langle X_M(\pi)\rangle|$ as a ratio of sign-free partition functions evaluated along a staircase sequence of local updates, reducing an exponential sampling problem to polynomial cost $N\propto l^4/\varepsilon^2$, where $\varepsilon$ is the target statistical error. These results demonstrate that the spatial scaling and angular response of a snapshot-accessible disorder operator provide complementary probes of virtual-boundary topology and its evolution across a bulk quantum phase transition, opening a route toward studying strongly correlated topological phenomena in Rydberg quantum simulators.

\begin{figure}
	\centering
	\includegraphics[width=1.0\linewidth]{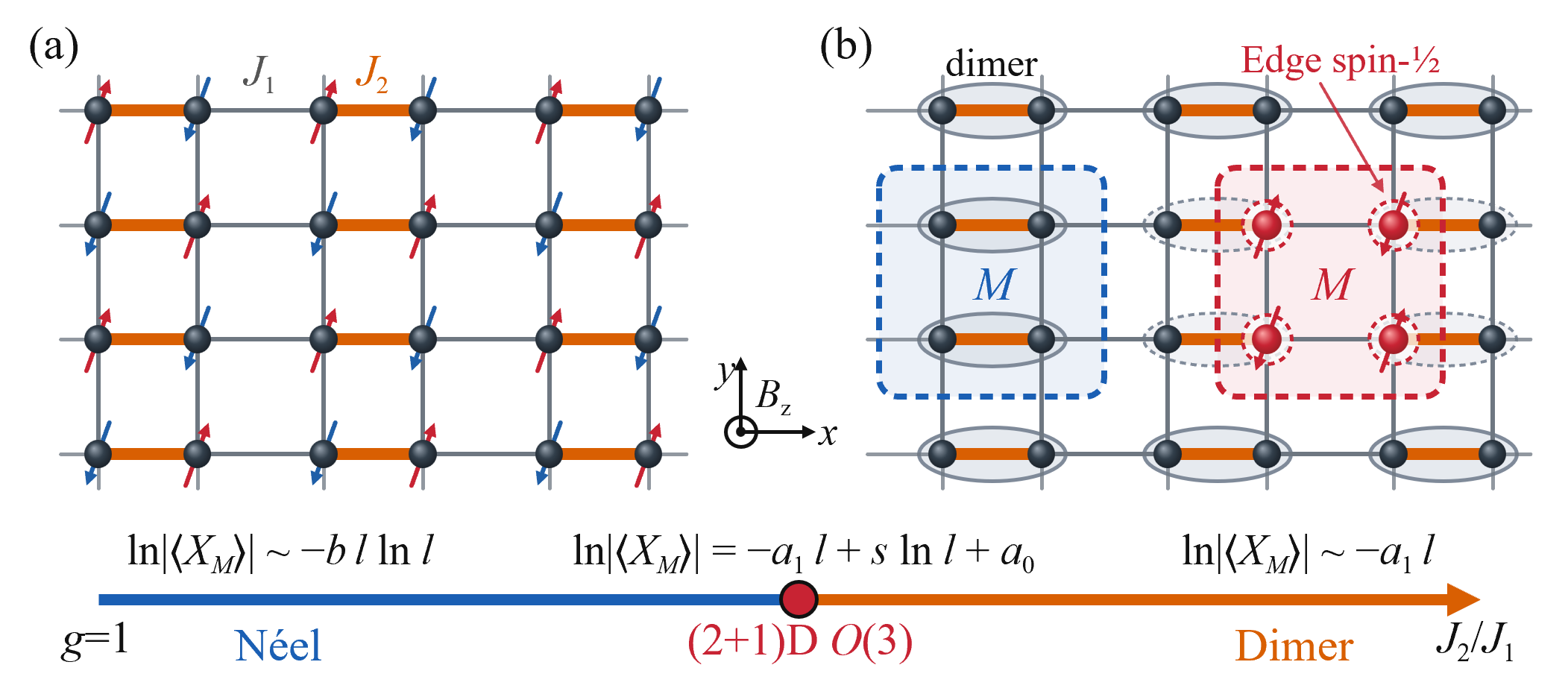}
	\caption{Schematic of the 2D SSH spin model, its phase diagram, and the disorder-operator subregion cuts. Rydberg atoms (black spheres) in the $x$-$y$ plane under a perpendicular field $B_z$ interact via antiferromagnetic couplings $J_1$ (thin gray) and $J_2$ (thick orange). Tuning $g=J_2/J_1$ drives a $(2+1)$D $O(3)$ transition at $g_c\simeq1.90951$ separating (a) the N\'eel phase ($1\le g<g_c$, arrows) from (b) the gapped dimerized SPT phase ($g>g_c$, shaded $J_2$ singlets); the corresponding perimeter-$l$ scalings of $\ln|\langle X_M(\theta)\rangle|$ are summarized along the bottom phase-diagram axis. In (b), dashed squares mark subregion $M$ for the weak-bond (blue, crossing only $J_1$) and strong-bond (red, severing horizontal $J_2$ dimers and exposing red spin-$1/2$ edge modes) cuts.}
\label{fig1}
\end{figure}

\textit{Model and Method.--}
We consider a 2D array of $^{87}\mathrm{Rb}$ atoms with square-lattice connectivity, as illustrated in Figs.~\ref{fig1}(a) and \ref{fig1}(b). The array lies in the $x$-$y$ plane, while a static magnetic field $\mathbf{B}=B_z\hat{\mathbf{z}}$ defines the quantization axis perpendicular to the array. Two Rydberg states of the same parity encode an effective spin-$1/2$ degree of freedom at each site (see Appendix~\ref{Sec_Rydberg_experiment}). Motivated by the bond alternation of the 1D SSH model~\cite{Su1979Solitons}, we introduce alternating exchange couplings along the $x$ direction. In the nearest-neighbor (NN) and isotropic-exchange limits, the target Hamiltonian is given by
\begin{equation}
    H = J_1 \sum_{\langle ij\rangle_1} \mathbf{S}_i \cdot \mathbf{S}_j
    + J_2 \sum_{\langle ij\rangle_2} \mathbf{S}_i \cdot \mathbf{S}_j ,
    \label{eq1}
\end{equation}
where $\mathbf{S}_i$ denotes a spin-$1/2$ operator. The bonds $\langle ij\rangle_2$ form horizontal columnar dimers with coupling $J_2$, whereas the remaining horizontal bonds and all vertical bonds belong to $\langle ij\rangle_1$ and carry coupling $J_1$. Both couplings are antiferromagnetic. We set $J_2=1$ as the energy unit and define $g=J_2/J_1 \geq 1$; Appendix~\ref{app:edge_theory} also uses $\lambda\equiv J_1/J_2=1/g$. This Hamiltonian defines a 2D SSH spin model, constructed by stacking 1D SSH-type spin chains along the $y$ direction. Each chain has alternating $J_1$ and $J_2$ couplings along the $x$ direction, while neighboring chains are coupled through $J_1$ bonds. The microscopic conditions for realizing the target exchange interactions in the Rydberg array are discussed in Appendix~\ref{Sec_Rydberg_experiment}, while the effects of longer-range vdW interactions are examined in Appendix~\ref{Sec_long_range}.

As illustrated in Fig.~\ref{fig1}(a), the model exhibits a N\'eel-ordered phase with long-range antiferromagnetic correlations for $1\leq g<g_c$ with $g_c\simeq1.90951(1)$~\cite{Ma2018Anomalous}. Increasing $g$ drives the system into a gapped dimerized phase dominated by singlet correlations on the strong $J_2$ bonds [Fig.~\ref{fig1}(b)]. Choosing the two spins connected by a horizontal weak $J_1$ bond as the unit cell, each row forms a nontrivial 1D dimerized chain, and stacking them along $y$ yields a 2D weak SPT phase protected by $SO(3)\times T_y$ symmetry (where $T_y$ denotes single-site translation along $y$). If instead the strong bond is chosen as the unit cell, the dimers lie inside the cell and the same state is topologically trivial; throughout this work we adopt the weak-bond convention.
These N\'eel-ordered and dimerized phases are separated by a QCP at $g_c$, belonging to the $(2+1)$D $O(3)$ bulk universality class.
As we show below, this QCP hosts a gSPT boundary response.

However, both the SPT and gSPT are difficult to distinguish from trivial symmetric gapped or gapless phases by local observables alone, thus an experimentally accessible nonlocal measure is needed.
The disorder operator is a nonlocal probe of higher-form symmetry and spontaneous symmetry breaking~\cite{Lake2018Higher,Zhao2021HigherForm}. For quantum systems with $U(1)$ symmetry, the disorder operator can be defined as $X_M(\theta)=\prod_{i\in M} e^{i\theta(S_i^z+\frac{1}{2})}$ on a spatial subregion $M$ of the lattice, where $S_i^z$ denotes the $z$ component of the spin at site $i$, and $\theta$ is the rotation angle associated with the $U(1)$ spin-rotation symmetry. The $+1/2$ shift contributes only an overall phase $e^{i\theta N_M/2}$ and leaves $|\langle X_M(\theta)\rangle|$ unchanged; Appendix~\ref{app:edge_theory} uses the phase-stripped operator $U_M(\theta)=\prod_{i\in M}e^{i\theta S_i^z}$. In our stochastic series expansion (SSE) QMC simulations~\cite{sandvik1991quantum,sandvik1999stochastic,syljuaasen2002quantum,sandvik2010computational,sandvik2019stochastic,yan2019sweeping,yan2022global}, the expectation value of $X_M(\theta)$ is evaluated directly from the closed-loop decomposition generated by the deterministic loop updates. The simulations use $L\times L~(L=48)$ lattices with periodic boundary conditions and inverse temperatures $\beta\ge2L$ to ensure ground-state convergence across all phases. Analytically averaging over independent flips of all closed loops $\ell$ yields the exact estimator
\begin{equation}
\langle X_M(\theta)\rangle = e^{i\theta N_M/2}\Big\langle \prod_{\ell}\cos(\theta m_{\ell}) \Big\rangle,
\label{eq:loop_estimator}
\end{equation}
where $N_M$ is the number of sites in $M$ and $m_{\ell}=\sum_{i\in M\cap\ell} S_i^z$ denotes the net $S^z$ carried by loop $\ell$ on the sites of $M$ it visits. 

At a quantum critical point, the scaling behavior of the disorder operator encodes universal conformal field theory (CFT) data. For an $R\times R$ square region $M$ of perimeter $l=4R$ with four corners, it follows the scaling form~\cite{Wu2021Universal,Wang2021Scaling,Wang2022Scaling}
\begin{equation}
\ln |\langle X_M(\theta)\rangle|=-a_1(\theta)l+s(\theta)\ln l+a_0(\theta),
\label{eq2}
\end{equation}
where $a_0(\theta)$ is a nonuniversal constant, $a_1(\theta)$ is the perimeter-law coefficient, and $s(\theta)$ is the logarithmic corner coefficient. The term $s(\theta)\ln l$ arises from the corners of $M$; its coefficient is a universal function of $\theta$ that captures universal features of quantum criticality~\cite{Wu2026Corner}.
In the $(2+1)$D Wilson-Fisher criticality, $s(\theta)\simeq[C_J/(4\pi)^2]\theta^2$ in the small-angle limit~\cite{Wang2021Scaling,Wang2022Scaling}, where $C_J$ is the current central charge, defined through the correlator of the conserved $U(1)$ current of the CFT. 

In addition to the criticality, the disorder operator can also probe the N\'eel phase and the topological character of the dimerized (SPT) phase. Its leading term scales as $\ln|\langle X_M(\theta)\rangle|\sim-b(\theta)l \ln l$ in the N\'eel phase~\cite{Wang2021Scaling}.
Meanwhile, the Lieb-Schultz-Mattis anomaly on the virtual boundary of the SPT phase forbids a unique, gapped, symmetry-preserving boundary state, so the boundary can be gapless or exhibit spontaneous symmetry breaking~\cite{zhang2017unconventional,ding2018engineering,zhu2026bipartite,zhu2026criticality,Wang2026BoundaryRG,Wang2026UniversalBipartitions}. In the transfer-matrix description of this cut, the gapless boundary modes cause the dominant eigenvalue moduli of the symmetry-twisted transfer matrix to cross at $\theta=\pi$~\cite{Ma2025Measurement}, which provides an accessible way to detect the topologically nontrivial SPT phase with a nonlocal measure in experiments and numerical simulations.

\begin{figure}
	\centering
	\includegraphics[width=1\linewidth]{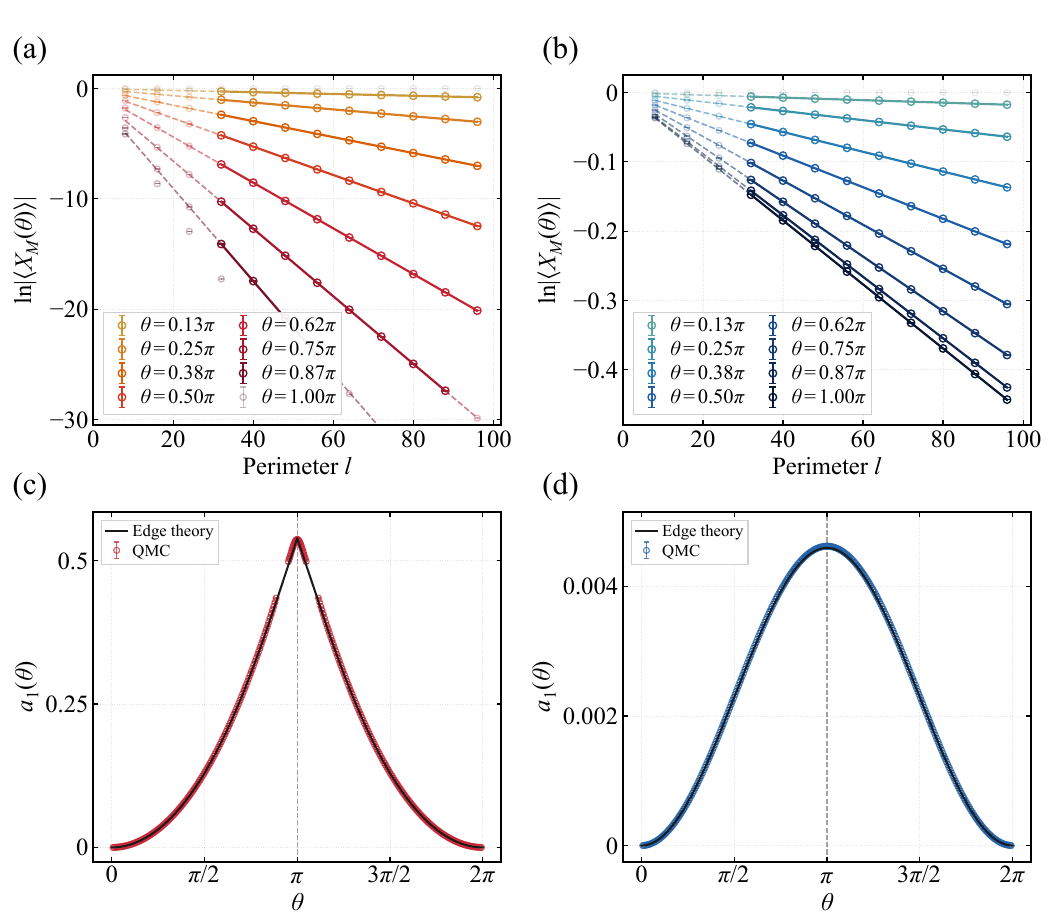}
	\caption{Disorder-operator scaling in the gapped dimerized phase at $g=5$. (a),(b) $\ln|\langle X_M(\theta)\rangle|$ versus perimeter $l$ at different twist angles for the strong- and weak-bond cuts, respectively. Solid lines denote fits to $\ln|\langle X_M(\theta)\rangle|=a_0(\theta)-a_1(\theta)l$ over $l=4R\in[32,96]$; faint markers indicate data excluded from the fits, and dashed lines show extrapolations beyond the fitting ranges. (c),(d) Extracted perimeter-law coefficient $a_1(\theta)$ versus $\theta$ for the strong- and weak-bond cuts, respectively; vertical dashed lines mark $\theta=\pi$. In (c), red circles are the QMC results (combining Eq.~\eqref{eq:loop_estimator} away from $\pi$ with the near-$\pi$ spin-flip seam and direct staircase evaluations at $\theta=\pi$; see Appendix~\ref{app:seam_qmc}), and the solid black curve is the parameter-free edge-cumulant transfer-matrix prediction $a_1^\infty(\theta)$ (Appendix~\ref{app:edge_theory}). In (d), blue circles are the QMC results from Eq.~\eqref{eq:loop_estimator} and the solid black curve is the fourth-order perturbative prediction $a_1^{\mathrm{weak}}(\theta)$ [Eq.~\eqref{eq:a1_weak} in Appendix~\ref{app:edge_theory}]. The strong-bond cut exhibits a sharp cusp at $\theta=\pi$, whereas the weak-bond cut exhibits a smooth angular dependence.}
\label{Fig_g5}
\end{figure}

\textit{The SPT phase.--}
We first examine the disorder operator behaviors $|\langle X_M(\theta)\rangle|$ at different twist angles $\theta$ in the SPT phase, i.e. the gapped dimerized phase, at $g=5$ [Figs.~\ref{Fig_g5}(a) and (b)]. As emphasized above, the topological response is exposed when the boundary of $M$ crosses the strong $J_2$ bonds, as for the red loop of Fig.~\ref{fig1}(b). A boundary that crosses only weak $J_1$ bonds, like the blue loop, leaves every strong dimer intact and shows no such response.

We extract the perimeter-law coefficient $a_1(\theta)$ by fitting the data over $l\in[32,96]$ to $\ln|\langle X_M(\theta)\rangle|={a_0(\theta)-a_1(\theta)l}$. As Fig.~\ref{Fig_g5} shows, the disorder operators for the strong-bond cut (red loop) and the weak-bond cut (blue loop) display markedly different behaviors: the strong-bond cut probes the SPT virtual boundary, whereas the weak-bond cut leaves all strong dimers intact and shows no topological boundary response. Figure \ref{Fig_g5}(a) shows that the disorder operator in SPT decays extremely rapidly~\footnote{Within our Monte Carlo statistics, Eq.~\eqref{eq:loop_estimator} resolves the strong-bond-cut $a_1(\theta)$ up to $\theta\simeq 0.89\pi$, beyond which $|\langle X_M(\theta)\rangle|$ drops to $\sim 10^{-12}\text{--}10^{-23}$ ($l=48\text{--}96$) near $\theta=\pi$. To overcome this exponential suppression, Appendix~\ref{app:seam_qmc} maps $|\langle X_M(\pi)\rangle|$ exactly to a ratio of sign-free partition functions evaluated in polynomial time, yielding $a_1(\pi)=0.5370(24)$---similar to the incremental trick used for entanglement entropy~\cite{wang2026addressing,Zhao2022Measuring,herdman2014path,luitz2014improving,d2020entanglement,wang2025bipartite,ding2025tracking,ding2024reweight,jiang2026uncovering}---and obtains the neighboring window $\theta\in[0.952\pi,\pi)$ by reweighting small deviations from $\theta=\pi$.}, meanwhile panel (b) shows a slow decay for the weak-bond cut. 

As discussed above, the Lieb-Schultz-Mattis anomaly on the virtual boundary of the disorder operator in the SPT phase induces a nonanalytic cusp in the perimeter-law coefficient $a_1(\theta)$ at $\theta=\pi$~\cite{Ma2025Measurement}, which is clearly captured by our QMC data in Fig.~\ref{Fig_g5}(c). Because $|\langle X_M(\theta)\rangle|$ becomes exponentially small near $\theta=\pi$, standard SSE sampling breaks down there. To overcome this bottleneck, we develop a sign-free spin-flip seam QMC scheme based on partition-function ratios~\cite{wang2026addressing} (Appendix~\ref{app:seam_qmc}) that maps $|\langle X_M(\pi)\rangle|$ onto a ratio of sign-free partition functions evaluated along a staircase sequence of local updates, at polynomial cost $N\propto l^4/\varepsilon^2$, allowing $\theta=\pi$ and its vicinity to be resolved without extrapolation. Moreover, a perturbative transfer-matrix calculation along the virtual boundary (Appendix~\ref{app:edge_theory}) predicts a linear $|\theta-\pi|$ cusp with the parameter-free thermodynamic-limit value $a_1^\infty(\pi)=0.5390$ at $g=5$, agreeing within one standard error with our QMC result $a_1(\pi)=0.5370(24)$ and matching the numerical curve across the full twist-angle cycle [solid line in Fig.~\ref{Fig_g5}(c)]. By contrast, for the weak-bond cut (blue loop), both QMC and perturbation theory to $O(\lambda^4)$ [Eq.~\eqref{eq:a1_weak} in Appendix~\ref{app:edge_theory}] show a smooth angular profile without a cusp [Fig.~\ref{Fig_g5}(d)], consistent with the topologically trivial phase obtained under the strong-bond unit-cell convention.

\begin{figure}
	\centering
	\includegraphics[width=1\linewidth]{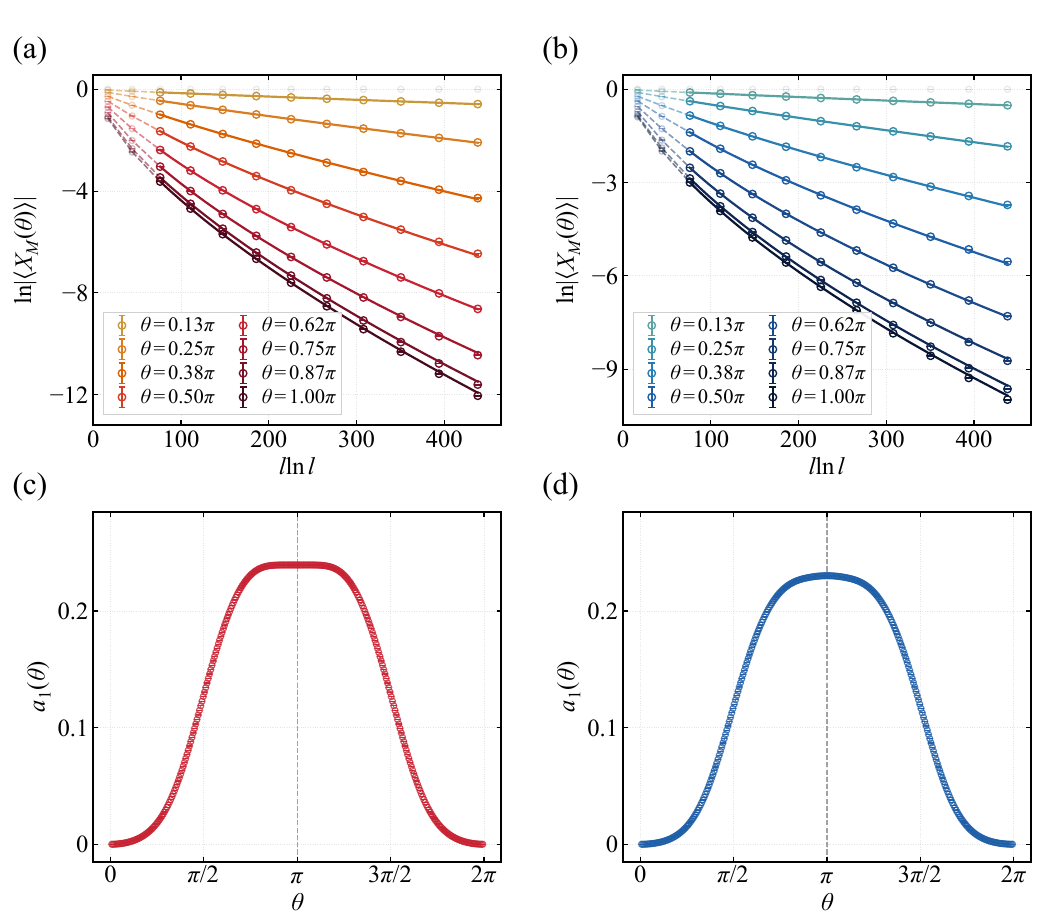}
	\caption{Disorder-operator scaling in the N\'eel phase at $g=1.2$. (a),(b) $\ln|\langle X_M(\theta)\rangle|$ versus $l\ln l$ at different twist angles for the strong- and weak-bond cuts, respectively. Solid lines denote fits to $\ln|\langle X_M(\theta)\rangle|=a_0(\theta)-a_1(\theta)l-b(\theta)l\ln l$ over $l=4R\in[24,96]$; faint markers indicate data excluded from the fits, and dashed lines show extrapolations beyond the fitting ranges. (c),(d) Angular dependence of the extracted subleading perimeter coefficient $a_1(\theta)$ for the strong- and weak-bond cuts, respectively. Both cuts exhibit smooth angular profiles with broad maxima at $\theta=\pi$ (vertical dashed lines), while the strong-bond cut yields a larger coefficient than the weak-bond cut.}
\label{Fig_g1dot2}
\end{figure}

\textit{The N\'eel phase.--}
Furthermore, we study the disorder operator in the N\'eel phase at $g=1.2$. Figures~\ref{Fig_g1dot2}(a) and (b) show $\ln|\langle X_M(\theta)\rangle|$ versus $l\ln l$ for the strong- and weak-bond cuts, respectively. Here the two cuts behave similarly, since neither exposes an edge mode and there is no unit-cell ambiguity of the kind present in the dimerized phase. 
The hallmark of the disorder operator in the N\'eel phase is that the Goldstone modes make the leading term scale as $l\ln l$~\cite{Song2011Entanglement,Lake2018Higher,Wang2021Scaling,Wang2022Scaling,Zhao2025Scaling}. For both cuts, we fit the data over $l=4R\in[24,96]$ to $\ln|\langle X_M(\theta)\rangle|=a_0(\theta)-a_1(\theta)l-b(\theta)l\ln l$. 
At small twist angles, the extracted $b(\theta)$ is positive and nearly identical for both cuts [$b(\theta)/\theta^2\simeq 0.0044$ as $\theta\to 0$], consistent with the bulk logarithmically enhanced perimeter law of the $U(1)$ symmetry-breaking phase and its Goldstone mode. 

Because the $l\ln l$ term dominates in this phase, $a_1(\theta)$ is here a subleading coefficient; for comparison with the dimerized phase, we also show it. Across the full twist-angle cycle, $a_1(\theta)$ [Figs.~\ref{Fig_g1dot2}(c) and (d)] varies smoothly with $\theta$ and reaches a broad, rounded maximum at $\theta=\pi$ for both cuts. The strong-bond cut yields a slightly larger value than the weak-bond cut, reflecting stronger local boundary fluctuations; crucially, this smooth maximum for the strong-bond cut contrasts sharply with the cusp observed in the SPT phase.

\begin{figure}
	\centering
	\includegraphics[width=1\linewidth]{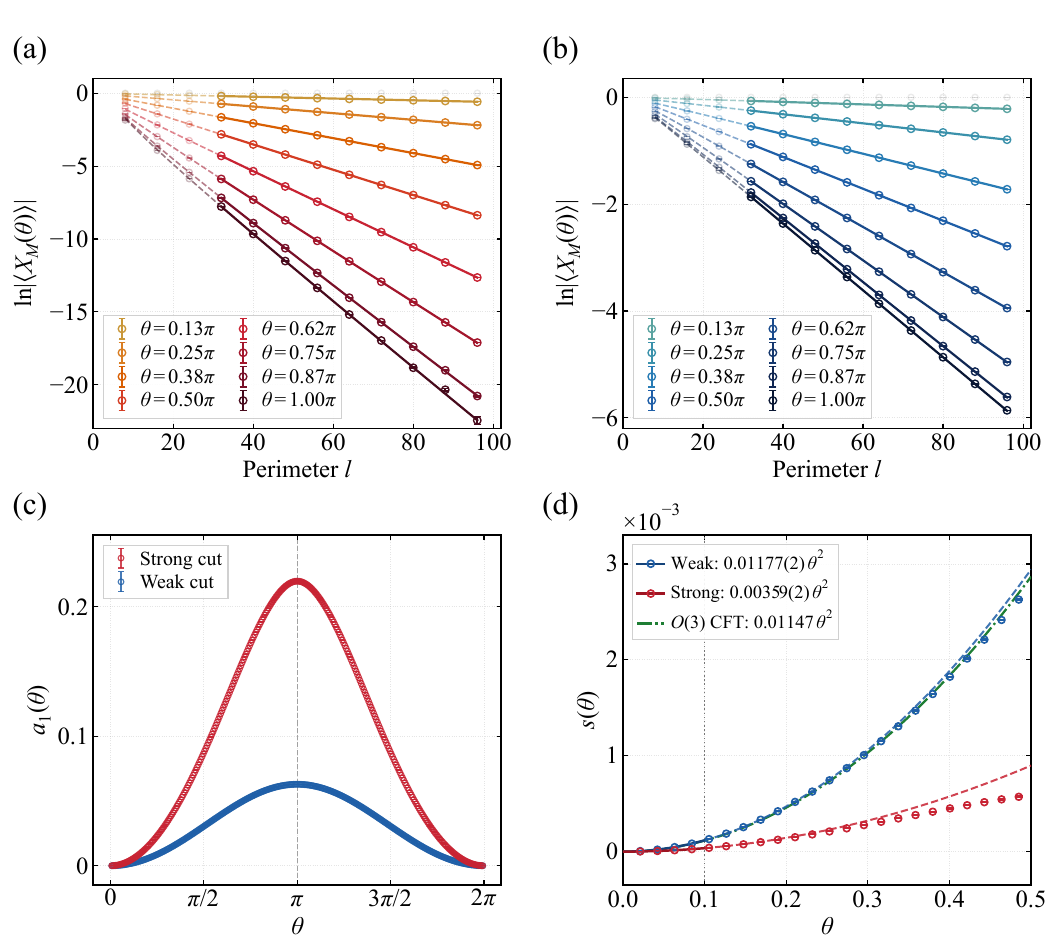}
	\caption{Disorder-operator scaling at the $(2+1)$D $O(3)$ quantum critical point, $g=g_c\simeq1.90951$. (a),(b) $\ln|\langle X_M(\theta)\rangle|$ versus perimeter $l$ at different twist angles for the strong- and weak-bond cuts, respectively. Solid lines indicate fits to Eq.~\eqref{eq2} over $l=4R\in[32,96]$; faint markers denote data excluded from the fits, and dashed lines show extrapolations beyond the fitting ranges. (c) Extracted perimeter-law coefficient $a_1(\theta)$ versus $\theta$ for the strong-bond (red) and weak-bond (blue) cuts; both exhibit smooth profiles with maxima at $\theta=\pi$ (vertical dashed line). (d) Small-angle dependence of the logarithmic coefficient $s(\theta)$ for the weak-bond (blue) and strong-bond (red) cuts. Open circles show the QMC coefficients extracted from fits to Eq.~\eqref{eq2} over $l=4R\in[32,96]$ (with whole-job bootstrap error bars); solid lines denote quadratic fits $s(\theta)=A\theta^2$, with $A$ a fit parameter, over $0<\theta\le0.1$ (vertical dotted line), and the matching dashed lines show their extrapolations to larger $\theta$. The green dash-dotted curve marks the bulk $O(3)$ CFT benchmark $s(\theta)=[C_J/(4\pi)^2]\theta^2=0.01147\theta^2$, which the weak-bond cut closely follows whereas the strong-bond cut is markedly suppressed below it.}
\label{Fig_gcritical}
\end{figure}

\textit{The gapless SPT.--}
Finally, we tune the coupling ratio to the QCP at $g=g_c\simeq 1.90951$, where the bulk belongs to the $(2+1)$D $O(3)$ universality class. Although the bulk is gapless there, the boundary can still host a symmetry-protected anomaly~\cite{Scaffidi2017Gapless,Verresen2021Gapless,Thorngren2021Intrinsically,yu2026topological,Wang2024Surface,Wang2026StrangeCorrelators}; we now look for this gSPT response in the disorder operator.
We examine the critical scaling of the disorder operator by fitting to Eq.~\eqref{eq2} over $l=4R\in[32,96]$ [Figs.~\ref{Fig_gcritical}(a) and (b)]. 
Similar to the gapped dimerized phase, the strong-bond-cut disorder operator decays much faster than its weak-bond-cut counterpart. The difference is that $a_1(\theta)$ varies smoothly through $\theta=\pi$ for both cuts [Fig.~\ref{Fig_gcritical}(c)]. The cusp characteristic of the gapped SPT is absent at the QCP. The remaining question is which observable captures the topological feature in this gapless regime.

To further diagnose the topology in this gapless system, we analyze the small-angle dependence ($0<\theta\le 0.1$) of the subleading logarithmic coefficient $s(\theta)$ [Fig.~\ref{Fig_gcritical}(d)]. For the weak-bond cut (topologically trivial under this unit cell choice), the data yield $s(\theta)=0.01177(2)\theta^2$, in close agreement with the bulk $(2+1)$D $O(3)$ CFT conformal-bootstrap benchmark $[C_J/(4\pi)^2]\theta^2=0.01147\theta^2$~\cite{Poland2019The}. 

By contrast, the strong-bond cut (topologically nontrivial) shows a pronounced suppression relative to the bulk benchmark, yielding $s(\theta)=0.00359(2)\theta^2$, only about $30\%$ of the pure-bulk value. 
Since the bulk-boundary correspondence persists in the gSPT, we expect the logarithmic coefficient to receive contributions from both the bulk critical modes (current central charge $C_J$) and the anomalous virtual boundary (the Luttinger parameter $K$ of the gapless edge modes), i.e., $s(\theta)/\theta^2=f(C_J,K)$ for a scaling function $f$. 
The deviation from the weak-bond value $f(C_J,0)\simeq C_J/(4\pi)^2$ is thus consistent with a finite effective boundary Luttinger parameter $K$, reflecting the Luttinger-liquid response of the gapless edge modes along the virtual strong-bond boundary and providing evidence for a gSPT state. A similar suppression has been reported for a gSPT with a real physical boundary~\cite{Liu2024Measuring}, where $K$ can be extracted independently on the open edge; on our virtual edge a direct extraction of $K$ is not possible, and we instead use this correspondence as a consistency check. 
Within this interpretation, the topological contribution to the gSPT resides in the universal logarithmic coefficient, where the gapless edge mode couples to the critical bulk modes. This boundary-sensitive logarithmic response is the gSPT signature accessed by the disorder operator.

\textit{Conclusion.--}
In summary, we have investigated symmetry-protected topological signatures in a two-dimensional SSH spin model in a Rydberg array using the $U(1)$ disorder operator. By comparing subregions bounded by strong- and weak-bond cuts, we find distinct angular responses in the gapped dimerized phase: the perimeter-law coefficient exhibits a sharp cusp at $\theta=\pi$ for the strong-bond cut---quantitatively captured by our edge-cumulant theory and spin-flip seam QMC---while remaining smooth for the weak-bond cut. The strong-dimer boundary therefore exposes the SPT edge modes, identifying the dimerized phase as a weak SPT under the present symmetry assignment. To access this otherwise intractable signal, we develop a sign-free staircase QMC scheme that converts $|\langle X_M(\pi)\rangle|$ into a polynomial-cost partition-function ratio.

In contrast, the N\'eel phase is characterized by a logarithmically enhanced perimeter law with a smooth angular dependence for both cuts, reflecting the distinct nature of the symmetry-broken phase. 
At the $(2+1)$D $O(3)$ QCP, although the perimeter-law coefficient $a_1(\theta)$ becomes smooth, the suppressed logarithmic coefficient along strong-bond cuts is consistent with a finite effective boundary Luttinger-liquid contribution alongside the bulk current central charge, indicating a gapless boundary mode coupled to bulk critical fluctuations and providing evidence for a gSPT state. These results highlight how the angular dependence and spatial scaling of the disorder operator encode complementary information about topology and criticality.

The connection between the disorder operator and subregion charge statistics makes these diagnostics naturally compatible with spin-resolved measurements in programmable Rydberg arrays. Classical post-processing of experimental snapshots can therefore reveal nonlocal topological and critical properties without full quantum state tomography. This approach provides a route toward experimental studies of strongly correlated topological matter and its evolution across quantum phase transitions on quantum simulation platforms.

\textit{Acknowledgements.--}
FQG, ZL and HZ contributed equally in this work.
We thank Chengshu Li and Shenghan Jiang for helpful discussions. The work is supported by the Scientific Research Project (Grant No. WU2025B011), Feng-Ying Career Development Chair Fund and start-up funding of Westlake University, and the Natural Science Foundation of China (Grant No. 12674188).  ZL acknowledges support from the Start-up Funding of South China University of Technology. 
YCW acknowledges support from the Natural Science Foundation of China (Grant No. 12474216) and the Start-up Funding of Hangzhou International Innovation Institute of Beihang University. XQS was supported by the National Natural Science Foundation of China (Grant No. 12174048).
The authors thank the IT office and the HPC center of Westlake University for providing HPC resources and help. 

\clearpage
\onecolumngrid
\vspace*{0.5em}
\begin{center}
{\Huge\bfseries Appendix}
\end{center}
\vspace{1.0em}
\twocolumngrid

\appendix

\section{Rydberg experimental protocol}\label{Sec_Rydberg_experiment}

Our scheme requires isotropic antiferromagnetic Heisenberg ($XXX$) interactions between atoms. In conventional Rydberg encodings using states of opposite parity, resonant dipole--dipole interactions primarily generate transverse spin exchange~\cite{Barredo2015Coherent,Scholl2022Microwave,Franz2024Observation}, whereas the longitudinal coupling arises from weaker vdW interactions~\cite{Emperauger2025Benchmarking}. This imbalance typically produces a strongly anisotropic $XXZ$ model, making the isotropic limit difficult to access with the bare direct-exchange interaction. We therefore consider an encoding using two Rydberg states of the same parity, $\ket{\uparrow} = |nS_{1/2},m_J=1/2\rangle$ and $\ket{\downarrow} = |n'S_{1/2},m_J=1/2\rangle$. For this encoding, the first-order dipole-exchange matrix element vanishes by parity selection rules. Both the transverse exchange and the longitudinal coupling instead arise from second-order dipole--dipole processes through virtual intermediate states. The resulting effective vdW Hamiltonian contains off-diagonal matrix elements that generate indirect spin exchange, together with diagonal interaction shifts that generate the longitudinal coupling~\cite{Whitlock2017Simulating,Signoles2021Glassy,Braemer2022Pair,Franz2024Observation,Emperauger2025Benchmarking,Qiao2025Realization,Mogerle2025Spin,Chen2025Double}. This mechanism provides a route to the isotropic Heisenberg limit.

We investigate this regime by selecting the principal quantum numbers $n$ and $n'$ and tuning the static magnetic field $B_z$, avoiding dc electric fields due to the strong Stark sensitivity of Rydberg levels. In the following, we present the effective vdW Hamiltonian, establish its correspondence with the spin Hamiltonian, and examine the conditions required for $|J_\perp| = |J_z|$.

In the basis $\{\ket{\uparrow\uparrow},\ket{\uparrow\downarrow}, \ket{\downarrow\uparrow},\ket{\downarrow\downarrow}\}$, the spin-$1/2$ $XXZ$ Hamiltonian can be written as
\begin{equation}
\begin{aligned}
    H_{\mathrm{XXZ}}
    &= J_{\perp}(S_1^xS_2^x+S_1^yS_2^y)
       +J_zS_1^zS_2^z \\
    &=
    \begin{bmatrix}
        \frac{J_z}{4} & 0 & 0 & 0 \\
        0 & -\frac{J_z}{4} & \frac{J_{\perp}}{2} & 0 \\
        0 & \frac{J_{\perp}}{2} & -\frac{J_z}{4} & 0 \\
        0 & 0 & 0 & \frac{J_z}{4}
    \end{bmatrix}.
\end{aligned}
\label{HXXZ}
\end{equation}
 In the same basis, the effective vdW interaction Hamiltonian takes the form
\begin{equation}
    H_J =
    \begin{bmatrix}
        V_{SS} & 0 & 0 & 0 \\
        0 & V_{SS'} & J_{SS'} & 0 \\
        0 & J_{SS'} & V_{SS'} & 0 \\
        0 & 0 & 0 & V_{S'S'}
    \end{bmatrix},
\label{HJ}
\end{equation}
where $V_{SS}$, $V_{SS'}$, and $V_{S'S'}$ are the diagonal vdW pair energies for the two-atom states $|SS\rangle$, $|SS'\rangle$ (and $|S'S\rangle$), and $|S'S'\rangle$, respectively, and $J_{SS'}$ is the off-diagonal exchange matrix element between $|SS'\rangle$ and $|S'S\rangle$. Comparing the matrix elements in Eqs.~\eqref{HXXZ} and \eqref{HJ}, we obtain
\begin{equation}
\begin{aligned}
    J_{\perp} &= 2J_{SS'}, \\
    J_z &= V_{SS}+V_{S'S'}-2V_{SS'}.
\end{aligned}
\end{equation}

Using the PairInteraction package~\cite{Weber2017Calculation}, we obtain $J_{\perp}/(2\pi)=2345.7~\mathrm{kHz}$ and $J_z/(2\pi)=-2330.6~\mathrm{kHz}$ for a magnetic field $B_z=46~\mathrm{G}$, an interatomic separation $r=7~\mu\mathrm{m}$, and the Rydberg states $\ket{\uparrow}=|41S_{1/2},m_J=1/2\rangle$ and $\ket{\downarrow}=|40S_{1/2},m_J=1/2\rangle$. These values yield $J_z/J_{\perp}\simeq-0.994$, close to $-1$. In addition to the bilinear exchange interactions, the diagonal vdW shifts generate an effective single-site longitudinal field $H_{\mathrm{1b}}=\sum_i h_i^z S_i^z$, with $h_i^z=\frac{1}{2}\sum_{j\ne i}(V_{SS}^{ij}-V_{S'S'}^{ij})$, where $V_{\alpha\alpha}^{ij}$ is the pair interaction between atoms in state $\alpha\in\{S,S'\}$ at sites $i$ and $j$. First, for our $40S/41S$ encoding, the nearest-neighbor contribution to $h_i^z/(2\pi)$ is $1.551\,\mathrm{kHz}$, only $6.6\times10^{-4}$ of $J_\perp/(2\pi)$~\cite{Emperauger2025Benchmarking}; in the translationally invariant bulk, it is uniform and merely shifts the energy within a fixed-$S_{\mathrm{tot}}^z$ sector (vanishing identically at $S_{\mathrm{tot}}^z=0$). Second, any residual spatially nonuniform component can, in principle, be compensated by site-resolved differential AC Stark shifts~\cite{Bornet2024Enhancing,Qiao2025Realization,Emperauger2025Tomonaga}. Finally, even without exact compensation, a weak longitudinal field that is uniform along the boundary preserves the $U(1)$ spin-rotation and boundary-translation symmetries protecting the Lieb-Schultz-Mattis boundary of the weak-SPT phase at zero magnetization. For NN interactions on a bipartite lattice, a staggered $\pi$ rotation about the $z$ axis on one sublattice maps the Hamiltonian to an approximately isotropic ferromagnetic Heisenberg model, equivalent to the negative of the target antiferromagnetic Hamiltonian~\cite{Chen2023Continuous,Homeier2025Supersolidity}. Consequently, the ground state of the target antiferromagnetic SSH model corresponds, up to this unitary transformation---which commutes with $S_i^z$ and thus leaves the $U(1)$ disorder operator $X_M(\theta)$ invariant---to the highest-energy eigenstate of the experimentally realized Hamiltonian.

The reversal of the energy ordering does not prevent state preparation: the highest-energy eigenstate can be obtained by adiabatic evolution, just as the ground state can. For example, one may start from the decoupled-dimer limit $J_1/J_2\simeq 0$, where the target state is a product of singlets on the strong $J_2$ bonds. After the sublattice rotation, each dimer corresponds to the physical state $(|\uparrow\downarrow\rangle+|\downarrow\uparrow\rangle)/\sqrt{2}$, the highest-energy eigenstate of its two-spin exchange Hamiltonian. Adiabatically increasing $J_1/J_2$ then prepares the highest-energy state corresponding to the desired target ground state. Since the sublattice rotation commutes with $S_i^z$, the disorder operator $X_M(\theta)$ can be evaluated directly from spin-resolved snapshots without undoing this rotation.

For fixed Rydberg states, magnetic field, and interatomic orientation, both $J_{\perp}$ and $J_z$ scale as $r^{-6}$ in the perturbative vdW regime~\cite{Emperauger2025Benchmarking,Mogerle2025Spin,Qiao2025Realization,Mukherjee2026Quantum}, allowing the exchange strength to be tuned through the atomic spacing while approximately preserving the exchange isotropy. In particular, because $S$-state vdW interactions are isotropic in the $x$--$y$ plane perpendicular to $\mathbf{B}=B_z\hat{\mathbf{z}}$, setting the vertical and weak horizontal spacings to $r_1$ and the strong horizontal spacing to $r_2=r_1 g^{-1/6}$ directly realizes the columnar-dimerized coupling ratio $g=J_2/J_1$; since $J\propto r^{-6}$, $J_2/J_1=(r_1/r_2)^6$, i.e., $r_1/r_2=g^{1/6}$; spanning $g\in[1.2,5]$ therefore requires only a modest geometric dimerization $r_1/r_2\in[1.03,1.31]$. This rapid $r^{-6}$ decay suppresses couplings beyond nearest neighbors. In Appendix~\ref{Sec_long_range} we show that the remaining long-range tails are irrelevant to the universal critical behavior of interest.

\section{Irrelevance of long-range interactions}\label{Sec_long_range}

We first note that the relative strengths of the residual couplings are determined by the lattice geometry: uniformly rescaling all interatomic distances changes the overall interaction scale without further suppressing longer-range couplings relative to NN terms.

In a realistic two-dimensional Rydberg array, the $1/r^6$ vdW couplings include diagonal next-nearest-neighbor (NNN) interactions. On the dimerized array of Appendix~\ref{Sec_Rydberg_experiment}, the shortest diagonal NNN distance is $\sqrt{r_1^2+r_2^2}$, yielding a relative coupling $J_{\mathrm{NNN}}/J_2 \le (1+g^{1/3})^{-3} \le 1/8$ (attaining $1/8$ in the uniform square-lattice limit $g=1$). While the gapped dimerized SPT phase is intrinsically robust against weak symmetry-preserving couplings beyond nearest neighbors, these additional interactions are absent from the idealized NN Hamiltonian in Eq.~\eqref{eq1}. We therefore discuss their relevance to the universal critical behavior of the model.

Although the vdW interactions extend beyond nearest neighbors, their spatial decay as \(r^{-6}\) makes the long-range tails irrelevant to both the bulk and defect critical behaviors considered in this work. For the two-dimensional bulk, an interaction decaying as \(1/r^{d+\sigma}\) has \(d=2\) and \(\sigma=4\). According to the renormalization-group criterion for long-range perturbations, such interactions are irrelevant at the short-range \((2+1)\)-dimensional \(O(3)\) critical fixed point when \(\sigma>2-\eta_{\mathrm{SR}}\); with \(\sigma=4\) and \(\eta_{\mathrm{SR}}\simeq0.04\) for the \((2+1)\)D \(O(3)\) fixed point, this condition is comfortably satisfied here. The same conclusion holds for the defect criticality associated with the disorder operator. Its one-dimensional boundary can be viewed as a \((1+1)\)-dimensional defect embedded in the \((2+1)\)-dimensional critical bulk. The interaction between degrees of freedom localized along this defect inherits the \(1/|x-x'|^6\) spatial decay. A long-range perturbation of the form
\[
S_{\mathrm{LR}}^{\mathrm{defect}}
=g_{\mathrm{LR}}\int d\tau\,dx\,dx'\,
\frac{\mathcal O(x,\tau)\mathcal O(x',\tau)}
{|x-x'|^6}
\]
has the RG eigenvalue \(y_{\mathrm{LR}}=-3-2\Delta_{\mathcal O}<0\), where \(\Delta_{\mathcal O}>0\) is the scaling dimension of the defect operator \(\mathcal O\). It is therefore irrelevant at the short-range defect fixed point. These considerations indicate that the \(r^{-6}\) tails do not modify the universal bulk or defect critical scaling properties, although they may renormalize nonuniversal quantities such as the critical coupling and scaling amplitudes. Consequently, the NN truncation provides an appropriate description of the universal critical phenomena investigated in this work.

%%%%%%%%%%%%%%%%%%%%%%%%%%%%%%%%%%%%%%%%%%%%%%%%%%%%%%%%%%%%%%%%%%%%%
%%%%%%%%%%%%%%%%%%%%%%%%%%%%%%%%%%%%%%%%%%%%%%%%%%%%%%%%%%%%%%%%%%%%%
\section{Edge cumulant theory of the $\theta = \pi$ cusp}\label{app:edge_theory}

The cusp discussed in this appendix is a boundary effect of the disorder operator, not a bulk singularity.  Cutting a strong dimer bond along the boundary gives rise to spin-$1/2$ edge modes.  At $\theta=\pi$ the spin-flip symmetry makes any boundary segment containing an odd number of these exposed edge spins cancel identically, so only even segments survive and the dominant transfer eigenvalues are forced into pairs of equal modulus.  Away from $\pi$ this pair splits linearly, the largest modulus switches branches at $\pi$, and the switch produces the cusp. The precise derivation and the evaluation of the cusp height and slope
are given below.

Here we derive an exact edge polymer-gas expansion~\cite{Tang2013Short,Friedli2017Statistical} of the $U(1)$ disorder operator in the dimerized phase ($\lambda \equiv J_1/J_2 = 1/g \ll 1$), show how spin-flip and $T_y$ symmetries enforce a $\theta=\pi$ cusp with universal finite-perimeter rounding, and evaluate the transfer-matrix weights to relative $O(\lambda^2)$ near $\pi$. With $J_2=1$, Eq.~\eqref{eq1} reads $H = H_0 + \lambda V$ (strong-bond $H_0$, weak-bond $V$). Omitting the overall phase $e^{i\theta N_M/2}$ of $X_M(\theta)$, we define $U_M(\theta) = \prod_{i\in M}e^{i\theta S_i^z}$ and $\widetilde{X}_M(\theta) = \langle\Psi|U_M(\theta)|\Psi\rangle$; spin-flip symmetry $P \equiv R_x(\pi)$ ($PS_i^z P^{-1}=-S_i^z$) ensures that $\widetilde{X}_M(\theta)$ is real and obeys $\widetilde{X}_M(\theta) = \widetilde{X}_M(2\pi-\theta)$. For an $R\times R$ square $M$ ($R$ even, perimeter $l=4R$), we define $a_1(\theta) = -\ln|\widetilde{X}_M(\theta)|/l$ with $a_1^\infty(\theta)\equiv\lim_{l\to\infty}a_1(\theta)$. For convenience, we use the shorthand $\delta \equiv \theta-\pi$, $c \equiv \cos(\theta/2)$, and $s \equiv \sin(\theta/2)$ below.

\begin{figure}[t]
\centering
\includegraphics[width=\columnwidth]{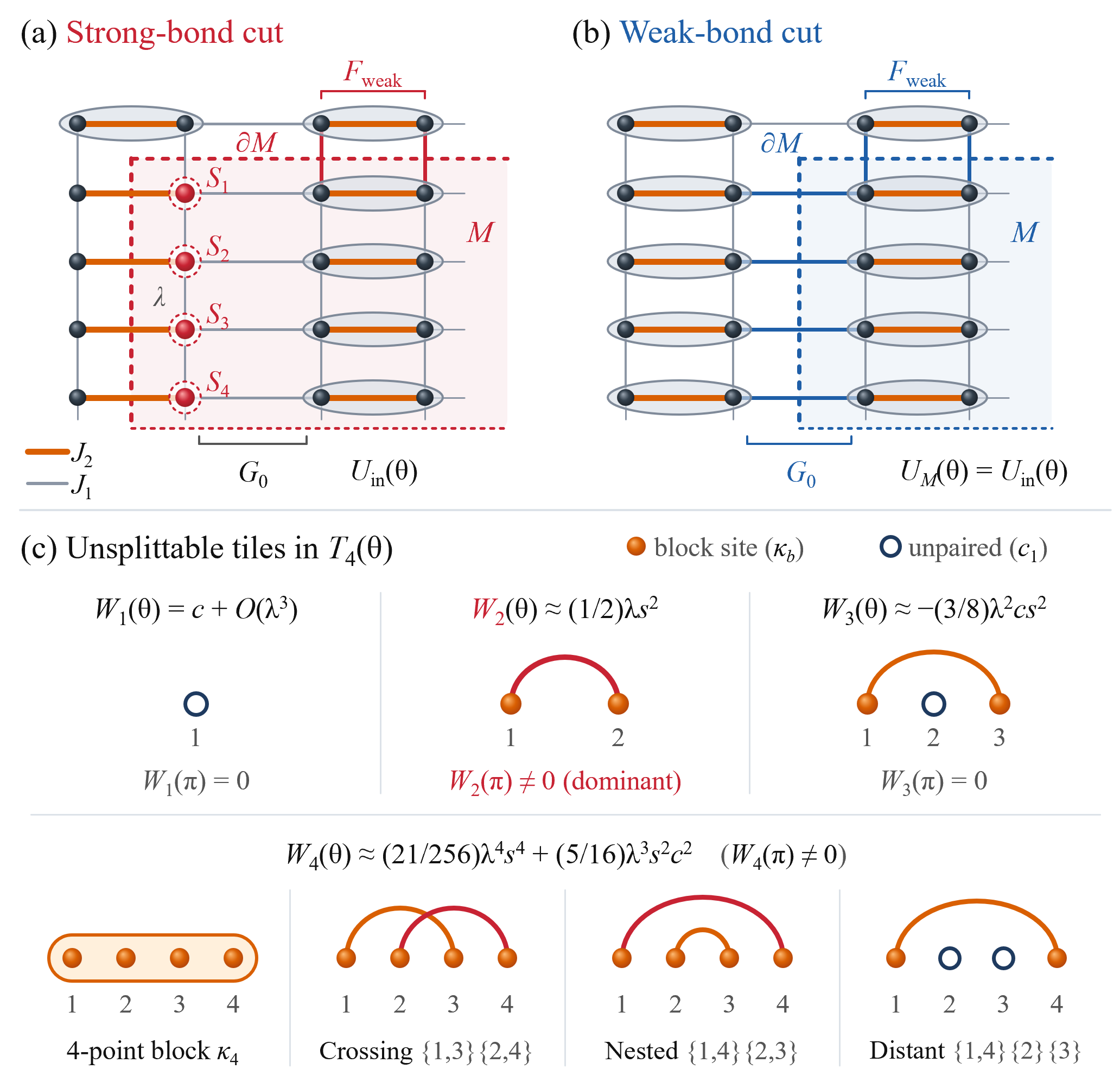}
\caption{Schematic of the boundary geometry and edge polymer-gas tiles. (a) Strong-bond cut $\partial M$ showing the top-left corner of subregion $M$: the vertical cut severs $J_2$ dimers (orange), exposing a 1D chain of edge spin-$1/2$ sites (red, labeled by $S_k$, coupled vertically by $\lambda=J_1/J_2$) linked via a single horizontal $J_1$ bond ($G_0$) to intact interior dimers [$U_{\mathrm{in}}(\theta)$], while the horizontal weak-cut edge crosses two vertical $J_1$ bonds per dimer pair ($F_{\mathrm{weak}}$). (b) Weak-bond cut leaving all $J_2$ dimers intact [$U_M(\theta)=U_{\mathrm{in}}(\theta)$, smooth $a_1^{\mathrm{weak}}(\theta)$], where only the intact-dimer boundary factors $F_{\mathrm{weak}}$ (horizontal edges) and $G_0$ (vertical edges) enter at leading order. (c) Unsplittable length-$q$ tiles entering the $4\times4$ boundary transfer matrix $T_4(\theta)$ for the strong-bond cut, distinguishing multi-site block sites ($\kappa_b$, filled orange circles) from unpaired sites (weight $c_1$, open rings). At $\theta=\pi$, spin-flip symmetry forces $W_1(\pi)=W_3(\pi)=0$, leaving only even tiles, with $W_2$ and $W_4$ governing the leading behavior.}
\label{fig:edge_tiles}
\end{figure}

Each vertical edge severs $R$ strong $J_2$ dimers, leaving one spin-$1/2$ site inside $M$ in each row ($k=1,\dots,R$) [Fig.~\ref{fig:edge_tiles}(a)], while the horizontal edges cross only weak bonds. For $R\gg\xi$ ($\xi$ being the bulk correlation length), cross-edge connected correlations decay as $e^{-R/\xi}$, decoupling the two vertical edges. In the following we recast the boundary factor $X_{\mathrm{edge}}$ as a one-dimensional gas of disjoint spin blocks; its partition sum is governed by a transfer matrix whose dominant eigenvalue controls $a_1(\theta)$. Letting $S_k$ denote the $z$ spin of the $k$th cut site along one vertical edge and $U_{\mathrm{in}}(\theta)$ the rotation of all intact dimers inside $M$, the exact spin-$1/2$ identity $e^{i\theta S_k} = c + 2is\,S_k$ yields
\begin{align}
X_{\mathrm{edge}}(\theta) &= \Big\langle \prod_{k=1}^{R}(c + 2is\,S_k)\, U_{\mathrm{in}}(\theta) \Big\rangle \nonumber\\
&= \langle U_{\mathrm{in}}\rangle \sum_{D} c^{R-N_D}(2is)^{N_D}\big\langle\!\big\langle \prod_{k\in D} S_k \big\rangle\!\big\rangle,
\label{eq:exact_expand}
\end{align}
where $D\subseteq\{1,\dots,R\}$ labels the $N_D$ sites taking $2is\,S_k$ (the rest taking $c$), and $\langle\!\langle O\rangle\!\rangle \equiv \langle O\,U_{\mathrm{in}}\rangle/\langle U_{\mathrm{in}}\rangle$ is a weighted average with $\langle\!\langle 1\rangle\!\rangle = 1$. Expanding each moment into block cumulants $\kappa_b$ (the connected cumulants with respect to the weighted average) via $\langle\!\langle\prod_{k\in D} S_k\rangle\!\rangle = \sum_{\mathcal{P}\in\Pi(D)}\prod_{b\in\mathcal{P}}\kappa_b$ (summed over all partitions $\mathcal{P}$ of $D$ into disjoint nonempty blocks $b$, e.g., $\langle\!\langle S_i S_j\rangle\!\rangle = \kappa_{ij} + \kappa_i\kappa_j$) and combining the sums over $D$ and $\mathcal{P}$ rewrites Eq.~\eqref{eq:exact_expand} as an exact 1D polymer gas over all collections of disjoint blocks $\{b_j\}$ (with $N_b$ denoting the number of sites in block $b$):
\begin{equation}
\frac{X_{\mathrm{edge}}(\theta)}{\langle U_{\mathrm{in}}\rangle} = \sum_{\{b_j\}} c^{R-\sum_j N_{b_j}}\prod_j (2is)^{N_{b_j}}\kappa_{b_j}.
\label{eq:polymer_gas}
\end{equation}
By $T_y$ translation invariance, each block cumulant $\kappa_b$ is independent of its position $k$ away from the open ends; for the specific blocks needed below, we write $\kappa_1 \equiv \langle\!\langle S_k\rangle\!\rangle$, $\kappa_2(d) \equiv \langle\!\langle S_k S_{k+d}\rangle\!\rangle - \kappa_1^2$, and $\kappa_4$ for the connected four-point cumulant of four consecutive sites.
Slicing the 1D chain between adjacent sites $(k,k+1)$ wherever no block $b_j$ crosses that link partitions the chain into independent, unsplittable length-$q$ segments (tiles), including non-interval or crossing-block configurations. For the full square, the interior factorizes as $\langle U_{\mathrm{in}}\rangle \simeq G_0^{2R} F_{\mathrm{weak}}$, where $G_0$ is the per-row vertical-edge factor from the weak bond between each severed dimer and its intact interior neighbor ($G_0^R$ per vertical edge), and $F_{\mathrm{weak}}$ collects the smooth horizontal weak-cut edges. Defining the single-edge partition sum $Z_R(\theta) \equiv G_0^R X_{\mathrm{edge}}(\theta)/\langle U_{\mathrm{in}}\rangle$ (and analogously $Z_n(\theta)$ for an $n$-site cut segment) and assigning each length-$q$ tile a weight $W_q$ (absorbing $G_0^q$) yields the transfer-matrix recursion
\begin{equation}
Z_n = W_1 Z_{n-1} + W_2 Z_{n-2} + W_3 Z_{n-3} + W_4 Z_{n-4} + \cdots,
\label{eq:tile_recursion}
\end{equation}
with $Z_0=1$ and $Z_{n<0}=0$. Combining both vertical edges with $F_{\mathrm{weak}}$ gives $|\widetilde{X}_M(\theta)| \simeq Z_R(\theta)^2 F_{\mathrm{weak}}(\theta)$, and hence $a_1(\theta) \simeq -\ln|Z_R(\theta)|/(2R) + \Delta a_1^{\mathrm{weak}}(\theta)$ with $\Delta a_1^{\mathrm{weak}} \equiv -\ln F_{\mathrm{weak}}/(4R)$. For any $K$-tile $T_y$-invariant truncation of Eq.~\eqref{eq:tile_recursion}, defining $\mathbf{v}_n = (Z_n, \dots, Z_{n-K+1})^T$ casts the recursion into $\mathbf{v}_n = T_K(\theta)\mathbf{v}_{n-1}$ with the $K\times K$ transfer matrix
\begin{equation}
T_K(\theta) = \begin{pmatrix}
W_1 & W_2 & \cdots & W_K \\
1 & 0 & \cdots & 0 \\
\vdots & \ddots & \ddots & \vdots \\
0 & \cdots & 1 & 0
\end{pmatrix},
\end{equation}
whose eigenvalues $\mu_j$ solve $\mu^K = \sum_{q=1}^K W_q \mu^{K-q}$ and yield $Z_R = \sum_j C_j \mu_j^R$, so $a_1^\infty(\theta) = -\frac{1}{2}\ln\max_j|\mu_j(\theta)| + \Delta a_1^{\mathrm{weak}}(\theta)$.

Under spin flip $P = R_x(\pi)$, the singlet ground state is invariant and $P U_{\mathrm{in}}(\theta) P^{-1} = U_{\mathrm{in}}(-\theta)$. At $\theta = \pi$, each intact dimer has integer total spin, so $Q_{\mathrm{in}} \equiv \sum_{i \in \mathrm{in}} S_i^z \in \mathbb{Z}$ and $U_{\mathrm{in}}(-\pi) = U_{\mathrm{in}}(\pi)e^{-2\pi i Q_{\mathrm{in}}} = U_{\mathrm{in}}(\pi)$, while $c(\pi)=0$ reduces each cut-site factor in $Z_n(\pi)$ to $2i S_k$. Because $P$ reverses every $S_k$, we obtain $Z_n(\pi) = (-1)^n Z_n(\pi)$, so $Z_n(\pi) = 0$ for all odd $n$. Substituting $n = 1, 3, 5, \dots$ sequentially into Eq.~\eqref{eq:tile_recursion} (with $Z_0 = 1$) immediately forces all odd-length tile weights to vanish identically:
\begin{equation}
W_1(\pi) = W_3(\pi) = W_5(\pi) = \cdots = 0.
\label{eq:parity_rule}
\end{equation}
For any $K$-tile $T_y$-invariant truncation of Eq.~\eqref{eq:tile_recursion}, Eq.~\eqref{eq:parity_rule} reduces the characteristic equation at $\theta = \pi$ to $1 = \sum_{1 \le p \le K/2} W_{2p}(\pi)/\mu^{2p}$ ($\mu \neq 0$), so nonzero eigenvalues come strictly in $\pm\mu$ pairs. Denoting the dominant pair by $\mu_\pm(\pi) = \pm m$, linear-in-$\delta$ odd tiles ($\delta = \theta - \pi$) shift both roots equally as $\mu_\pm(\pi+\delta) = \pm m - \gamma\delta + O(\delta^2)$ ($\gamma > 0$), splitting their moduli as $|\mu_\pm(\pi+\delta)| = m \mp \gamma\delta + O(\delta^2) = m e^{\mp 2A_\infty\delta + O(\delta^2)}$ with $A_\infty \equiv \gamma/(2m)$. Since $a_1^\infty(\theta) = -\frac{1}{2}\ln\max(|\mu_+|,|\mu_-|) + \Delta a_1^{\mathrm{weak}}(\theta)$, as $l \to \infty$ the dominant branch switches from $|\mu_+|$ ($\delta < 0$) to $|\mu_-|$ ($\delta > 0$), producing the cusp $a_1^\infty(\pi+\delta) = a_1^\infty(\pi) - A_\infty|\delta| + O(\delta^2)$ whose slope jumps from $+A_\infty$ to $-A_\infty$.

This crossing relies on $T_y$ invariance: breaking $T_y$ with alternating vertical couplings $\lambda' \neq \lambda''$ yields alternating tile weights ($W_q' \neq W_q''$), splitting the eigenvalues of the two-step transfer matrix $T_K''(\pi)T_K'(\pi)$, e.g., $T_2''(\pi)T_2'(\pi) = \mathrm{diag}(W_2'', W_2')$ at leading order. The dominant eigenvalue is then unique and gapped across $\theta = \pi$, preventing any branch switch and leaving a smooth $O(\delta^2)$ maximum instead of a $|\delta|$ cusp. At finite even $R$ ($l = 4R$), however, both dominant branches $\mu_+^R$ and $\mu_-^R$ remain comparable near $\theta = \pi$ and interfere with each other, rounding the sharp cusp into a smooth maximum over a window $|\delta| \sim 1/(A_\infty l)$. As $l$ increases, this rounding window shrinks as $1/l$, so the peak becomes progressively sharper and converges to the $|\delta|$ cusp in the $l \to \infty$ limit.

To evaluate the cumulants and $G_0$, note that correlating two cut dimers separated by $d$ rows requires at least $d$ vertical weak bonds, so $\kappa_2(d) = O(\lambda^d)$. By the linked-cluster theorem, each cumulant and $G_0$ are exact to a given order in $\lambda$ on a small finite cluster of $J_2$ dimers. Starting from the $\lambda=0$ singlet product $|0\rangle = \bigotimes_{\langle ij\rangle_2} |s\rangle_{ij}$ [with $|s\rangle = (|\uparrow\downarrow\rangle - |\downarrow\uparrow\rangle)/\sqrt{2}$], we expand the cluster ground state via exact Rayleigh--Schr\"odinger perturbation theory as $|\widetilde{\Psi}\rangle = |0\rangle + \sum_{n=1}^{4}\lambda^n|\psi_n\rangle + O(\lambda^5)$ ($\langle 0|\psi_n\rangle = 0$). Evaluating the weighted averages $\langle\!\langle O\rangle\!\rangle = \langle\widetilde{\Psi}|O U_{\mathrm{in}}|\widetilde{\Psi}\rangle / \langle\widetilde{\Psi}|U_{\mathrm{in}}|\widetilde{\Psi}\rangle$ and the two-dimer interior factor $G_0$ up to the orders required below yields
\begin{align*}
G_0 &= \langle\widetilde{\Psi}|U_{\mathrm{in}}|\widetilde{\Psi}\rangle / \langle\widetilde{\Psi}|\widetilde{\Psi}\rangle = 1 - \frac{\lambda^2}{16}s^2,\\
\kappa_1 &= \langle\!\langle S_1\rangle\!\rangle = -\frac{i}{64}\lambda^2\sin\theta,\\
\kappa_2(1) &= \langle\!\langle S_1 S_2\rangle\!\rangle - \kappa_1^2 \nonumber\\
&\quad = -\frac{1}{8}\lambda - \frac{3}{32}\lambda^2 - \left(\frac{7}{384} + \frac{10}{384}s^2\right)\lambda^3,\\
\kappa_2(2) &= \langle\!\langle S_1 S_3\rangle\!\rangle - \kappa_1^2 = \frac{3}{32}\lambda^2 + \frac{1}{16}\lambda^3,\\
\kappa_2(3) &= \langle\!\langle S_1 S_4\rangle\!\rangle - \kappa_1^2 = -\frac{5}{64}\lambda^3,\\
\kappa_4 &= \langle\!\langle S_1 S_2 S_3 S_4\rangle\!\rangle - \kappa_2(1)^2 \nonumber\\
&\quad - \kappa_2(2)^2 - \kappa_2(1)\kappa_2(3) \nonumber\\
&= -\frac{55}{4096}\lambda^4,
\end{align*}
where the $\lambda^3$ coefficient of $\kappa_4$ vanishes identically [while $\kappa_3 = O(\lambda^4\sin\theta)$ and odd-cumulant terms in $\kappa_4$ enter only at higher order].

From Eq.~\eqref{eq:polymer_gas}, each length-$q$ tile weight $W_q$ sums all unsplittable configurations on $\{1,\dots,q\}$, with each multi-site block $b$ contributing $(2is)^{N_b}\kappa_b$, each remaining unpaired site contributing $c_1 \equiv c + 2is\kappa_1 = c(1+\frac{\lambda^2}{16}s^2)$, and an overall factor $G_0^q$. Near $\theta=\pi$ ($c\to 0$, $W_2 \sim \lambda$), achieving relative $O(\lambda^2)$ accuracy [since $W_3/(W_1 W_2) \sim \lambda$ and $W_4/W_2^2 \sim \lambda^2$] requires retaining tiles up to $K=4$: $W_1 = G_0 c_1 = c + O(\lambda^3)$,
$W_2 = -4s^2\kappa_2(1)G_0^2 = s^2[\frac{\lambda}{2} + \frac{3\lambda^2}{8} + (\frac{7}{96} + \frac{s^2}{24})\lambda^3] + O(\lambda^4)$,
$W_3 = -4c_1 s^2\kappa_2(2)G_0^3 = -c s^2(\frac{3\lambda^2}{8} + \frac{\lambda^3}{4}) + O(\lambda^4)$,
and $W_4 = G_0^4\{16s^4[\kappa_4 + \kappa_2(2)^2 + \kappa_2(1)\kappa_2(3)]_{\lambda^4} - 4s^2 c_1^2\kappa_2(3)\} = \frac{21}{256}\lambda^4 s^4 + \frac{5}{16}\lambda^3 s^2 c^2 + O(\lambda^5)$, where $[\cdots]_{\lambda^4}$ keeps the leading $O(\lambda^4)$ part. As illustrated in Fig.~\ref{fig:edge_tiles}(c), $W_1$ is the single unpaired site $\{1\}$, $W_2$ is the nearest pair $\{1,2\}$, $W_3$ is $\{1,3\}$ straddling unpaired site $2$, and $W_4$ collects the four unsplittable four-site configurations: the four-point block $\{1,2,3,4\}$, crossing pairs $\{1,3\}\{2,4\}$, nested pairs $\{1,4\}\{2,3\}$, and distant pair $\{1,4\}\{2\}\{3\}$ with unpaired sites $2,3$. Along the top and bottom weak-cut edges ($R$ intact vertical boundary pairs in total), the same two-dimer perturbation involves two vertical weak bonds [Fig.~\ref{fig:edge_tiles}(a)] instead of one horizontal bond---doubling the first-order excitation amplitude and quadrupling the $O(\lambda^2)$ shift relative to $G_0$---giving a factor $1 - \frac{\lambda^2}{4}s^2$ per pair in $F_{\mathrm{weak}}$ and thus $\Delta a_1^{\mathrm{weak}}(\theta) = -\ln F_{\mathrm{weak}}/(4R) = \frac{\lambda^2}{16}\sin^2(\theta/2) + O(\lambda^3)$.

For general $\theta \in [0,2\pi]$, $a_1^\infty(\theta)$ and finite-perimeter $a_1(\theta)$ follow directly from the dominant eigenvalue of $T_4(\theta)$ and the recursion Eq.~\eqref{eq:tile_recursion}, respectively. Away from $\theta = \pi$ ($c \neq 0$), iteratively expanding the $T_4(\theta)$ characteristic equation $\mu = W_1 + W_2/\mu + W_3/\mu^2 + W_4/\mu^3$ in powers of $\lambda$ reproduces the smooth perturbative form $a_1^\infty(\theta) = -\frac{1}{2}\ln|\cos(\theta/2)| - \frac{\lambda}{4}\tan^2(\theta/2) + \frac{3\lambda^2}{16}\tan^4(\theta/2) + \frac{\lambda^2}{16}\sin^2(\theta/2) + O(\lambda^3)$. As $\theta \to \pi$, $\tan(\theta/2)$ diverges and this expansion breaks down; instead, $W_1(\pi) = W_3(\pi) = 0$ reduces the $T_4(\pi)$ characteristic equation to $\mu^4 - W_2(\pi)\mu^2 - W_4(\pi) = 0$, giving the closed-form dominant modulus $m^2 = [W_2(\pi) + \sqrt{W_2(\pi)^2 + 4W_4(\pi)}]/2$; expanding $\mu_\pm = \pm m - \gamma\delta$ to $O(\delta)$ yields the linear branch splitting $\gamma = |W_1'(\pi)m^2 + W_3'(\pi)|/[2\sqrt{W_2(\pi)^2 + 4W_4(\pi)}]$. Together with $\Delta a_1^{\mathrm{weak}}(\pi) = \lambda^2/16$, this gives the cusp expansion $a_1^\infty(\pi+\delta) = a_1^\infty(\pi) - A_\infty|\delta| + O(\delta^2)$ with the analytical expressions (achieving uniform $O(\lambda^2)$ accuracy across $[0,2\pi]$)
\begin{align}
a_1^\infty(\pi) &= -\tfrac{1}{4}\ln m^2 + \tfrac{\lambda^2}{16}
= \tfrac{1}{4}\ln\tfrac{2}{\lambda} - \tfrac{3}{16}\lambda - \tfrac{5}{768}\lambda^2 + O(\lambda^3), \nonumber\\
A_\infty &= \tfrac{\gamma}{2m}
= \tfrac{1}{4\sqrt{2\lambda}}\!\left(1 - \tfrac{9}{8}\lambda - \tfrac{5}{96}\lambda^2 + O(\lambda^3)\right).
\label{eq:a1_analytic}
\end{align}
At $g=5$ ($\lambda=0.2$), evaluating the closed-form $T_4$ expressions with the unexpanded $G_0^q$ weights above yields the parameter-free predictions $a_1^\infty(\pi) = 0.5390$ and $A_\infty = 0.310$.

By contrast, for the weak-bond cut [Fig.~\ref{fig:edge_tiles}(b)], every $J_2$ dimer is intact, so no cut spin-$1/2$ sites exist and $U_M(\theta) = U_{\mathrm{in}}(\theta)$ acts solely on integer-spin whole dimers. Because the zeroth-order local weight remains $W_1^{\mathrm{weak}}(\theta)=1$ even at $\theta=\pi$ and $P U_M(\pi) P^{-1} = U_M(\pi)$ imposes no odd-tile vanishing rule, the boundary transfer matrix retains a unique, gapped dominant eigenvalue $\mu_{\max}(\theta) = 1 - O(\lambda^2)$ uniformly across $\theta\in[0,2\pi]$, ensuring analyticity (no cusp) at $\theta=\pi$ within the perturbative regime. Applying the same linked-cluster Rayleigh--Schr\"odinger perturbation expansion up to $O(\lambda^4)$ to $-\ln|\widetilde{X}_M(\theta)|$ on finite boundary-crossing clusters of up to four $J_2$ dimers and dividing by $l=4R$ yields
\begin{align}
a_1^{\mathrm{weak}}(\theta) &= \left(\frac{3}{32}\lambda^2 + \frac{5}{64}\lambda^3 + \frac{2353}{18432}\lambda^4\right)\sin^2(\theta/2) \nonumber\\
&\quad + \frac{9}{1024}\lambda^4\sin^4(\theta/2) + O(\lambda^5),
\label{eq:a1_weak}
\end{align}
giving a smooth angular profile with $a_1^{\mathrm{weak}}(\pi) = 4.593\times 10^{-3}$ at $g=5$, in close agreement with the QMC value $4.620\times 10^{-3}$ in Fig.~\ref{Fig_g5}(d).

The $\theta=\pi$ cusp can be summarized as follows.  A strong-bond cut exposes spin-$1/2$ edge modes, while a weak-bond cut does not.  At $\theta=\pi$, the exposed edge spins enter only through $S^z_k$, and the spin-flip symmetry $P$ assigns a factor $(-1)^{N_{\rm edge}}$ to a boundary segment with $N_{\rm edge}$ exposed spins.  Odd segments therefore vanish, the transfer matrix at $\pi$ reduces to an even-step recursion, and its non-zero eigenvalues form $\pm\mu$ pairs. The dominant pair has equal modulus $m$ at $\pi$, giving $a_1^\infty(\pi)=-\frac14\ln m^2+\Delta a_1^{\rm weak}(\pi)$.  For $\theta=\pi+\delta$, the non-zero $c=-\sin(\delta/2)$ reopens the odd tiles and splits the pair linearly; the resulting switch of the dominant modulus produces the $|\delta|$ cusp with slope $A_\infty=\gamma/(2m)$.  $T_y$ translation invariance is essential: breaking it with alternating weak couplings makes the two parity branches inequivalent and gaps the dominant eigenvalue across $\theta=\pi$, replacing the cusp by a smooth $O(\delta^2)$ maximum. At finite perimeter the two branches interfere and round the cusp over $|\delta|\sim1/(A_\infty l)$, so the sharp singularity is a genuine $l\to\infty$ edge critical phenomenon.  By contrast, the weak-bond cut has no exposed spin-$1/2$, no parity selection rule, and hence no cusp; its smooth $a_1^{\rm weak}(\theta)$ is given in Eq.~\eqref{eq:a1_weak}.

\section{Spin-flip seam QMC algorithm near $\theta = \pi$}
\label{app:seam_qmc}

In standard stochastic series expansion (SSE) simulations of the gapped dimerized phase, evaluating the strong-bond-cut disorder operator directly on sampled $S^z$ configurations measures $\cos(\pi Q_M)=\pm 1$ (unit variance) at $\theta=\pi$, where $Q_M=\sum_{k\in M}S_k^z$; resolving the exponentially small mean $|\widetilde{X}_M(\pi)|\sim e^{-a_1(\pi)l}$ then becomes the central challenge. Achieving a relative uncertainty $\varepsilon$ therefore requires $N_{\mathrm{direct}} \simeq [\varepsilon^2|\widetilde{X}_M(\pi)|^2]^{-1} \sim e^{2a_1(\pi)l}/\varepsilon^2$ independent samples. At $g=5$, where Appendix~\ref{app:edge_theory} gives $a_1^\infty(\pi)\simeq 0.539$, already at $l=48$ the signal drops to $e^{-a_1^\infty(\pi)l}\approx 5.8\times 10^{-12}$ ($N_{\mathrm{direct}}\sim 3\times 10^{22}/\varepsilon^2$), far below the statistical noise floor of direct sampling. Even the improved closed-loop estimator of Eq.~\eqref{eq:loop_estimator} returns $\prod_\ell\cos(\pi m_\ell)\in\{0,\pm 1\}$ at $\theta=\pi$, yielding a nonzero contribution only with exponentially small probability and thus still facing an exponential sampling barrier. Here we propose an exact, spin-flip seam QMC algorithm that removes this exponential barrier at $\theta=\pi$ and resolves $a_1(\theta)$ near $\pi$ without perturbative input.

In finite-temperature SSE, the phase-stripped disorder operator of
Appendix~\ref{app:edge_theory} reads
$\widetilde{X}_M(\theta) = \mathrm{Tr}(e^{-\beta H} e^{i\theta Q_M})/Z$,
with $Q_M = \sum_{k\in M} S_k^z$ and $Z=\mathrm{Tr}\,e^{-\beta H}$.
At $\theta=\pi$, the spin-$1/2$ identity $e^{i\pi S_k^z}=i\sigma_k^z$ gives $e^{i\pi Q_M} = i^{N_M}\prod_{k\in M}\sigma_k^z$ (with $N_M = R^2$ sites in $M$). Because the Heisenberg Hamiltonian in Eq.~(\ref{eq1}) is $SU(2)$ invariant, the global $\pi/2$ spin rotation about the $y$ axis, $U_y = \prod_{k} e^{-i(\pi/4)\sigma_k^y}$, satisfies $U_y H U_y^\dagger = H$ and $U_y \sigma_k^z U_y^\dagger = \sigma_k^x$. By cyclicity of the trace, for any even-cardinality subset $G$ of lattice sites,
\begin{equation}
\mathrm{Tr}\!\left(e^{-\beta H}\prod_{k\in G}\sigma_k^z\right)
= \mathrm{Tr}\!\left(e^{-\beta H}\prod_{k\in G}\sigma_k^x\right).
\label{eq:su2_seam}
\end{equation}
To show that the right-hand side is sign-problem free on our bipartite square lattice (sublattices $A$ and $B$), we decompose $-H = \sum_{b=\langle ij\rangle}(H_{1,b}+H_{2,b}) - C$ with $H_{1,b} = J_b(\frac{1}{4}-S_i^z S_j^z)$, $H_{2,b} = -\frac{J_b}{2}(S_i^+S_j^- + S_i^-S_j^+)$, and $C=\sum_b J_b/4$, where $J_b\in\{J_1,J_2\}$. Applying the Marshall unitary $U_B = \prod_{j\in B}\sigma_j^z$ leaves $H_{1,b}$ unchanged, flips the sign of every bipartite off-diagonal bond operator to $\widetilde{H}_{2,b} \equiv U_B H_{2,b} U_B^\dagger = +\frac{J_b}{2}(S_i^+S_j^- + S_i^-S_j^+)$ so that the shifted Hamiltonian $-\widetilde{H}+C \equiv U_B(-H+C)U_B^\dagger = \sum_b(H_{1,b}+\widetilde{H}_{2,b})$ has non-negative bond matrix elements ($+J_b/2$ on antiparallel spins) in the $S^z$ basis, and transforms the seam operator as $U_B(\prod_{k\in G}\sigma_k^x)U_B^\dagger = (-1)^{N_B(G)}\prod_{k\in G}\sigma_k^x$, where $N_B(G)$ is the number of sites of $G$ on sublattice $B$. Inserting $U_B^\dagger U_B = \mathbf{1}$ into Eq.~(\ref{eq:su2_seam}) and using
trace cyclicity gives
\begin{equation}
\begin{aligned}
\Big\langle \prod_{k\in G}\sigma_k^z \Big\rangle
&= \frac{1}{Z}\,\mathrm{Tr}\!\left[\big(U_B e^{-\beta H} U_B^\dagger\big)\,
   U_B\!\Big(\!\prod_{k\in G}\sigma_k^x\!\Big)U_B^\dagger\right] \\
&= (-1)^{N_B(G)}\frac{\tilde{Z}_G}{Z},
\end{aligned}
\label{eq:seam_sign}
\end{equation}
where $\tilde{Z}_G \equiv \mathrm{Tr}(e^{-\beta\widetilde{H}}\prod_{k\in G}\sigma_k^x) > 0$ (reducing to $Z$ for an empty seam). Expanding $e^{-\beta\widetilde{H}}$ in the $S^z$ basis $\{|\alpha\rangle\}$ with operator strings $S_m=\{(a_p,b_p)\}_{p=1}^m$ padded to length $m$ by $m-n$ identities ($\widetilde{H}_{0,0}=\mathbf{1}$, $\widetilde{H}_{1,b}=H_{1,b}$, and $\widetilde{H}_{2,b}$ the off-diagonal operator defined above) yields
\begin{equation}
\tilde{Z}_G = e^{-\beta C}\!\sum_{\alpha}\sum_{S_m}\frac{\beta^n(m-n)!}{m!}
\langle\alpha^G|\!\prod_{p=m}^{1}\!\widetilde{H}_{a_p,b_p}|\alpha\rangle,
\label{eq:seam_sse}
\end{equation}
where $|\alpha^G\rangle \equiv (\prod_{k\in G}\sigma_k^x)|\alpha\rangle$ is $|\alpha\rangle$ with all spins in $G$ reversed. Every allowed configuration propagates from $|\alpha\rangle$ at $\tau=0^+$ to $|\alpha^G\rangle$ at $\tau=\beta$ (imposing an antiperiodic spin-flip seam on $G$ across $\tau=0$) and carries a strictly positive weight proportional to $\prod_{a_p\neq 0}(J_{b_p}/2)$. Setting $G=M$ turns the exponentially small expectation value into a ratio of two positive partition functions: $|\widetilde{X}_M(\pi)| = \tilde{Z}_M/Z$.

At fixed seam $G$, standard SSE diagonal updates and deterministic loop updates leave $G$ invariant: flipping an entire closed loop switches visited vertices between $H_{1,b}$ and
$\widetilde{H}_{2,b}$ at constant weight $J_b/2$ and reverses both sides of every $\tau=0$ link it crosses. During loop construction, we record the loop label $\mathrm{lid}_k$ of each site's $\tau=0$ link (joining its last and first vertex legs).

To connect different seams, we use a weight-preserving arc toggle. When
two distinct sites $i\neq j$ share a deterministic loop ($\mathrm{lid}_i =
\mathrm{lid}_j$), their $\tau=0$ links split that loop into two arcs. Flipping
all legs along the directed arc from the first leg of $i$ ($\tau=0^+$) to the
$\tau=0$ link of $j$ has three exact properties: (i) every visited vertex has
same-side legs flipped in pairs, preserving antiparallel spins and the SSE
weight; (ii) only the endpoints $i$ and $j$ flip on one side of $\tau=0$
(interior $\tau=0$ links flip on both sides), toggling the seam membership of
$i$ and $j$ ($G \to G'$, adding each site if absent and removing it if
present); and (iii) all loop links and labels $\mathrm{lid}_k$ stay unchanged,
so applying the same ordered toggle $(i,j)$ twice restores the configuration.
Thus, in any extended ensemble weighting seam $G$ by $\Omega(G)>0$, proposing
$(i,j)$ from the loop structure alone and accepting with Metropolis probability
$\min[1,\,\Omega(G')/\Omega(G)]$ obeys exact detailed balance.

Because total $S^z$ conservation forces any allowed seam to have even cardinality, the smallest increment between seams is two sites. We construct a nested sequence $\emptyset = M_0 \subset M_1 \subset \cdots \subset M_n = M$ with $M_k = M_{k-1}\cup\{i_k,j_k\}$ adding one nearest-neighbor pair per step (ensuring frequent loop sharing $\mathrm{lid}_{i_k}=\mathrm{lid}_{j_k}$), requiring $n = N_M/2 = R^2/2 = l^2/32$ steps for an $R\times R$ square (with $N_M=R^2$ and $l=4R$). The target ratio factorizes into $O(1)$ step ratios,
\begin{equation}
|\widetilde{X}_M(\pi)| = \prod_{k=1}^{n} r_k, \qquad
r_k \equiv \frac{\tilde{Z}_{M_k}}{\tilde{Z}_{M_{k-1}}} = \frac{T_k}{w_k T_{k-1}}.
\label{eq:staircase}
\end{equation}
Each step $k$ is simulated independently in the two-seam extended ensemble $\mathcal{Z}_{\mathrm{ext},k} = \tilde{Z}_{M_{k-1}} + w_k\tilde{Z}_{M_k}$: after each SSE sweep, the arc toggle on $(i_k,j_k)$ is proposed with probability $1/2$ and accepted with $\min(1,w_k)$ toward $M_k$ or $\min(1,1/w_k)$ back, recording the numbers of measurements $T_{k-1}, T_k$ spent in each rung. A short pilot run tunes $w_k \approx 1/r_k$ to equalize rung occupancies. Summing independent steps gives $\ln|\widetilde{X}_M(\pi)| = \sum_{k=1}^n \ln r_k$ with propagated variance $\sigma^2(\ln|\widetilde{X}_M(\pi)|) = \sum_{k=1}^n (\sigma_k/r_k)^2$ ($\sigma_k$ being the standard error of $r_k$). Achieving a total logarithmic error $\varepsilon$ allocates variance $\varepsilon^2/n$ per step ($N_{\mathrm{step}}\simeq 4n/\varepsilon^2$), yielding total cost $N_{\mathrm{total}} = 4n^2/\varepsilon^2 \propto l^4/\varepsilon^2$---replacing the exponential barrier of direct sampling with polynomial scaling. Stepping successively through all smaller even squares $R'=2,4,\dots,R$ yields $|\widetilde{X}_{R'}(\pi)|$ for all sizes up to $R$ simultaneously; at $g=5$ on $48\times 48$, $n=288$ steps reach $R=24$ ($l=96$, where $|\widetilde{X}_{24}(\pi)|\sim 10^{-23}$), giving a strong-cut perimeter slope $a_1(\pi)=0.5370(24)$ over the $l=32\text{--}96$ window used in Fig.~\ref{Fig_g5}, in close agreement with the analytical value $a_1^\infty(\pi)=0.5390$ of Appendix~\ref{app:edge_theory}.

To access angles near $\pi$, we write $\theta = \pi - \delta$ ($\delta \ge 0$, using reflection symmetry about $\pi$). Each site operator decomposes as $e^{i(\pi-\delta)S_k^z} = i\cos(\delta/2)\sigma_k^z + \sin(\delta/2)$. Expanding the product over $M$ into terms where a subset $G\subseteq M$ retains $\sigma_k^z$ while the remaining $N_h$ sites take the identity (``holes'' omitted from the seam), noting that odd-$N_h$ terms vanish by global spin-flip symmetry, and applying Eq.~(\ref{eq:seam_sign}) to each remaining seam $G$ gives the exact hole expansion
\begin{equation}
\begin{aligned}
\frac{\widetilde{X}_M(\pi-\delta)}{\widetilde{X}_M(\pi)}
&= \cos^{N_M}\!\left(\frac{\delta}{2}\right) W(t), \\
W(t) &= \sum_{\substack{G\subseteq M\\ N_h\,\mathrm{even}}}
t^{N_h}\, s_G\, \frac{\tilde{Z}_G}{\tilde{Z}_M},
\end{aligned}
\label{eq:hole_expansion}
\end{equation}
where $t \equiv \tan(\delta/2)$ is the hole fugacity and $s_G = (-1)^{N_h/2 + N_{h,B}}$, with $N_{h,B} \equiv N_B(M) - N_B(G)$ the number of holes on sublattice $B$ (e.g., for two holes, $s_G = +1$ on opposite sublattices and $-1$ on the same sublattice).

To measure $W(t)$ continuously near $\theta=\pi$ via sign-free sampling, we simulate a multi-hole extended ensemble weighting each even-$N_h$ seam $G\subseteq M$ by $P(G)\propto y^{N_h}\tilde{Z}_G$ at a fixed sampling fugacity $y\sim\tan(\delta/2)$ chosen to keep the zero-hole sector well sampled. After each SSE sweep, $n_{\mathrm{att}}\sim 2N_M$ arc-toggle attempts draw random pairs $(a,b)\in M$ and, whenever $\mathrm{lid}_a=\mathrm{lid}_b$, toggle their seam membership ($G\to G'$), creating a hole pair ($\Delta N_h=+2$) with probability $\min(1,y^2)$, removing one ($\Delta N_h=-2$) with $\min(1,y^{-2})$, or hopping a hole ($\Delta N_h=0$) with probability $1$. Recording the unsigned visit count $h_u[k]$ and signed sum $h_s[k]$ of $s_G$ in each hole-pair sector $k=N_h/2$ gives $h_u[0]\propto\tilde{Z}_M$ and $h_s[k]/h_u[0]=y^{2k}\sum_{N_h=2k}s_G\tilde{Z}_G/\tilde{Z}_M$, so reweighting each sector from $y$ to any nearby target $t=\tan(\delta/2)$ yields
\begin{equation}
W(t) = \sum_{k\ge 0}\left(\frac{t}{y}\right)^{2k}\frac{h_s[k]}{h_u[0]}.
\label{eq:hole_reweight}
\end{equation}
From Eqs.~(\ref{eq:hole_expansion}) and (\ref{eq:hole_reweight}), the relative decay rate follows directly as
\begin{equation}
a_1(\pi-\delta) - a_1(\pi) = -\frac{1}{l}\!\left[N_M\ln\cos\frac{\delta}{2}+\ln|W(t)|\right].
\label{eq:a1_slope}
\end{equation}
Because the ratio is evaluated relative to $\widetilde{X}_M(\pi)$ within a single chain, the statistical uncertainty of $a_1(\pi-\delta)-a_1(\pi)$ vanishes as $O(\delta^2)$ as $\delta\to 0$; combining a few values of $y$ across the target near-$\pi$ window and adding the staircase value $a_1(\pi)$ yields the absolute curve $a_1(\theta)$ shown in Fig.~\ref{Fig_g5}(c).

The method can be summarized as follows. At $\theta=\pi$ the disorder operator faces an exponential signal-to-noise barrier: the mean is exponentially small while each sample is only $\pm1$. Instead of measuring this small average directly, we rewrite it exactly as a ratio of positive-weight partition functions with a spin-flip seam on the temporal boundary. The seam can be moved locally by weight-preserving arc toggles, the full seam is built up pair by pair in a staircase, and a small deviation from $\theta=\pi$ is treated as a dilute pair of holes in the seam. Thus the exponential signal-to-noise problem is turned into a sign-free sampling problem with polynomial cost, without approximation or perturbative input. The same idea applies more generally: when a target operator can be rotated into a product of $\sigma^z$ operators on a bipartite $SU(2)$-symmetric lattice, one can represent it as a temporal seam, sample the seam with positive weights, move it by local updates, and continue away from the special angle by defect reweighting.

\bibliography{REV}

%apsrev4-2.bst 2019-01-14 (MD) hand-edited version of apsrev4-1.bst
%Control: key (0)
%Control: author (8) initials jnrlst
%Control: editor formatted (1) identically to author
%Control: production of article title (0) allowed
%Control: page (0) single
%Control: year (1) truncated
%Control: production of eprint (0) enabled
\begin{thebibliography}{92}%
\makeatletter
\providecommand \@ifxundefined [1]{%
 \@ifx{#1\undefined}
}%
\providecommand \@ifnum [1]{%
 \ifnum #1\expandafter \@firstoftwo
 \else \expandafter \@secondoftwo
 \fi
}%
\providecommand \@ifx [1]{%
 \ifx #1\expandafter \@firstoftwo
 \else \expandafter \@secondoftwo
 \fi
}%
\providecommand \natexlab [1]{#1}%
\providecommand \enquote  [1]{``#1''}%
\providecommand \bibnamefont  [1]{#1}%
\providecommand \bibfnamefont [1]{#1}%
\providecommand \citenamefont [1]{#1}%
\providecommand \href@noop [0]{\@secondoftwo}%
\providecommand \href [0]{\begingroup \@sanitize@url \@href}%
\providecommand \@href[1]{\@@startlink{#1}\@@href}%
\providecommand \@@href[1]{\endgroup#1\@@endlink}%
\providecommand \@sanitize@url [0]{\catcode `\\12\catcode `\$12\catcode `\&12\catcode `\#12\catcode `\^12\catcode `\_12\catcode `\%12\relax}%
\providecommand \@@startlink[1]{}%
\providecommand \@@endlink[0]{}%
\providecommand \url  [0]{\begingroup\@sanitize@url \@url }%
\providecommand \@url [1]{\endgroup\@href {#1}{\urlprefix }}%
\providecommand \urlprefix  [0]{URL }%
\providecommand \Eprint [0]{\href }%
\providecommand \doibase [0]{https://doi.org/}%
\providecommand \selectlanguage [0]{\@gobble}%
\providecommand \bibinfo  [0]{\@secondoftwo}%
\providecommand \bibfield  [0]{\@secondoftwo}%
\providecommand \translation [1]{[#1]}%
\providecommand \BibitemOpen [0]{}%
\providecommand \bibitemStop [0]{}%
\providecommand \bibitemNoStop [0]{.\EOS\space}%
\providecommand \EOS [0]{\spacefactor3000\relax}%
\providecommand \BibitemShut  [1]{\csname bibitem#1\endcsname}%
\let\auto@bib@innerbib\@empty
%</preamble>
\bibitem [{\citenamefont {Pollmann}\ \emph {et~al.}(2010)\citenamefont {Pollmann}, \citenamefont {Turner}, \citenamefont {Berg},\ and\ \citenamefont {Oshikawa}}]{Pollmann2010Entanglement}%
  \BibitemOpen
  \bibfield  {author} {\bibinfo {author} {\bibfnamefont {F.}~\bibnamefont {Pollmann}}, \bibinfo {author} {\bibfnamefont {A.~M.}\ \bibnamefont {Turner}}, \bibinfo {author} {\bibfnamefont {E.}~\bibnamefont {Berg}},\ and\ \bibinfo {author} {\bibfnamefont {M.}~\bibnamefont {Oshikawa}},\ }\bibfield  {title} {\bibinfo {title} {Entanglement spectrum of a topological phase in one dimension},\ }\href {https://doi.org/10.1103/PhysRevB.81.064439} {\bibfield  {journal} {\bibinfo  {journal} {Phys. Rev. B}\ }\textbf {\bibinfo {volume} {81}},\ \bibinfo {pages} {064439} (\bibinfo {year} {2010})}\BibitemShut {NoStop}%
\bibitem [{\citenamefont {Chen}\ \emph {et~al.}(2013)\citenamefont {Chen}, \citenamefont {Gu}, \citenamefont {Liu},\ and\ \citenamefont {Wen}}]{Chen2013Symmetry}%
  \BibitemOpen
  \bibfield  {author} {\bibinfo {author} {\bibfnamefont {X.}~\bibnamefont {Chen}}, \bibinfo {author} {\bibfnamefont {Z.-C.}\ \bibnamefont {Gu}}, \bibinfo {author} {\bibfnamefont {Z.-X.}\ \bibnamefont {Liu}},\ and\ \bibinfo {author} {\bibfnamefont {X.-G.}\ \bibnamefont {Wen}},\ }\bibfield  {title} {\bibinfo {title} {Symmetry protected topological orders and the group cohomology of their symmetry group},\ }\href {https://doi.org/10.1103/PhysRevB.87.155114} {\bibfield  {journal} {\bibinfo  {journal} {Phys. Rev. B}\ }\textbf {\bibinfo {volume} {87}},\ \bibinfo {pages} {155114} (\bibinfo {year} {2013})}\BibitemShut {NoStop}%
\bibitem [{\citenamefont {Else}\ and\ \citenamefont {Nayak}(2014)}]{Else2014Classifying}%
  \BibitemOpen
  \bibfield  {author} {\bibinfo {author} {\bibfnamefont {D.~V.}\ \bibnamefont {Else}}\ and\ \bibinfo {author} {\bibfnamefont {C.}~\bibnamefont {Nayak}},\ }\bibfield  {title} {\bibinfo {title} {Classifying symmetry-protected topological phases through the anomalous action of the symmetry on the edge},\ }\href {https://doi.org/10.1103/PhysRevB.90.235137} {\bibfield  {journal} {\bibinfo  {journal} {Phys. Rev. B}\ }\textbf {\bibinfo {volume} {90}},\ \bibinfo {pages} {235137} (\bibinfo {year} {2014})}\BibitemShut {NoStop}%
\bibitem [{\citenamefont {Chen}\ \emph {et~al.}(2012)\citenamefont {Chen}, \citenamefont {Gu}, \citenamefont {Liu},\ and\ \citenamefont {Wen}}]{Chen2012Symmetry}%
  \BibitemOpen
  \bibfield  {author} {\bibinfo {author} {\bibfnamefont {X.}~\bibnamefont {Chen}}, \bibinfo {author} {\bibfnamefont {Z.-C.}\ \bibnamefont {Gu}}, \bibinfo {author} {\bibfnamefont {Z.-X.}\ \bibnamefont {Liu}},\ and\ \bibinfo {author} {\bibfnamefont {X.-G.}\ \bibnamefont {Wen}},\ }\bibfield  {title} {\bibinfo {title} {Symmetry-protected topological orders in interacting bosonic systems},\ }\href {https://doi.org/10.1126/science.1227224} {\bibfield  {journal} {\bibinfo  {journal} {Science}\ }\textbf {\bibinfo {volume} {338}},\ \bibinfo {pages} {1604} (\bibinfo {year} {2012})}\BibitemShut {NoStop}%
\bibitem [{\citenamefont {Senthil}(2015)}]{Senthil2015Symmetry}%
  \BibitemOpen
  \bibfield  {author} {\bibinfo {author} {\bibfnamefont {T.}~\bibnamefont {Senthil}},\ }\bibfield  {title} {\bibinfo {title} {Symmetry-protected topological phases of quantum matter},\ }\href {https://doi.org/10.1146/annurev-conmatphys-031214-014740} {\bibfield  {journal} {\bibinfo  {journal} {Annu. Rev. Condens. Matter Phys.}\ }\textbf {\bibinfo {volume} {6}},\ \bibinfo {pages} {299} (\bibinfo {year} {2015})}\BibitemShut {NoStop}%
\bibitem [{\citenamefont {Pollmann}\ \emph {et~al.}(2012)\citenamefont {Pollmann}, \citenamefont {Berg}, \citenamefont {Turner},\ and\ \citenamefont {Oshikawa}}]{Pollmann2012Symmetry}%
  \BibitemOpen
  \bibfield  {author} {\bibinfo {author} {\bibfnamefont {F.}~\bibnamefont {Pollmann}}, \bibinfo {author} {\bibfnamefont {E.}~\bibnamefont {Berg}}, \bibinfo {author} {\bibfnamefont {A.~M.}\ \bibnamefont {Turner}},\ and\ \bibinfo {author} {\bibfnamefont {M.}~\bibnamefont {Oshikawa}},\ }\bibfield  {title} {\bibinfo {title} {Symmetry protection of topological phases in one-dimensional quantum spin systems},\ }\href {https://doi.org/10.1103/PhysRevB.85.075125} {\bibfield  {journal} {\bibinfo  {journal} {Phys. Rev. B}\ }\textbf {\bibinfo {volume} {85}},\ \bibinfo {pages} {075125} (\bibinfo {year} {2012})}\BibitemShut {NoStop}%
\bibitem [{\citenamefont {Vishwanath}\ and\ \citenamefont {Senthil}(2013)}]{Vishwanath2013Physics}%
  \BibitemOpen
  \bibfield  {author} {\bibinfo {author} {\bibfnamefont {A.}~\bibnamefont {Vishwanath}}\ and\ \bibinfo {author} {\bibfnamefont {T.}~\bibnamefont {Senthil}},\ }\bibfield  {title} {\bibinfo {title} {Physics of three-dimensional bosonic topological insulators: Surface-deconfined criticality and quantized magnetoelectric effect},\ }\href {https://doi.org/10.1103/PhysRevX.3.011016} {\bibfield  {journal} {\bibinfo  {journal} {Phys. Rev. X}\ }\textbf {\bibinfo {volume} {3}},\ \bibinfo {pages} {011016} (\bibinfo {year} {2013})}\BibitemShut {NoStop}%
\bibitem [{\citenamefont {Scaffidi}\ \emph {et~al.}(2017)\citenamefont {Scaffidi}, \citenamefont {Parker},\ and\ \citenamefont {Vasseur}}]{Scaffidi2017Gapless}%
  \BibitemOpen
  \bibfield  {author} {\bibinfo {author} {\bibfnamefont {T.}~\bibnamefont {Scaffidi}}, \bibinfo {author} {\bibfnamefont {D.~E.}\ \bibnamefont {Parker}},\ and\ \bibinfo {author} {\bibfnamefont {R.}~\bibnamefont {Vasseur}},\ }\bibfield  {title} {\bibinfo {title} {Gapless symmetry-protected topological order},\ }\href {https://doi.org/10.1103/PhysRevX.7.041048} {\bibfield  {journal} {\bibinfo  {journal} {Phys. Rev. X}\ }\textbf {\bibinfo {volume} {7}},\ \bibinfo {pages} {041048} (\bibinfo {year} {2017})}\BibitemShut {NoStop}%
\bibitem [{\citenamefont {Parker}\ \emph {et~al.}(2018)\citenamefont {Parker}, \citenamefont {Scaffidi},\ and\ \citenamefont {Vasseur}}]{Parker2018Topological}%
  \BibitemOpen
  \bibfield  {author} {\bibinfo {author} {\bibfnamefont {D.~E.}\ \bibnamefont {Parker}}, \bibinfo {author} {\bibfnamefont {T.}~\bibnamefont {Scaffidi}},\ and\ \bibinfo {author} {\bibfnamefont {R.}~\bibnamefont {Vasseur}},\ }\bibfield  {title} {\bibinfo {title} {Topological {Luttinger} liquids from decorated domain walls},\ }\href {https://doi.org/10.1103/PhysRevB.97.165114} {\bibfield  {journal} {\bibinfo  {journal} {Phys. Rev. B}\ }\textbf {\bibinfo {volume} {97}},\ \bibinfo {pages} {165114} (\bibinfo {year} {2018})}\BibitemShut {NoStop}%
\bibitem [{\citenamefont {Verresen}\ \emph {et~al.}(2021)\citenamefont {Verresen}, \citenamefont {Thorngren}, \citenamefont {Jones},\ and\ \citenamefont {Pollmann}}]{Verresen2021Gapless}%
  \BibitemOpen
  \bibfield  {author} {\bibinfo {author} {\bibfnamefont {R.}~\bibnamefont {Verresen}}, \bibinfo {author} {\bibfnamefont {R.}~\bibnamefont {Thorngren}}, \bibinfo {author} {\bibfnamefont {N.~G.}\ \bibnamefont {Jones}},\ and\ \bibinfo {author} {\bibfnamefont {F.}~\bibnamefont {Pollmann}},\ }\bibfield  {title} {\bibinfo {title} {Gapless topological phases and symmetry-enriched quantum criticality},\ }\href {https://doi.org/10.1103/PhysRevX.11.041059} {\bibfield  {journal} {\bibinfo  {journal} {Phys. Rev. X}\ }\textbf {\bibinfo {volume} {11}},\ \bibinfo {pages} {041059} (\bibinfo {year} {2021})}\BibitemShut {NoStop}%
\bibitem [{\citenamefont {Thorngren}\ \emph {et~al.}(2021)\citenamefont {Thorngren}, \citenamefont {Vishwanath},\ and\ \citenamefont {Verresen}}]{Thorngren2021Intrinsically}%
  \BibitemOpen
  \bibfield  {author} {\bibinfo {author} {\bibfnamefont {R.}~\bibnamefont {Thorngren}}, \bibinfo {author} {\bibfnamefont {A.}~\bibnamefont {Vishwanath}},\ and\ \bibinfo {author} {\bibfnamefont {R.}~\bibnamefont {Verresen}},\ }\bibfield  {title} {\bibinfo {title} {Intrinsically gapless topological phases},\ }\href {https://doi.org/10.1103/PhysRevB.104.075132} {\bibfield  {journal} {\bibinfo  {journal} {Phys. Rev. B}\ }\textbf {\bibinfo {volume} {104}},\ \bibinfo {pages} {075132} (\bibinfo {year} {2021})}\BibitemShut {NoStop}%
\bibitem [{\citenamefont {Yu}\ \emph {et~al.}(2026)\citenamefont {Yu}, \citenamefont {Xu},\ and\ \citenamefont {Lin}}]{yu2026topological}%
  \BibitemOpen
  \bibfield  {author} {\bibinfo {author} {\bibfnamefont {X.-J.}\ \bibnamefont {Yu}}, \bibinfo {author} {\bibfnamefont {L.}~\bibnamefont {Xu}},\ and\ \bibinfo {author} {\bibfnamefont {H.-Q.}\ \bibnamefont {Lin}},\ }\bibfield  {title} {\bibinfo {title} {Topological physics in quantum critical systems},\ }\href@noop {} {\bibfield  {journal} {\bibinfo  {journal} {Phys. Rep.}\ }\textbf {\bibinfo {volume} {1160}},\ \bibinfo {pages} {1} (\bibinfo {year} {2026})}\BibitemShut {NoStop}%
\bibitem [{\citenamefont {Browaeys}\ and\ \citenamefont {Lahaye}(2020)}]{Browaeys2020Many}%
  \BibitemOpen
  \bibfield  {author} {\bibinfo {author} {\bibfnamefont {A.}~\bibnamefont {Browaeys}}\ and\ \bibinfo {author} {\bibfnamefont {T.}~\bibnamefont {Lahaye}},\ }\bibfield  {title} {\bibinfo {title} {Many-body physics with individually controlled {Rydberg} atoms},\ }\href {https://doi.org/10.1038/s41567-019-0733-z} {\bibfield  {journal} {\bibinfo  {journal} {Nat. Phys.}\ }\textbf {\bibinfo {volume} {16}},\ \bibinfo {pages} {132} (\bibinfo {year} {2020})}\BibitemShut {NoStop}%
\bibitem [{\citenamefont {Barredo}\ \emph {et~al.}(2016)\citenamefont {Barredo}, \citenamefont {de~L{\'e}s{\'e}leuc}, \citenamefont {Lienhard}, \citenamefont {Lahaye},\ and\ \citenamefont {Browaeys}}]{Daniel2016An}%
  \BibitemOpen
  \bibfield  {author} {\bibinfo {author} {\bibfnamefont {D.}~\bibnamefont {Barredo}}, \bibinfo {author} {\bibfnamefont {S.}~\bibnamefont {de~L{\'e}s{\'e}leuc}}, \bibinfo {author} {\bibfnamefont {V.}~\bibnamefont {Lienhard}}, \bibinfo {author} {\bibfnamefont {T.}~\bibnamefont {Lahaye}},\ and\ \bibinfo {author} {\bibfnamefont {A.}~\bibnamefont {Browaeys}},\ }\bibfield  {title} {\bibinfo {title} {An atom-by-atom assembler of defect-free arbitrary two-dimensional atomic arrays},\ }\href {https://doi.org/10.1126/science.aah3778} {\bibfield  {journal} {\bibinfo  {journal} {Science}\ }\textbf {\bibinfo {volume} {354}},\ \bibinfo {pages} {1021} (\bibinfo {year} {2016})}\BibitemShut {NoStop}%
\bibitem [{\citenamefont {Endres}\ \emph {et~al.}(2016)\citenamefont {Endres}, \citenamefont {Bernien}, \citenamefont {Keesling}, \citenamefont {Levine}, \citenamefont {Anschuetz}, \citenamefont {Krajenbrink}, \citenamefont {Senko}, \citenamefont {Vuleti{\'c}}, \citenamefont {Greiner},\ and\ \citenamefont {Lukin}}]{Manuel2016Atom}%
  \BibitemOpen
  \bibfield  {author} {\bibinfo {author} {\bibfnamefont {M.}~\bibnamefont {Endres}}, \bibinfo {author} {\bibfnamefont {H.}~\bibnamefont {Bernien}}, \bibinfo {author} {\bibfnamefont {A.}~\bibnamefont {Keesling}}, \bibinfo {author} {\bibfnamefont {H.}~\bibnamefont {Levine}}, \bibinfo {author} {\bibfnamefont {E.~R.}\ \bibnamefont {Anschuetz}}, \bibinfo {author} {\bibfnamefont {A.}~\bibnamefont {Krajenbrink}}, \bibinfo {author} {\bibfnamefont {C.}~\bibnamefont {Senko}}, \bibinfo {author} {\bibfnamefont {V.}~\bibnamefont {Vuleti{\'c}}}, \bibinfo {author} {\bibfnamefont {M.}~\bibnamefont {Greiner}},\ and\ \bibinfo {author} {\bibfnamefont {M.~D.}\ \bibnamefont {Lukin}},\ }\bibfield  {title} {\bibinfo {title} {Atom-by-atom assembly of defect-free one-dimensional cold atom arrays},\ }\href {https://doi.org/10.1126/science.aah3752} {\bibfield  {journal} {\bibinfo  {journal} {Science}\ }\textbf {\bibinfo {volume} {354}},\ \bibinfo {pages} {1024} (\bibinfo {year} {2016})}\BibitemShut {NoStop}%
\bibitem [{\citenamefont {Kim}\ \emph {et~al.}(2016)\citenamefont {Kim}, \citenamefont {Lee}, \citenamefont {Lee}, \citenamefont {Jo}, \citenamefont {Song},\ and\ \citenamefont {Ahn}}]{Kim2016In}%
  \BibitemOpen
  \bibfield  {author} {\bibinfo {author} {\bibfnamefont {H.}~\bibnamefont {Kim}}, \bibinfo {author} {\bibfnamefont {W.}~\bibnamefont {Lee}}, \bibinfo {author} {\bibfnamefont {H.-g.}\ \bibnamefont {Lee}}, \bibinfo {author} {\bibfnamefont {H.}~\bibnamefont {Jo}}, \bibinfo {author} {\bibfnamefont {Y.}~\bibnamefont {Song}},\ and\ \bibinfo {author} {\bibfnamefont {J.}~\bibnamefont {Ahn}},\ }\bibfield  {title} {\bibinfo {title} {In situ single-atom array synthesis using dynamic holographic optical tweezers},\ }\href {https://doi.org/10.1038/ncomms13317} {\bibfield  {journal} {\bibinfo  {journal} {Nat. Commun.}\ }\textbf {\bibinfo {volume} {7}},\ \bibinfo {pages} {13317} (\bibinfo {year} {2016})}\BibitemShut {NoStop}%
\bibitem [{\citenamefont {Labuhn}\ \emph {et~al.}(2016)\citenamefont {Labuhn}, \citenamefont {Barredo}, \citenamefont {Ravets}, \citenamefont {de~L{\'e}s{\'e}leuc}, \citenamefont {Macr{\`i}}, \citenamefont {Lahaye},\ and\ \citenamefont {Browaeys}}]{Labuhn2016Tunable}%
  \BibitemOpen
  \bibfield  {author} {\bibinfo {author} {\bibfnamefont {H.}~\bibnamefont {Labuhn}}, \bibinfo {author} {\bibfnamefont {D.}~\bibnamefont {Barredo}}, \bibinfo {author} {\bibfnamefont {S.}~\bibnamefont {Ravets}}, \bibinfo {author} {\bibfnamefont {S.}~\bibnamefont {de~L{\'e}s{\'e}leuc}}, \bibinfo {author} {\bibfnamefont {T.}~\bibnamefont {Macr{\`i}}}, \bibinfo {author} {\bibfnamefont {T.}~\bibnamefont {Lahaye}},\ and\ \bibinfo {author} {\bibfnamefont {A.}~\bibnamefont {Browaeys}},\ }\bibfield  {title} {\bibinfo {title} {Tunable two-dimensional arrays of single {Rydberg} atoms for realizing quantum {Ising} models},\ }\href {https://doi.org/10.1038/nature18274} {\bibfield  {journal} {\bibinfo  {journal} {Nature}\ }\textbf {\bibinfo {volume} {534}},\ \bibinfo {pages} {667} (\bibinfo {year} {2016})}\BibitemShut {NoStop}%
\bibitem [{\citenamefont {Barredo}\ \emph {et~al.}(2018)\citenamefont {Barredo}, \citenamefont {Lienhard}, \citenamefont {de~L{\'e}s{\'e}leuc}, \citenamefont {Lahaye},\ and\ \citenamefont {Browaeys}}]{Barredo2018Synthetic}%
  \BibitemOpen
  \bibfield  {author} {\bibinfo {author} {\bibfnamefont {D.}~\bibnamefont {Barredo}}, \bibinfo {author} {\bibfnamefont {V.}~\bibnamefont {Lienhard}}, \bibinfo {author} {\bibfnamefont {S.}~\bibnamefont {de~L{\'e}s{\'e}leuc}}, \bibinfo {author} {\bibfnamefont {T.}~\bibnamefont {Lahaye}},\ and\ \bibinfo {author} {\bibfnamefont {A.}~\bibnamefont {Browaeys}},\ }\bibfield  {title} {\bibinfo {title} {Synthetic three-dimensional atomic structures assembled atom by atom},\ }\href {https://doi.org/10.1038/s41586-018-0450-2} {\bibfield  {journal} {\bibinfo  {journal} {Nature}\ }\textbf {\bibinfo {volume} {561}},\ \bibinfo {pages} {79} (\bibinfo {year} {2018})}\BibitemShut {NoStop}%
\bibitem [{\citenamefont {Schymik}\ \emph {et~al.}(2020)\citenamefont {Schymik}, \citenamefont {Lienhard}, \citenamefont {Barredo}, \citenamefont {Scholl}, \citenamefont {Williams}, \citenamefont {Browaeys},\ and\ \citenamefont {Lahaye}}]{Schymik2020Enhanced}%
  \BibitemOpen
  \bibfield  {author} {\bibinfo {author} {\bibfnamefont {K.-N.}\ \bibnamefont {Schymik}}, \bibinfo {author} {\bibfnamefont {V.}~\bibnamefont {Lienhard}}, \bibinfo {author} {\bibfnamefont {D.}~\bibnamefont {Barredo}}, \bibinfo {author} {\bibfnamefont {P.}~\bibnamefont {Scholl}}, \bibinfo {author} {\bibfnamefont {H.}~\bibnamefont {Williams}}, \bibinfo {author} {\bibfnamefont {A.}~\bibnamefont {Browaeys}},\ and\ \bibinfo {author} {\bibfnamefont {T.}~\bibnamefont {Lahaye}},\ }\bibfield  {title} {\bibinfo {title} {Enhanced atom-by-atom assembly of arbitrary tweezer arrays},\ }\href {https://doi.org/10.1103/PhysRevA.102.063107} {\bibfield  {journal} {\bibinfo  {journal} {Phys. Rev. A}\ }\textbf {\bibinfo {volume} {102}},\ \bibinfo {pages} {063107} (\bibinfo {year} {2020})}\BibitemShut {NoStop}%
\bibitem [{\citenamefont {Ebadi}\ \emph {et~al.}(2021)\citenamefont {Ebadi}, \citenamefont {Wang}, \citenamefont {Levine}, \citenamefont {Keesling}, \citenamefont {Semeghini}, \citenamefont {Omran}, \citenamefont {Bluvstein}, \citenamefont {Samajdar}, \citenamefont {Pichler}, \citenamefont {Ho}, \citenamefont {Choi}, \citenamefont {Sachdev}, \citenamefont {Greiner}, \citenamefont {Vuleti{\'{c}}},\ and\ \citenamefont {Lukin}}]{Ebadi2021Quantum}%
  \BibitemOpen
  \bibfield  {author} {\bibinfo {author} {\bibfnamefont {S.}~\bibnamefont {Ebadi}}, \bibinfo {author} {\bibfnamefont {T.~T.}\ \bibnamefont {Wang}}, \bibinfo {author} {\bibfnamefont {H.}~\bibnamefont {Levine}}, \bibinfo {author} {\bibfnamefont {A.}~\bibnamefont {Keesling}}, \bibinfo {author} {\bibfnamefont {G.}~\bibnamefont {Semeghini}}, \bibinfo {author} {\bibfnamefont {A.}~\bibnamefont {Omran}}, \bibinfo {author} {\bibfnamefont {D.}~\bibnamefont {Bluvstein}}, \bibinfo {author} {\bibfnamefont {R.}~\bibnamefont {Samajdar}}, \bibinfo {author} {\bibfnamefont {H.}~\bibnamefont {Pichler}}, \bibinfo {author} {\bibfnamefont {W.~W.}\ \bibnamefont {Ho}}, \bibinfo {author} {\bibfnamefont {S.}~\bibnamefont {Choi}}, \bibinfo {author} {\bibfnamefont {S.}~\bibnamefont {Sachdev}}, \bibinfo {author} {\bibfnamefont {M.}~\bibnamefont {Greiner}}, \bibinfo {author} {\bibfnamefont {V.}~\bibnamefont {Vuleti{\'{c}}}},\ and\ \bibinfo {author} {\bibfnamefont {M.~D.}\ \bibnamefont {Lukin}},\ }\bibfield  {title} {\bibinfo {title}
  {Quantum phases of matter on a 256-atom programmable quantum simulator},\ }\href {https://doi.org/10.1038/s41586-021-03582-4} {\bibfield  {journal} {\bibinfo  {journal} {Nature}\ }\textbf {\bibinfo {volume} {595}},\ \bibinfo {pages} {227} (\bibinfo {year} {2021})}\BibitemShut {NoStop}%
\bibitem [{\citenamefont {Scholl}\ \emph {et~al.}(2021)\citenamefont {Scholl}, \citenamefont {Schuler}, \citenamefont {Williams}, \citenamefont {Eberharter}, \citenamefont {Barredo}, \citenamefont {Schymik}, \citenamefont {Lienhard}, \citenamefont {Henry}, \citenamefont {Lang}, \citenamefont {Lahaye}, \citenamefont {L{\"a}uchli},\ and\ \citenamefont {Browaeys}}]{Scholl2021Quantum}%
  \BibitemOpen
  \bibfield  {author} {\bibinfo {author} {\bibfnamefont {P.}~\bibnamefont {Scholl}}, \bibinfo {author} {\bibfnamefont {M.}~\bibnamefont {Schuler}}, \bibinfo {author} {\bibfnamefont {H.~J.}\ \bibnamefont {Williams}}, \bibinfo {author} {\bibfnamefont {A.~A.}\ \bibnamefont {Eberharter}}, \bibinfo {author} {\bibfnamefont {D.}~\bibnamefont {Barredo}}, \bibinfo {author} {\bibfnamefont {K.-N.}\ \bibnamefont {Schymik}}, \bibinfo {author} {\bibfnamefont {V.}~\bibnamefont {Lienhard}}, \bibinfo {author} {\bibfnamefont {L.-P.}\ \bibnamefont {Henry}}, \bibinfo {author} {\bibfnamefont {T.~C.}\ \bibnamefont {Lang}}, \bibinfo {author} {\bibfnamefont {T.}~\bibnamefont {Lahaye}}, \bibinfo {author} {\bibfnamefont {A.~M.}\ \bibnamefont {L{\"a}uchli}},\ and\ \bibinfo {author} {\bibfnamefont {A.}~\bibnamefont {Browaeys}},\ }\bibfield  {title} {\bibinfo {title} {Quantum simulation of {2D} antiferromagnets with hundreds of {Rydberg} atoms},\ }\href {https://doi.org/10.1038/s41586-021-03585-1} {\bibfield  {journal} {\bibinfo
  {journal} {Nature}\ }\textbf {\bibinfo {volume} {595}},\ \bibinfo {pages} {233} (\bibinfo {year} {2021})}\BibitemShut {NoStop}%
\bibitem [{\citenamefont {Semeghini}\ \emph {et~al.}(2021)\citenamefont {Semeghini}, \citenamefont {Levine}, \citenamefont {Keesling}, \citenamefont {Ebadi}, \citenamefont {Wang}, \citenamefont {Bluvstein}, \citenamefont {Verresen}, \citenamefont {Pichler}, \citenamefont {Kalinowski}, \citenamefont {Samajdar}, \citenamefont {Omran}, \citenamefont {Sachdev}, \citenamefont {Vishwanath}, \citenamefont {Greiner}, \citenamefont {Vuleti{\'c}},\ and\ \citenamefont {Lukin}}]{Semeghini2021Probing}%
  \BibitemOpen
  \bibfield  {author} {\bibinfo {author} {\bibfnamefont {G.}~\bibnamefont {Semeghini}}, \bibinfo {author} {\bibfnamefont {H.}~\bibnamefont {Levine}}, \bibinfo {author} {\bibfnamefont {A.}~\bibnamefont {Keesling}}, \bibinfo {author} {\bibfnamefont {S.}~\bibnamefont {Ebadi}}, \bibinfo {author} {\bibfnamefont {T.~T.}\ \bibnamefont {Wang}}, \bibinfo {author} {\bibfnamefont {D.}~\bibnamefont {Bluvstein}}, \bibinfo {author} {\bibfnamefont {R.}~\bibnamefont {Verresen}}, \bibinfo {author} {\bibfnamefont {H.}~\bibnamefont {Pichler}}, \bibinfo {author} {\bibfnamefont {M.}~\bibnamefont {Kalinowski}}, \bibinfo {author} {\bibfnamefont {R.}~\bibnamefont {Samajdar}}, \bibinfo {author} {\bibfnamefont {A.}~\bibnamefont {Omran}}, \bibinfo {author} {\bibfnamefont {S.}~\bibnamefont {Sachdev}}, \bibinfo {author} {\bibfnamefont {A.}~\bibnamefont {Vishwanath}}, \bibinfo {author} {\bibfnamefont {M.}~\bibnamefont {Greiner}}, \bibinfo {author} {\bibfnamefont {V.}~\bibnamefont {Vuleti{\'c}}},\ and\ \bibinfo {author} {\bibfnamefont
  {M.~D.}\ \bibnamefont {Lukin}},\ }\bibfield  {title} {\bibinfo {title} {Probing topological spin liquids on a programmable quantum simulator},\ }\href {https://doi.org/10.1126/science.abi8794} {\bibfield  {journal} {\bibinfo  {journal} {Science}\ }\textbf {\bibinfo {volume} {374}},\ \bibinfo {pages} {1242} (\bibinfo {year} {2021})}\BibitemShut {NoStop}%
\bibitem [{\citenamefont {Whitlock}\ \emph {et~al.}(2017)\citenamefont {Whitlock}, \citenamefont {Glaetzle},\ and\ \citenamefont {Hannaford}}]{Whitlock2017Simulating}%
  \BibitemOpen
  \bibfield  {author} {\bibinfo {author} {\bibfnamefont {S.}~\bibnamefont {Whitlock}}, \bibinfo {author} {\bibfnamefont {A.~W.}\ \bibnamefont {Glaetzle}},\ and\ \bibinfo {author} {\bibfnamefont {P.}~\bibnamefont {Hannaford}},\ }\bibfield  {title} {\bibinfo {title} {Simulating quantum spin models using {Rydberg}-excited atomic ensembles in magnetic microtrap arrays},\ }\href {https://doi.org/10.1088/1361-6455/aa6149} {\bibfield  {journal} {\bibinfo  {journal} {J. Phys. B: At. Mol. Opt. Phys.}\ }\textbf {\bibinfo {volume} {50}},\ \bibinfo {pages} {074001} (\bibinfo {year} {2017})}\BibitemShut {NoStop}%
\bibitem [{\citenamefont {Chen}\ \emph {et~al.}(2025)\citenamefont {Chen}, \citenamefont {Qi}, \citenamefont {Yan},\ and\ \citenamefont {Li}}]{Chen2025Double}%
  \BibitemOpen
  \bibfield  {author} {\bibinfo {author} {\bibfnamefont {K.}~\bibnamefont {Chen}}, \bibinfo {author} {\bibfnamefont {Y.}~\bibnamefont {Qi}}, \bibinfo {author} {\bibfnamefont {Z.}~\bibnamefont {Yan}},\ and\ \bibinfo {author} {\bibfnamefont {X.}~\bibnamefont {Li}},\ }\bibfield  {title} {\bibinfo {title} {Double supersolid phase in a bosonic {$t$-$J$-$V$} model with {Rydberg} atoms},\ }\href {https://doi.org/10.1103/fg7f-zvtt} {\bibfield  {journal} {\bibinfo  {journal} {Phys. Rev. Lett.}\ }\textbf {\bibinfo {volume} {135}},\ \bibinfo {pages} {266003} (\bibinfo {year} {2025})}\BibitemShut {NoStop}%
\bibitem [{\citenamefont {Scholl}\ \emph {et~al.}(2022)\citenamefont {Scholl}, \citenamefont {Williams}, \citenamefont {Bornet}, \citenamefont {Wallner}, \citenamefont {Barredo}, \citenamefont {Henriet}, \citenamefont {Signoles}, \citenamefont {Hainaut}, \citenamefont {Franz}, \citenamefont {Geier}, \citenamefont {Tebben}, \citenamefont {Salzinger}, \citenamefont {Z{\"u}rn}, \citenamefont {Lahaye}, \citenamefont {Weidem{\"u}ller},\ and\ \citenamefont {Browaeys}}]{Scholl2022Microwave}%
  \BibitemOpen
  \bibfield  {author} {\bibinfo {author} {\bibfnamefont {P.}~\bibnamefont {Scholl}}, \bibinfo {author} {\bibfnamefont {H.~J.}\ \bibnamefont {Williams}}, \bibinfo {author} {\bibfnamefont {G.}~\bibnamefont {Bornet}}, \bibinfo {author} {\bibfnamefont {F.}~\bibnamefont {Wallner}}, \bibinfo {author} {\bibfnamefont {D.}~\bibnamefont {Barredo}}, \bibinfo {author} {\bibfnamefont {L.}~\bibnamefont {Henriet}}, \bibinfo {author} {\bibfnamefont {A.}~\bibnamefont {Signoles}}, \bibinfo {author} {\bibfnamefont {C.}~\bibnamefont {Hainaut}}, \bibinfo {author} {\bibfnamefont {T.}~\bibnamefont {Franz}}, \bibinfo {author} {\bibfnamefont {S.}~\bibnamefont {Geier}}, \bibinfo {author} {\bibfnamefont {A.}~\bibnamefont {Tebben}}, \bibinfo {author} {\bibfnamefont {A.}~\bibnamefont {Salzinger}}, \bibinfo {author} {\bibfnamefont {G.}~\bibnamefont {Z{\"u}rn}}, \bibinfo {author} {\bibfnamefont {T.}~\bibnamefont {Lahaye}}, \bibinfo {author} {\bibfnamefont {M.}~\bibnamefont {Weidem{\"u}ller}},\ and\ \bibinfo {author} {\bibfnamefont
  {A.}~\bibnamefont {Browaeys}},\ }\bibfield  {title} {\bibinfo {title} {Microwave engineering of programmable {$XXZ$} {Hamiltonians} in arrays of {Rydberg} atoms},\ }\href {https://doi.org/10.1103/PRXQuantum.3.020303} {\bibfield  {journal} {\bibinfo  {journal} {PRX Quantum}\ }\textbf {\bibinfo {volume} {3}},\ \bibinfo {pages} {020303} (\bibinfo {year} {2022})}\BibitemShut {NoStop}%
\bibitem [{\citenamefont {Emperauger}\ \emph {et~al.}(2025{\natexlab{a}})\citenamefont {Emperauger}, \citenamefont {Qiao}, \citenamefont {Bornet}, \citenamefont {Chen}, \citenamefont {Martin}, \citenamefont {Chew}, \citenamefont {G{\'e}ly}, \citenamefont {Klein}, \citenamefont {Barredo}, \citenamefont {Browaeys},\ and\ \citenamefont {Lahaye}}]{Emperauger2025Benchmarking}%
  \BibitemOpen
  \bibfield  {author} {\bibinfo {author} {\bibfnamefont {G.}~\bibnamefont {Emperauger}}, \bibinfo {author} {\bibfnamefont {M.}~\bibnamefont {Qiao}}, \bibinfo {author} {\bibfnamefont {G.}~\bibnamefont {Bornet}}, \bibinfo {author} {\bibfnamefont {C.}~\bibnamefont {Chen}}, \bibinfo {author} {\bibfnamefont {R.}~\bibnamefont {Martin}}, \bibinfo {author} {\bibfnamefont {Y.~T.}\ \bibnamefont {Chew}}, \bibinfo {author} {\bibfnamefont {B.}~\bibnamefont {G{\'e}ly}}, \bibinfo {author} {\bibfnamefont {L.}~\bibnamefont {Klein}}, \bibinfo {author} {\bibfnamefont {D.}~\bibnamefont {Barredo}}, \bibinfo {author} {\bibfnamefont {A.}~\bibnamefont {Browaeys}},\ and\ \bibinfo {author} {\bibfnamefont {T.}~\bibnamefont {Lahaye}},\ }\bibfield  {title} {\bibinfo {title} {Benchmarking direct and indirect dipolar spin-exchange interactions between two {Rydberg} atoms},\ }\href {https://doi.org/10.1103/PhysRevA.111.062806} {\bibfield  {journal} {\bibinfo  {journal} {Phys. Rev. A}\ }\textbf {\bibinfo {volume} {111}},\ \bibinfo {pages}
  {062806} (\bibinfo {year} {2025}{\natexlab{a}})}\BibitemShut {NoStop}%
\bibitem [{\citenamefont {Qiao}\ \emph {et~al.}(2025)\citenamefont {Qiao}, \citenamefont {Emperauger}, \citenamefont {Chen}, \citenamefont {Homeier}, \citenamefont {Hollerith}, \citenamefont {Bornet}, \citenamefont {Martin}, \citenamefont {G{\'e}ly}, \citenamefont {Klein}, \citenamefont {Barredo}, \citenamefont {Geier}, \citenamefont {Chiu}, \citenamefont {Grusdt}, \citenamefont {Bohrdt}, \citenamefont {Lahaye},\ and\ \citenamefont {Browaeys}}]{Qiao2025Realization}%
  \BibitemOpen
  \bibfield  {author} {\bibinfo {author} {\bibfnamefont {M.}~\bibnamefont {Qiao}}, \bibinfo {author} {\bibfnamefont {G.}~\bibnamefont {Emperauger}}, \bibinfo {author} {\bibfnamefont {C.}~\bibnamefont {Chen}}, \bibinfo {author} {\bibfnamefont {L.}~\bibnamefont {Homeier}}, \bibinfo {author} {\bibfnamefont {S.}~\bibnamefont {Hollerith}}, \bibinfo {author} {\bibfnamefont {G.}~\bibnamefont {Bornet}}, \bibinfo {author} {\bibfnamefont {R.}~\bibnamefont {Martin}}, \bibinfo {author} {\bibfnamefont {B.}~\bibnamefont {G{\'e}ly}}, \bibinfo {author} {\bibfnamefont {L.}~\bibnamefont {Klein}}, \bibinfo {author} {\bibfnamefont {D.}~\bibnamefont {Barredo}}, \bibinfo {author} {\bibfnamefont {S.}~\bibnamefont {Geier}}, \bibinfo {author} {\bibfnamefont {N.-C.}\ \bibnamefont {Chiu}}, \bibinfo {author} {\bibfnamefont {F.}~\bibnamefont {Grusdt}}, \bibinfo {author} {\bibfnamefont {A.}~\bibnamefont {Bohrdt}}, \bibinfo {author} {\bibfnamefont {T.}~\bibnamefont {Lahaye}},\ and\ \bibinfo {author} {\bibfnamefont {A.}~\bibnamefont
  {Browaeys}},\ }\bibfield  {title} {\bibinfo {title} {Realization of a doped quantum antiferromagnet in a {Rydberg} tweezer array},\ }\href {https://doi.org/10.1038/s41586-025-09377-1} {\bibfield  {journal} {\bibinfo  {journal} {Nature}\ }\textbf {\bibinfo {volume} {644}},\ \bibinfo {pages} {889} (\bibinfo {year} {2025})}\BibitemShut {NoStop}%
\bibitem [{\citenamefont {de~L{\'e}s{\'e}leuc}\ \emph {et~al.}(2019)\citenamefont {de~L{\'e}s{\'e}leuc}, \citenamefont {Lienhard}, \citenamefont {Scholl}, \citenamefont {Barredo}, \citenamefont {Weber}, \citenamefont {Lang}, \citenamefont {B{\"u}chler}, \citenamefont {Lahaye},\ and\ \citenamefont {Browaeys}}]{Sylvain2019Observation}%
  \BibitemOpen
  \bibfield  {author} {\bibinfo {author} {\bibfnamefont {S.}~\bibnamefont {de~L{\'e}s{\'e}leuc}}, \bibinfo {author} {\bibfnamefont {V.}~\bibnamefont {Lienhard}}, \bibinfo {author} {\bibfnamefont {P.}~\bibnamefont {Scholl}}, \bibinfo {author} {\bibfnamefont {D.}~\bibnamefont {Barredo}}, \bibinfo {author} {\bibfnamefont {S.}~\bibnamefont {Weber}}, \bibinfo {author} {\bibfnamefont {N.}~\bibnamefont {Lang}}, \bibinfo {author} {\bibfnamefont {H.~P.}\ \bibnamefont {B{\"u}chler}}, \bibinfo {author} {\bibfnamefont {T.}~\bibnamefont {Lahaye}},\ and\ \bibinfo {author} {\bibfnamefont {A.}~\bibnamefont {Browaeys}},\ }\bibfield  {title} {\bibinfo {title} {Observation of a symmetry-protected topological phase of interacting bosons with {Rydberg} atoms},\ }\href {https://doi.org/10.1126/science.aav9105} {\bibfield  {journal} {\bibinfo  {journal} {Science}\ }\textbf {\bibinfo {volume} {365}},\ \bibinfo {pages} {775} (\bibinfo {year} {2019})}\BibitemShut {NoStop}%
\bibitem [{\citenamefont {Yue}\ \emph {et~al.}(2026)\citenamefont {Yue}, \citenamefont {Mao}, \citenamefont {Liang}, \citenamefont {Hua}, \citenamefont {Ge}, \citenamefont {Chao}, \citenamefont {Li}, \citenamefont {Jia}, \citenamefont {Tey}, \citenamefont {Xu},\ and\ \citenamefont {You}}]{Yue2026Average}%
  \BibitemOpen
  \bibfield  {author} {\bibinfo {author} {\bibfnamefont {Z.}~\bibnamefont {Yue}}, \bibinfo {author} {\bibfnamefont {Y.-F.}\ \bibnamefont {Mao}}, \bibinfo {author} {\bibfnamefont {X.}~\bibnamefont {Liang}}, \bibinfo {author} {\bibfnamefont {Z.-X.}\ \bibnamefont {Hua}}, \bibinfo {author} {\bibfnamefont {P.}~\bibnamefont {Ge}}, \bibinfo {author} {\bibfnamefont {Y.-X.}\ \bibnamefont {Chao}}, \bibinfo {author} {\bibfnamefont {K.}~\bibnamefont {Li}}, \bibinfo {author} {\bibfnamefont {C.}~\bibnamefont {Jia}}, \bibinfo {author} {\bibfnamefont {M.~K.}\ \bibnamefont {Tey}}, \bibinfo {author} {\bibfnamefont {Y.}~\bibnamefont {Xu}},\ and\ \bibinfo {author} {\bibfnamefont {L.}~\bibnamefont {You}},\ }\bibfield  {title} {\bibinfo {title} {Average topological phase in a disordered {Rydberg} atom array},\ }\href {https://doi.org/10.1038/s41567-026-03271-x} {\bibfield  {journal} {\bibinfo  {journal} {Nat. Phys.}\ }\textbf {\bibinfo {volume} {22}},\ \bibinfo {pages} {844} (\bibinfo {year} {2026})}\BibitemShut {NoStop}%
\bibitem [{\citenamefont {Svendsen}\ and\ \citenamefont {Olmos}(2025)}]{Svendsen2025Topological}%
  \BibitemOpen
  \bibfield  {author} {\bibinfo {author} {\bibfnamefont {M.~B.~M.}\ \bibnamefont {Svendsen}}\ and\ \bibinfo {author} {\bibfnamefont {B.}~\bibnamefont {Olmos}},\ }\href {https://arxiv.org/abs/2502.15501} {\bibinfo {title} {Topological phases in two-dimensional {Rydberg} lattices}} (\bibinfo {year} {2025}),\ \Eprint {https://arxiv.org/abs/2502.15501} {arXiv:2502.15501 [quant-ph]} \BibitemShut {NoStop}%
\bibitem [{\citenamefont {Song}\ \emph {et~al.}(2012)\citenamefont {Song}, \citenamefont {Rachel}, \citenamefont {Flindt}, \citenamefont {Klich}, \citenamefont {Laflorencie},\ and\ \citenamefont {Le~Hur}}]{Song2012Bipartite}%
  \BibitemOpen
  \bibfield  {author} {\bibinfo {author} {\bibfnamefont {H.~F.}\ \bibnamefont {Song}}, \bibinfo {author} {\bibfnamefont {S.}~\bibnamefont {Rachel}}, \bibinfo {author} {\bibfnamefont {C.}~\bibnamefont {Flindt}}, \bibinfo {author} {\bibfnamefont {I.}~\bibnamefont {Klich}}, \bibinfo {author} {\bibfnamefont {N.}~\bibnamefont {Laflorencie}},\ and\ \bibinfo {author} {\bibfnamefont {K.}~\bibnamefont {Le~Hur}},\ }\bibfield  {title} {\bibinfo {title} {Bipartite fluctuations as a probe of many-body entanglement},\ }\href {https://doi.org/10.1103/PhysRevB.85.035409} {\bibfield  {journal} {\bibinfo  {journal} {Phys. Rev. B}\ }\textbf {\bibinfo {volume} {85}},\ \bibinfo {pages} {035409} (\bibinfo {year} {2012})}\BibitemShut {NoStop}%
\bibitem [{\citenamefont {Wang}\ \emph {et~al.}(2021)\citenamefont {Wang}, \citenamefont {Cheng},\ and\ \citenamefont {Meng}}]{Wang2021Scaling}%
  \BibitemOpen
  \bibfield  {author} {\bibinfo {author} {\bibfnamefont {Y.-C.}\ \bibnamefont {Wang}}, \bibinfo {author} {\bibfnamefont {M.}~\bibnamefont {Cheng}},\ and\ \bibinfo {author} {\bibfnamefont {Z.~Y.}\ \bibnamefont {Meng}},\ }\bibfield  {title} {\bibinfo {title} {Scaling of the disorder operator at {$(2+1)$D} {$U(1)$} quantum criticality},\ }\href {https://doi.org/10.1103/PhysRevB.104.L081109} {\bibfield  {journal} {\bibinfo  {journal} {Phys. Rev. B}\ }\textbf {\bibinfo {volume} {104}},\ \bibinfo {pages} {L081109} (\bibinfo {year} {2021})}\BibitemShut {NoStop}%
\bibitem [{\citenamefont {Fradkin}(2017)}]{Fradkin2017Disorder}%
  \BibitemOpen
  \bibfield  {author} {\bibinfo {author} {\bibfnamefont {E.}~\bibnamefont {Fradkin}},\ }\bibfield  {title} {\bibinfo {title} {Disorder operators and their descendants},\ }\href {https://doi.org/10.1007/s10955-017-1737-7} {\bibfield  {journal} {\bibinfo  {journal} {J. Stat. Phys.}\ }\textbf {\bibinfo {volume} {167}},\ \bibinfo {pages} {427} (\bibinfo {year} {2017})}\BibitemShut {NoStop}%
\bibitem [{\citenamefont {Wang}\ \emph {et~al.}(2022)\citenamefont {Wang}, \citenamefont {Ma}, \citenamefont {Cheng},\ and\ \citenamefont {Meng}}]{Wang2022Scaling}%
  \BibitemOpen
  \bibfield  {author} {\bibinfo {author} {\bibfnamefont {Y.-C.}\ \bibnamefont {Wang}}, \bibinfo {author} {\bibfnamefont {N.}~\bibnamefont {Ma}}, \bibinfo {author} {\bibfnamefont {M.}~\bibnamefont {Cheng}},\ and\ \bibinfo {author} {\bibfnamefont {Z.~Y.}\ \bibnamefont {Meng}},\ }\bibfield  {title} {\bibinfo {title} {Scaling of the disorder operator at deconfined quantum criticality},\ }\href {https://doi.org/10.21468/SciPostPhys.13.6.123} {\bibfield  {journal} {\bibinfo  {journal} {SciPost Phys.}\ }\textbf {\bibinfo {volume} {13}},\ \bibinfo {pages} {123} (\bibinfo {year} {2022})}\BibitemShut {NoStop}%
\bibitem [{\citenamefont {Chen}\ \emph {et~al.}(2022)\citenamefont {Chen}, \citenamefont {Tu}, \citenamefont {Meng},\ and\ \citenamefont {Cheng}}]{Chen2022Topological}%
  \BibitemOpen
  \bibfield  {author} {\bibinfo {author} {\bibfnamefont {B.-B.}\ \bibnamefont {Chen}}, \bibinfo {author} {\bibfnamefont {H.-H.}\ \bibnamefont {Tu}}, \bibinfo {author} {\bibfnamefont {Z.~Y.}\ \bibnamefont {Meng}},\ and\ \bibinfo {author} {\bibfnamefont {M.}~\bibnamefont {Cheng}},\ }\bibfield  {title} {\bibinfo {title} {Topological disorder parameter: A many-body invariant to characterize gapped quantum phases},\ }\href {https://doi.org/10.1103/PhysRevB.106.094415} {\bibfield  {journal} {\bibinfo  {journal} {Phys. Rev. B}\ }\textbf {\bibinfo {volume} {106}},\ \bibinfo {pages} {094415} (\bibinfo {year} {2022})}\BibitemShut {NoStop}%
\bibitem [{\citenamefont {Jiang}\ \emph {et~al.}(2023)\citenamefont {Jiang}, \citenamefont {Chen}, \citenamefont {Liu}, \citenamefont {Rong}, \citenamefont {Assaad}, \citenamefont {Cheng}, \citenamefont {Sun},\ and\ \citenamefont {Meng}}]{Jiang2023Many}%
  \BibitemOpen
  \bibfield  {author} {\bibinfo {author} {\bibfnamefont {W.}~\bibnamefont {Jiang}}, \bibinfo {author} {\bibfnamefont {B.-B.}\ \bibnamefont {Chen}}, \bibinfo {author} {\bibfnamefont {Z.~H.}\ \bibnamefont {Liu}}, \bibinfo {author} {\bibfnamefont {J.}~\bibnamefont {Rong}}, \bibinfo {author} {\bibfnamefont {F.~F.}\ \bibnamefont {Assaad}}, \bibinfo {author} {\bibfnamefont {M.}~\bibnamefont {Cheng}}, \bibinfo {author} {\bibfnamefont {K.}~\bibnamefont {Sun}},\ and\ \bibinfo {author} {\bibfnamefont {Z.~Y.}\ \bibnamefont {Meng}},\ }\bibfield  {title} {\bibinfo {title} {Many versus one: The disorder operator and entanglement entropy in fermionic quantum matter},\ }\href {https://doi.org/10.21468/SciPostPhys.15.3.082} {\bibfield  {journal} {\bibinfo  {journal} {SciPost Phys.}\ }\textbf {\bibinfo {volume} {15}},\ \bibinfo {pages} {082} (\bibinfo {year} {2023})}\BibitemShut {NoStop}%
\bibitem [{\citenamefont {Wang}\ \emph {et~al.}(2024{\natexlab{a}})\citenamefont {Wang}, \citenamefont {Zhou}, \citenamefont {Zhou},\ and\ \citenamefont {Zhang}}]{Wang2024Distinguishing}%
  \BibitemOpen
  \bibfield  {author} {\bibinfo {author} {\bibfnamefont {C.-Y.}\ \bibnamefont {Wang}}, \bibinfo {author} {\bibfnamefont {T.-G.}\ \bibnamefont {Zhou}}, \bibinfo {author} {\bibfnamefont {Y.-N.}\ \bibnamefont {Zhou}},\ and\ \bibinfo {author} {\bibfnamefont {P.}~\bibnamefont {Zhang}},\ }\bibfield  {title} {\bibinfo {title} {Distinguishing quantum phases through cusps in full counting statistics},\ }\href {https://doi.org/10.1103/PhysRevLett.133.083402} {\bibfield  {journal} {\bibinfo  {journal} {Phys. Rev. Lett.}\ }\textbf {\bibinfo {volume} {133}},\ \bibinfo {pages} {083402} (\bibinfo {year} {2024}{\natexlab{a}})}\BibitemShut {NoStop}%
\bibitem [{\citenamefont {Cai}\ and\ \citenamefont {Cheng}(2025{\natexlab{a}})}]{Cai2025Universal}%
  \BibitemOpen
  \bibfield  {author} {\bibinfo {author} {\bibfnamefont {K.-L.}\ \bibnamefont {Cai}}\ and\ \bibinfo {author} {\bibfnamefont {M.}~\bibnamefont {Cheng}},\ }\bibfield  {title} {\bibinfo {title} {Universal contributions to charge fluctuations in spin chains at finite temperature},\ }\href {https://doi.org/10.1103/PhysRevB.111.205104} {\bibfield  {journal} {\bibinfo  {journal} {Phys. Rev. B}\ }\textbf {\bibinfo {volume} {111}},\ \bibinfo {pages} {205104} (\bibinfo {year} {2025}{\natexlab{a}})}\BibitemShut {NoStop}%
\bibitem [{\citenamefont {Cai}\ and\ \citenamefont {Cheng}(2025{\natexlab{b}})}]{Cai2025Disorder}%
  \BibitemOpen
  \bibfield  {author} {\bibinfo {author} {\bibfnamefont {K.-L.}\ \bibnamefont {Cai}}\ and\ \bibinfo {author} {\bibfnamefont {M.}~\bibnamefont {Cheng}},\ }\bibfield  {title} {\bibinfo {title} {Disorder operators in two-dimensional {Fermi} and non-{Fermi} liquids through multidimensional bosonization},\ }\href {https://doi.org/10.1103/d8q8-4r7z} {\bibfield  {journal} {\bibinfo  {journal} {Phys. Rev. B}\ }\textbf {\bibinfo {volume} {112}},\ \bibinfo {pages} {155123} (\bibinfo {year} {2025}{\natexlab{b}})}\BibitemShut {NoStop}%
\bibitem [{\citenamefont {Wang}\ \emph {et~al.}(2025{\natexlab{a}})\citenamefont {Wang}, \citenamefont {Liu}, \citenamefont {Yan},\ and\ \citenamefont {Wu}}]{Wang2025Motzkin}%
  \BibitemOpen
  \bibfield  {author} {\bibinfo {author} {\bibfnamefont {J.}~\bibnamefont {Wang}}, \bibinfo {author} {\bibfnamefont {Z.}~\bibnamefont {Liu}}, \bibinfo {author} {\bibfnamefont {Z.}~\bibnamefont {Yan}},\ and\ \bibinfo {author} {\bibfnamefont {C.}~\bibnamefont {Wu}},\ }\bibfield  {title} {\bibinfo {title} {Singularity and universality from {von Neumann} to {R\'enyi} entanglement entropy and disorder operator in {Motzkin} chains},\ }\href {https://doi.org/10.1103/wffk-7ycs} {\bibfield  {journal} {\bibinfo  {journal} {Phys. Rev. B}\ }\textbf {\bibinfo {volume} {112}},\ \bibinfo {pages} {075128} (\bibinfo {year} {2025}{\natexlab{a}})}\BibitemShut {NoStop}%
\bibitem [{\citenamefont {Wu}\ \emph {et~al.}(2021)\citenamefont {Wu}, \citenamefont {Jian},\ and\ \citenamefont {Xu}}]{Wu2021Universal}%
  \BibitemOpen
  \bibfield  {author} {\bibinfo {author} {\bibfnamefont {X.-C.}\ \bibnamefont {Wu}}, \bibinfo {author} {\bibfnamefont {C.-M.}\ \bibnamefont {Jian}},\ and\ \bibinfo {author} {\bibfnamefont {C.}~\bibnamefont {Xu}},\ }\bibfield  {title} {\bibinfo {title} {Universal features of higher-form symmetries at phase transitions},\ }\href {https://doi.org/10.21468/SciPostPhys.11.2.033} {\bibfield  {journal} {\bibinfo  {journal} {SciPost Phys.}\ }\textbf {\bibinfo {volume} {11}},\ \bibinfo {pages} {033} (\bibinfo {year} {2021})}\BibitemShut {NoStop}%
\bibitem [{\citenamefont {Liang}\ \emph {et~al.}(2026)\citenamefont {Liang}, \citenamefont {Wu}, \citenamefont {Liu}, \citenamefont {Wang}, \citenamefont {Yan},\ and\ \citenamefont {Yao}}]{Liang2026Scaling}%
  \BibitemOpen
  \bibfield  {author} {\bibinfo {author} {\bibfnamefont {X.}~\bibnamefont {Liang}}, \bibinfo {author} {\bibfnamefont {X.-C.}\ \bibnamefont {Wu}}, \bibinfo {author} {\bibfnamefont {Z.}~\bibnamefont {Liu}}, \bibinfo {author} {\bibfnamefont {Z.}~\bibnamefont {Wang}}, \bibinfo {author} {\bibfnamefont {Z.}~\bibnamefont {Yan}},\ and\ \bibinfo {author} {\bibfnamefont {D.-X.}\ \bibnamefont {Yao}},\ }\bibfield  {title} {\bibinfo {title} {Scaling of the disorder operator at {$(3+1)$D} {$O(3)$} quantum criticality},\ }\href {https://doi.org/10.1103/8nq1-q47x} {\bibfield  {journal} {\bibinfo  {journal} {Phys. Rev. B}\ }\textbf {\bibinfo {volume} {114}},\ \bibinfo {pages} {L111104} (\bibinfo {year} {2026})}\BibitemShut {NoStop}%
\bibitem [{\citenamefont {Wang}\ \emph {et~al.}(2026{\natexlab{a}})\citenamefont {Wang}, \citenamefont {Yan},\ and\ \citenamefont {Zhang}}]{Wang2026KagomeDQC}%
  \BibitemOpen
  \bibfield  {author} {\bibinfo {author} {\bibfnamefont {Y.-C.}\ \bibnamefont {Wang}}, \bibinfo {author} {\bibfnamefont {Z.}~\bibnamefont {Yan}},\ and\ \bibinfo {author} {\bibfnamefont {X.-F.}\ \bibnamefont {Zhang}},\ }\href {https://arxiv.org/abs/2601.13774} {\bibinfo {title} {Entanglement entropy and disorder operator at kagome deconfined quantum criticality}} (\bibinfo {year} {2026}{\natexlab{a}}),\ \Eprint {https://arxiv.org/abs/2601.13774} {arXiv:2601.13774 [cond-mat.str-el]} \BibitemShut {NoStop}%
\bibitem [{\citenamefont {Ma}\ \emph {et~al.}(2025)\citenamefont {Ma}, \citenamefont {Xu},\ and\ \citenamefont {Jiang}}]{Ma2025Measurement}%
  \BibitemOpen
  \bibfield  {author} {\bibinfo {author} {\bibfnamefont {Y.}~\bibnamefont {Ma}}, \bibinfo {author} {\bibfnamefont {C.}~\bibnamefont {Xu}},\ and\ \bibinfo {author} {\bibfnamefont {S.}~\bibnamefont {Jiang}},\ }\href {https://arxiv.org/abs/2511.10163} {\bibinfo {title} {Measurement protocol for detecting correlated topological insulators in synthetic quantum systems}} (\bibinfo {year} {2025}),\ \Eprint {https://arxiv.org/abs/2511.10163} {arXiv:2511.10163 [cond-mat.str-el]} \BibitemShut {NoStop}%
\bibitem [{\citenamefont {Liu}\ \emph {et~al.}(2024)\citenamefont {Liu}, \citenamefont {Huang}, \citenamefont {Wang}, \citenamefont {Yan},\ and\ \citenamefont {Yao}}]{Liu2024Measuring}%
  \BibitemOpen
  \bibfield  {author} {\bibinfo {author} {\bibfnamefont {Z.}~\bibnamefont {Liu}}, \bibinfo {author} {\bibfnamefont {R.-Z.}\ \bibnamefont {Huang}}, \bibinfo {author} {\bibfnamefont {Y.-C.}\ \bibnamefont {Wang}}, \bibinfo {author} {\bibfnamefont {Z.}~\bibnamefont {Yan}},\ and\ \bibinfo {author} {\bibfnamefont {D.-X.}\ \bibnamefont {Yao}},\ }\bibfield  {title} {\bibinfo {title} {Measuring the boundary gapless state and criticality via disorder operator},\ }\href {https://doi.org/10.1103/PhysRevLett.132.206502} {\bibfield  {journal} {\bibinfo  {journal} {Phys. Rev. Lett.}\ }\textbf {\bibinfo {volume} {132}},\ \bibinfo {pages} {206502} (\bibinfo {year} {2024})}\BibitemShut {NoStop}%
\bibitem [{\citenamefont {Wang}\ \emph {et~al.}(2026{\natexlab{b}})\citenamefont {Wang}, \citenamefont {Lu}, \citenamefont {Ning}, \citenamefont {Liu}, \citenamefont {Wang}, \citenamefont {Yan},\ and\ \citenamefont {Guo}}]{Wang2026StrangeCorrelators}%
  \BibitemOpen
  \bibfield  {author} {\bibinfo {author} {\bibfnamefont {Z.}~\bibnamefont {Wang}}, \bibinfo {author} {\bibfnamefont {L.}~\bibnamefont {Lu}}, \bibinfo {author} {\bibfnamefont {S.-Q.}\ \bibnamefont {Ning}}, \bibinfo {author} {\bibfnamefont {Z.}~\bibnamefont {Liu}}, \bibinfo {author} {\bibfnamefont {Y.-C.}\ \bibnamefont {Wang}}, \bibinfo {author} {\bibfnamefont {Z.}~\bibnamefont {Yan}},\ and\ \bibinfo {author} {\bibfnamefont {W.}~\bibnamefont {Guo}},\ }\bibfield  {title} {\bibinfo {title} {Detecting underlying symmetry-protected topological phases via strange correlators and edge engineering},\ }\href {https://doi.org/10.1103/k8vn-x1k8} {\bibfield  {journal} {\bibinfo  {journal} {Phys. Rev. B}\ }\textbf {\bibinfo {volume} {113}},\ \bibinfo {pages} {054405} (\bibinfo {year} {2026}{\natexlab{b}})}\BibitemShut {NoStop}%
\bibitem [{\citenamefont {Zhou}\ \emph {et~al.}(2022)\citenamefont {Zhou}, \citenamefont {Li}, \citenamefont {Yan}, \citenamefont {Ye},\ and\ \citenamefont {Meng}}]{Zhou2022SubsystemSPT}%
  \BibitemOpen
  \bibfield  {author} {\bibinfo {author} {\bibfnamefont {C.}~\bibnamefont {Zhou}}, \bibinfo {author} {\bibfnamefont {M.-Y.}\ \bibnamefont {Li}}, \bibinfo {author} {\bibfnamefont {Z.}~\bibnamefont {Yan}}, \bibinfo {author} {\bibfnamefont {P.}~\bibnamefont {Ye}},\ and\ \bibinfo {author} {\bibfnamefont {Z.~Y.}\ \bibnamefont {Meng}},\ }\bibfield  {title} {\bibinfo {title} {Detecting subsystem symmetry protected topological order through strange correlators},\ }\href {https://doi.org/10.1103/PhysRevB.106.214428} {\bibfield  {journal} {\bibinfo  {journal} {Phys. Rev. B}\ }\textbf {\bibinfo {volume} {106}},\ \bibinfo {pages} {214428} (\bibinfo {year} {2022})}\BibitemShut {NoStop}%
\bibitem [{\citenamefont {Su}\ \emph {et~al.}(1979)\citenamefont {Su}, \citenamefont {Schrieffer},\ and\ \citenamefont {Heeger}}]{Su1979Solitons}%
  \BibitemOpen
  \bibfield  {author} {\bibinfo {author} {\bibfnamefont {W.~P.}\ \bibnamefont {Su}}, \bibinfo {author} {\bibfnamefont {J.~R.}\ \bibnamefont {Schrieffer}},\ and\ \bibinfo {author} {\bibfnamefont {A.~J.}\ \bibnamefont {Heeger}},\ }\bibfield  {title} {\bibinfo {title} {Solitons in polyacetylene},\ }\href {https://doi.org/10.1103/PhysRevLett.42.1698} {\bibfield  {journal} {\bibinfo  {journal} {Phys. Rev. Lett.}\ }\textbf {\bibinfo {volume} {42}},\ \bibinfo {pages} {1698} (\bibinfo {year} {1979})}\BibitemShut {NoStop}%
\bibitem [{\citenamefont {Ma}\ \emph {et~al.}(2018)\citenamefont {Ma}, \citenamefont {Weinberg}, \citenamefont {Shao}, \citenamefont {Guo}, \citenamefont {Yao},\ and\ \citenamefont {Sandvik}}]{Ma2018Anomalous}%
  \BibitemOpen
  \bibfield  {author} {\bibinfo {author} {\bibfnamefont {N.}~\bibnamefont {Ma}}, \bibinfo {author} {\bibfnamefont {P.}~\bibnamefont {Weinberg}}, \bibinfo {author} {\bibfnamefont {H.}~\bibnamefont {Shao}}, \bibinfo {author} {\bibfnamefont {W.}~\bibnamefont {Guo}}, \bibinfo {author} {\bibfnamefont {D.-X.}\ \bibnamefont {Yao}},\ and\ \bibinfo {author} {\bibfnamefont {A.~W.}\ \bibnamefont {Sandvik}},\ }\bibfield  {title} {\bibinfo {title} {Anomalous quantum-critical scaling corrections in two-dimensional antiferromagnets},\ }\href {https://doi.org/10.1103/PhysRevLett.121.117202} {\bibfield  {journal} {\bibinfo  {journal} {Phys. Rev. Lett.}\ }\textbf {\bibinfo {volume} {121}},\ \bibinfo {pages} {117202} (\bibinfo {year} {2018})}\BibitemShut {NoStop}%
\bibitem [{\citenamefont {Lake}(2018)}]{Lake2018Higher}%
  \BibitemOpen
  \bibfield  {author} {\bibinfo {author} {\bibfnamefont {E.}~\bibnamefont {Lake}},\ }\href {https://arxiv.org/abs/1802.07747} {\bibinfo {title} {Higher-form symmetries and spontaneous symmetry breaking}} (\bibinfo {year} {2018}),\ \Eprint {https://arxiv.org/abs/1802.07747} {arXiv:1802.07747 [hep-th]} \BibitemShut {NoStop}%
\bibitem [{\citenamefont {Zhao}\ \emph {et~al.}(2021)\citenamefont {Zhao}, \citenamefont {Yan}, \citenamefont {Cheng},\ and\ \citenamefont {Meng}}]{Zhao2021HigherForm}%
  \BibitemOpen
  \bibfield  {author} {\bibinfo {author} {\bibfnamefont {J.}~\bibnamefont {Zhao}}, \bibinfo {author} {\bibfnamefont {Z.}~\bibnamefont {Yan}}, \bibinfo {author} {\bibfnamefont {M.}~\bibnamefont {Cheng}},\ and\ \bibinfo {author} {\bibfnamefont {Z.~Y.}\ \bibnamefont {Meng}},\ }\bibfield  {title} {\bibinfo {title} {Higher-form symmetry breaking at {Ising} transitions},\ }\href {https://doi.org/10.1103/PhysRevResearch.3.033024} {\bibfield  {journal} {\bibinfo  {journal} {Phys. Rev. Res.}\ }\textbf {\bibinfo {volume} {3}},\ \bibinfo {pages} {033024} (\bibinfo {year} {2021})}\BibitemShut {NoStop}%
\bibitem [{\citenamefont {Sandvik}\ and\ \citenamefont {Kurkij{\"a}rvi}(1991)}]{sandvik1991quantum}%
  \BibitemOpen
  \bibfield  {author} {\bibinfo {author} {\bibfnamefont {A.~W.}\ \bibnamefont {Sandvik}}\ and\ \bibinfo {author} {\bibfnamefont {J.}~\bibnamefont {Kurkij{\"a}rvi}},\ }\bibfield  {title} {\bibinfo {title} {Quantum {Monte Carlo} simulation method for spin systems},\ }\href@noop {} {\bibfield  {journal} {\bibinfo  {journal} {Phys. Rev. B}\ }\textbf {\bibinfo {volume} {43}},\ \bibinfo {pages} {5950} (\bibinfo {year} {1991})}\BibitemShut {NoStop}%
\bibitem [{\citenamefont {Sandvik}(1999)}]{sandvik1999stochastic}%
  \BibitemOpen
  \bibfield  {author} {\bibinfo {author} {\bibfnamefont {A.~W.}\ \bibnamefont {Sandvik}},\ }\bibfield  {title} {\bibinfo {title} {Stochastic series expansion method with operator-loop update},\ }\href@noop {} {\bibfield  {journal} {\bibinfo  {journal} {Phys. Rev. B}\ }\textbf {\bibinfo {volume} {59}},\ \bibinfo {pages} {R14157} (\bibinfo {year} {1999})}\BibitemShut {NoStop}%
\bibitem [{\citenamefont {Sylju{\aa}sen}\ and\ \citenamefont {Sandvik}(2002)}]{syljuaasen2002quantum}%
  \BibitemOpen
  \bibfield  {author} {\bibinfo {author} {\bibfnamefont {O.~F.}\ \bibnamefont {Sylju{\aa}sen}}\ and\ \bibinfo {author} {\bibfnamefont {A.~W.}\ \bibnamefont {Sandvik}},\ }\bibfield  {title} {\bibinfo {title} {Quantum {Monte Carlo} with directed loops},\ }\href@noop {} {\bibfield  {journal} {\bibinfo  {journal} {Phys. Rev. E}\ }\textbf {\bibinfo {volume} {66}},\ \bibinfo {pages} {046701} (\bibinfo {year} {2002})}\BibitemShut {NoStop}%
\bibitem [{\citenamefont {Sandvik}(2010)}]{sandvik2010computational}%
  \BibitemOpen
  \bibfield  {author} {\bibinfo {author} {\bibfnamefont {A.~W.}\ \bibnamefont {Sandvik}},\ }\bibfield  {title} {\bibinfo {title} {Computational studies of quantum spin systems},\ }in\ \href@noop {} {\emph {\bibinfo {booktitle} {AIP Conf. Proc.}}},\ Vol.\ \bibinfo {volume} {1297}\ (\bibinfo {organization} {American Institute of Physics},\ \bibinfo {year} {2010})\ pp.\ \bibinfo {pages} {135--338}\BibitemShut {NoStop}%
\bibitem [{\citenamefont {Sandvik}(2019)}]{sandvik2019stochastic}%
  \BibitemOpen
  \bibfield  {author} {\bibinfo {author} {\bibfnamefont {A.~W.}\ \bibnamefont {Sandvik}},\ }\href@noop {} {\bibinfo {title} {Stochastic series expansion methods}} (\bibinfo {year} {2019}),\ \Eprint {https://arxiv.org/abs/1909.10591} {arXiv:1909.10591 [cond-mat.str-el]} \BibitemShut {NoStop}%
\bibitem [{\citenamefont {Yan}\ \emph {et~al.}(2019)\citenamefont {Yan}, \citenamefont {Wu}, \citenamefont {Liu}, \citenamefont {Sylju{\aa}sen}, \citenamefont {Lou},\ and\ \citenamefont {Chen}}]{yan2019sweeping}%
  \BibitemOpen
  \bibfield  {author} {\bibinfo {author} {\bibfnamefont {Z.}~\bibnamefont {Yan}}, \bibinfo {author} {\bibfnamefont {Y.}~\bibnamefont {Wu}}, \bibinfo {author} {\bibfnamefont {C.}~\bibnamefont {Liu}}, \bibinfo {author} {\bibfnamefont {O.~F.}\ \bibnamefont {Sylju{\aa}sen}}, \bibinfo {author} {\bibfnamefont {J.}~\bibnamefont {Lou}},\ and\ \bibinfo {author} {\bibfnamefont {Y.}~\bibnamefont {Chen}},\ }\bibfield  {title} {\bibinfo {title} {Sweeping cluster algorithm for quantum spin systems with strong geometric restrictions},\ }\href@noop {} {\bibfield  {journal} {\bibinfo  {journal} {Phys. Rev. B}\ }\textbf {\bibinfo {volume} {99}},\ \bibinfo {pages} {165135} (\bibinfo {year} {2019})}\BibitemShut {NoStop}%
\bibitem [{\citenamefont {Yan}(2022)}]{yan2022global}%
  \BibitemOpen
  \bibfield  {author} {\bibinfo {author} {\bibfnamefont {Z.}~\bibnamefont {Yan}},\ }\bibfield  {title} {\bibinfo {title} {Global scheme of sweeping cluster algorithm to sample among topological sectors},\ }\href@noop {} {\bibfield  {journal} {\bibinfo  {journal} {Phys. Rev. B}\ }\textbf {\bibinfo {volume} {105}},\ \bibinfo {pages} {184432} (\bibinfo {year} {2022})}\BibitemShut {NoStop}%
\bibitem [{\citenamefont {Wu}\ \emph {et~al.}(2026)\citenamefont {Wu}, \citenamefont {Tam}, \citenamefont {Liang}, \citenamefont {Liu}, \citenamefont {Yao}, \citenamefont {Yan},\ and\ \citenamefont {Ryu}}]{Wu2026Corner}%
  \BibitemOpen
  \bibfield  {author} {\bibinfo {author} {\bibfnamefont {X.-C.}\ \bibnamefont {Wu}}, \bibinfo {author} {\bibfnamefont {P.~M.}\ \bibnamefont {Tam}}, \bibinfo {author} {\bibfnamefont {X.}~\bibnamefont {Liang}}, \bibinfo {author} {\bibfnamefont {Z.}~\bibnamefont {Liu}}, \bibinfo {author} {\bibfnamefont {D.-X.}\ \bibnamefont {Yao}}, \bibinfo {author} {\bibfnamefont {Z.}~\bibnamefont {Yan}},\ and\ \bibinfo {author} {\bibfnamefont {S.}~\bibnamefont {Ryu}},\ }\href {https://arxiv.org/abs/2605.13971} {\bibinfo {title} {Corner charge fluctuations in higher dimensions}} (\bibinfo {year} {2026}),\ \Eprint {https://arxiv.org/abs/2605.13971} {arXiv:2605.13971 [cond-mat.str-el]} \BibitemShut {NoStop}%
\bibitem [{\citenamefont {Zhang}\ and\ \citenamefont {Wang}(2017)}]{zhang2017unconventional}%
  \BibitemOpen
  \bibfield  {author} {\bibinfo {author} {\bibfnamefont {L.}~\bibnamefont {Zhang}}\ and\ \bibinfo {author} {\bibfnamefont {F.}~\bibnamefont {Wang}},\ }\bibfield  {title} {\bibinfo {title} {Unconventional surface critical behavior induced by a quantum phase transition from the two-dimensional {Affleck-Kennedy-Lieb-Tasaki} phase to a {N{\'e}el}-ordered phase},\ }\href@noop {} {\bibfield  {journal} {\bibinfo  {journal} {Phys. Rev. Lett.}\ }\textbf {\bibinfo {volume} {118}},\ \bibinfo {pages} {087201} (\bibinfo {year} {2017})}\BibitemShut {NoStop}%
\bibitem [{\citenamefont {Ding}\ \emph {et~al.}(2018)\citenamefont {Ding}, \citenamefont {Zhang},\ and\ \citenamefont {Guo}}]{ding2018engineering}%
  \BibitemOpen
  \bibfield  {author} {\bibinfo {author} {\bibfnamefont {C.}~\bibnamefont {Ding}}, \bibinfo {author} {\bibfnamefont {L.}~\bibnamefont {Zhang}},\ and\ \bibinfo {author} {\bibfnamefont {W.}~\bibnamefont {Guo}},\ }\bibfield  {title} {\bibinfo {title} {Engineering surface critical behavior of {$(2+1)$}-dimensional {$O(3)$} quantum critical points},\ }\href@noop {} {\bibfield  {journal} {\bibinfo  {journal} {Phys. Rev. Lett.}\ }\textbf {\bibinfo {volume} {120}},\ \bibinfo {pages} {235701} (\bibinfo {year} {2018})}\BibitemShut {NoStop}%
\bibitem [{\citenamefont {Zhu}\ \emph {et~al.}(2026{\natexlab{a}})\citenamefont {Zhu}, \citenamefont {Liu}, \citenamefont {Wang}, \citenamefont {Wang},\ and\ \citenamefont {Yan}}]{zhu2026bipartite}%
  \BibitemOpen
  \bibfield  {author} {\bibinfo {author} {\bibfnamefont {Y.}~\bibnamefont {Zhu}}, \bibinfo {author} {\bibfnamefont {Z.}~\bibnamefont {Liu}}, \bibinfo {author} {\bibfnamefont {Z.}~\bibnamefont {Wang}}, \bibinfo {author} {\bibfnamefont {Y.-C.}\ \bibnamefont {Wang}},\ and\ \bibinfo {author} {\bibfnamefont {Z.}~\bibnamefont {Yan}},\ }\bibfield  {title} {\bibinfo {title} {Bipartite entanglement and surface criticality: The extra contribution of the nonordinary edge in entanglement},\ }\href@noop {} {\bibfield  {journal} {\bibinfo  {journal} {Phys. Rev. Lett.}\ }\textbf {\bibinfo {volume} {136}},\ \bibinfo {pages} {046501} (\bibinfo {year} {2026}{\natexlab{a}})}\BibitemShut {NoStop}%
\bibitem [{\citenamefont {Zhu}\ \emph {et~al.}(2026{\natexlab{b}})\citenamefont {Zhu}, \citenamefont {Wang}, \citenamefont {Cheng},\ and\ \citenamefont {Yan}}]{zhu2026criticality}%
  \BibitemOpen
  \bibfield  {author} {\bibinfo {author} {\bibfnamefont {Y.}~\bibnamefont {Zhu}}, \bibinfo {author} {\bibfnamefont {Z.}~\bibnamefont {Wang}}, \bibinfo {author} {\bibfnamefont {M.}~\bibnamefont {Cheng}},\ and\ \bibinfo {author} {\bibfnamefont {Z.}~\bibnamefont {Yan}},\ }\bibfield  {title} {\bibinfo {title} {Criticality on {R{\'e}nyi} defects at {$(2+1)$D} {$O(3)$} quantum critical points},\ }\href@noop {} {\bibfield  {journal} {\bibinfo  {journal} {Phys. Rev. Lett.}\ }\textbf {\bibinfo {volume} {137}},\ \bibinfo {pages} {156501} (\bibinfo {year} {2026}{\natexlab{b}})}\BibitemShut {NoStop}%
\bibitem [{\citenamefont {Wang}\ \emph {et~al.}(2026{\natexlab{c}})\citenamefont {Wang}, \citenamefont {Wang}, \citenamefont {Ding}, \citenamefont {Liu}, \citenamefont {Yan},\ and\ \citenamefont {Zhang}}]{Wang2026BoundaryRG}%
  \BibitemOpen
  \bibfield  {author} {\bibinfo {author} {\bibfnamefont {Z.}~\bibnamefont {Wang}}, \bibinfo {author} {\bibfnamefont {Z.}~\bibnamefont {Wang}}, \bibinfo {author} {\bibfnamefont {Y.-M.}\ \bibnamefont {Ding}}, \bibinfo {author} {\bibfnamefont {Z.}~\bibnamefont {Liu}}, \bibinfo {author} {\bibfnamefont {Z.}~\bibnamefont {Yan}},\ and\ \bibinfo {author} {\bibfnamefont {L.}~\bibnamefont {Zhang}},\ }\bibfield  {title} {\bibinfo {title} {Boundary renormalization group flow of entanglement entropy at a $(2+1)$-dimensional quantum critical point},\ }\href {https://doi.org/10.1103/yv52-wm2s} {\bibfield  {journal} {\bibinfo  {journal} {Phys. Rev. B}\ }\textbf {\bibinfo {volume} {113}},\ \bibinfo {pages} {L161104} (\bibinfo {year} {2026}{\natexlab{c}})}\BibitemShut {NoStop}%
\bibitem [{\citenamefont {Wang}\ \emph {et~al.}(2026{\natexlab{d}})\citenamefont {Wang}, \citenamefont {Guo}, \citenamefont {Mao},\ and\ \citenamefont {Yan}}]{Wang2026UniversalBipartitions}%
  \BibitemOpen
  \bibfield  {author} {\bibinfo {author} {\bibfnamefont {Z.}~\bibnamefont {Wang}}, \bibinfo {author} {\bibfnamefont {C.}~\bibnamefont {Guo}}, \bibinfo {author} {\bibfnamefont {B.-B.}\ \bibnamefont {Mao}},\ and\ \bibinfo {author} {\bibfnamefont {Z.}~\bibnamefont {Yan}},\ }\href {https://arxiv.org/abs/2601.12365} {\bibinfo {title} {Universal and non-universal contributions of entanglement under different bipartitions}} (\bibinfo {year} {2026}{\natexlab{d}}),\ \Eprint {https://arxiv.org/abs/2601.12365} {arXiv:2601.12365 [cond-mat.str-el]} \BibitemShut {NoStop}%
\bibitem [{Note1()}]{Note1}%
  \BibitemOpen
  \bibinfo {note} {Within our Monte Carlo statistics, Eq.~\protect \eqref {eq:loop_estimator} resolves the strong-bond-cut $a_1(\theta )$ up to $\theta \simeq 0.89\pi $, beyond which $|\langle X_M(\theta )\rangle |$ drops to $\sim 10^{-12}\protect \text {--}10^{-23}$ ($l=48\protect \text {--}96$) near $\theta =\pi $. To overcome this exponential suppression, Appendix~\ref {app:seam_qmc} maps $|\langle X_M(\pi )\rangle |$ exactly to a ratio of sign-free partition functions evaluated in polynomial time, yielding $a_1(\pi )=0.5370(24)$---similar to the incremental trick used for entanglement entropy~\cite {wang2026addressing,Zhao2022Measuring,herdman2014path,luitz2014improving,d2020entanglement,wang2025bipartite,ding2025tracking,ding2024reweight,jiang2026uncovering}---and obtains the neighboring window $\theta \in [0.952\pi ,\pi )$ by reweighting small deviations from $\theta =\pi $.}\BibitemShut {Stop}%
\bibitem [{\citenamefont {Wang}\ \emph {et~al.}(2026{\natexlab{e}})\citenamefont {Wang}, \citenamefont {Liu}, \citenamefont {Mao}, \citenamefont {Wang},\ and\ \citenamefont {Yan}}]{wang2026addressing}%
  \BibitemOpen
  \bibfield  {author} {\bibinfo {author} {\bibfnamefont {Z.}~\bibnamefont {Wang}}, \bibinfo {author} {\bibfnamefont {Z.}~\bibnamefont {Liu}}, \bibinfo {author} {\bibfnamefont {B.-B.}\ \bibnamefont {Mao}}, \bibinfo {author} {\bibfnamefont {Z.}~\bibnamefont {Wang}},\ and\ \bibinfo {author} {\bibfnamefont {Z.}~\bibnamefont {Yan}},\ }\bibfield  {title} {\bibinfo {title} {Addressing general measurements in quantum {Monte Carlo}},\ }\href@noop {} {\bibfield  {journal} {\bibinfo  {journal} {Nat. Commun.}\ }\textbf {\bibinfo {volume} {17}},\ \bibinfo {pages} {679} (\bibinfo {year} {2026}{\natexlab{e}})}\BibitemShut {NoStop}%
\bibitem [{\citenamefont {Song}\ \emph {et~al.}(2011)\citenamefont {Song}, \citenamefont {Laflorencie}, \citenamefont {Rachel},\ and\ \citenamefont {Le~Hur}}]{Song2011Entanglement}%
  \BibitemOpen
  \bibfield  {author} {\bibinfo {author} {\bibfnamefont {H.~F.}\ \bibnamefont {Song}}, \bibinfo {author} {\bibfnamefont {N.}~\bibnamefont {Laflorencie}}, \bibinfo {author} {\bibfnamefont {S.}~\bibnamefont {Rachel}},\ and\ \bibinfo {author} {\bibfnamefont {K.}~\bibnamefont {Le~Hur}},\ }\bibfield  {title} {\bibinfo {title} {Entanglement entropy of the two-dimensional {Heisenberg} antiferromagnet},\ }\href {https://doi.org/10.1103/PhysRevB.83.224410} {\bibfield  {journal} {\bibinfo  {journal} {Phys. Rev. B}\ }\textbf {\bibinfo {volume} {83}},\ \bibinfo {pages} {224410} (\bibinfo {year} {2011})}\BibitemShut {NoStop}%
\bibitem [{\citenamefont {Zhao}\ \emph {et~al.}(2025)\citenamefont {Zhao}, \citenamefont {Meng}, \citenamefont {Wang},\ and\ \citenamefont {Ma}}]{Zhao2025Scaling}%
  \BibitemOpen
  \bibfield  {author} {\bibinfo {author} {\bibfnamefont {J.}~\bibnamefont {Zhao}}, \bibinfo {author} {\bibfnamefont {Z.~Y.}\ \bibnamefont {Meng}}, \bibinfo {author} {\bibfnamefont {Y.-C.}\ \bibnamefont {Wang}},\ and\ \bibinfo {author} {\bibfnamefont {N.}~\bibnamefont {Ma}},\ }\bibfield  {title} {\bibinfo {title} {Scaling of disorder operator and entanglement entropy at easy-plane deconfined quantum criticalities},\ }\href {https://doi.org/10.1103/swvs-l34d} {\bibfield  {journal} {\bibinfo  {journal} {Phys. Rev. B}\ }\textbf {\bibinfo {volume} {112}},\ \bibinfo {pages} {094416} (\bibinfo {year} {2025})}\BibitemShut {NoStop}%
\bibitem [{\citenamefont {Wang}\ \emph {et~al.}(2024{\natexlab{b}})\citenamefont {Wang}, \citenamefont {Ning}, \citenamefont {Liu}, \citenamefont {Rong}, \citenamefont {Wang}, \citenamefont {Yan},\ and\ \citenamefont {Guo}}]{Wang2024Surface}%
  \BibitemOpen
  \bibfield  {author} {\bibinfo {author} {\bibfnamefont {Z.}~\bibnamefont {Wang}}, \bibinfo {author} {\bibfnamefont {S.-Q.}\ \bibnamefont {Ning}}, \bibinfo {author} {\bibfnamefont {Z.}~\bibnamefont {Liu}}, \bibinfo {author} {\bibfnamefont {J.}~\bibnamefont {Rong}}, \bibinfo {author} {\bibfnamefont {Y.-C.}\ \bibnamefont {Wang}}, \bibinfo {author} {\bibfnamefont {Z.}~\bibnamefont {Yan}},\ and\ \bibinfo {author} {\bibfnamefont {W.}~\bibnamefont {Guo}},\ }\bibfield  {title} {\bibinfo {title} {Surface phase transitions in a $(1+1)$-dimensional {$SU(2)_1$} conformal field theory boundary coupled to a $(2+1)$-dimensional {$Z_2$} bulk},\ }\href {https://doi.org/10.1103/PhysRevB.110.115122} {\bibfield  {journal} {\bibinfo  {journal} {Phys. Rev. B}\ }\textbf {\bibinfo {volume} {110}},\ \bibinfo {pages} {115122} (\bibinfo {year} {2024}{\natexlab{b}})}\BibitemShut {NoStop}%
\bibitem [{\citenamefont {Poland}\ \emph {et~al.}(2019)\citenamefont {Poland}, \citenamefont {Rychkov},\ and\ \citenamefont {Vichi}}]{Poland2019The}%
  \BibitemOpen
  \bibfield  {author} {\bibinfo {author} {\bibfnamefont {D.}~\bibnamefont {Poland}}, \bibinfo {author} {\bibfnamefont {S.}~\bibnamefont {Rychkov}},\ and\ \bibinfo {author} {\bibfnamefont {A.}~\bibnamefont {Vichi}},\ }\bibfield  {title} {\bibinfo {title} {The conformal bootstrap: Theory, numerical techniques, and applications},\ }\href {https://doi.org/10.1103/RevModPhys.91.015002} {\bibfield  {journal} {\bibinfo  {journal} {Rev. Mod. Phys.}\ }\textbf {\bibinfo {volume} {91}},\ \bibinfo {pages} {015002} (\bibinfo {year} {2019})}\BibitemShut {NoStop}%
\bibitem [{\citenamefont {Barredo}\ \emph {et~al.}(2015)\citenamefont {Barredo}, \citenamefont {Labuhn}, \citenamefont {Ravets}, \citenamefont {Lahaye}, \citenamefont {Browaeys},\ and\ \citenamefont {Adams}}]{Barredo2015Coherent}%
  \BibitemOpen
  \bibfield  {author} {\bibinfo {author} {\bibfnamefont {D.}~\bibnamefont {Barredo}}, \bibinfo {author} {\bibfnamefont {H.}~\bibnamefont {Labuhn}}, \bibinfo {author} {\bibfnamefont {S.}~\bibnamefont {Ravets}}, \bibinfo {author} {\bibfnamefont {T.}~\bibnamefont {Lahaye}}, \bibinfo {author} {\bibfnamefont {A.}~\bibnamefont {Browaeys}},\ and\ \bibinfo {author} {\bibfnamefont {C.~S.}\ \bibnamefont {Adams}},\ }\bibfield  {title} {\bibinfo {title} {Coherent excitation transfer in a spin chain of three {Rydberg} atoms},\ }\href {https://doi.org/10.1103/PhysRevLett.114.113002} {\bibfield  {journal} {\bibinfo  {journal} {Phys. Rev. Lett.}\ }\textbf {\bibinfo {volume} {114}},\ \bibinfo {pages} {113002} (\bibinfo {year} {2015})}\BibitemShut {NoStop}%
\bibitem [{\citenamefont {Franz}\ \emph {et~al.}(2024)\citenamefont {Franz}, \citenamefont {Geier}, \citenamefont {Hainaut}, \citenamefont {Braemer}, \citenamefont {Thaicharoen}, \citenamefont {Hornung}, \citenamefont {Braun}, \citenamefont {G{\"a}rttner}, \citenamefont {Z{\"u}rn},\ and\ \citenamefont {Weidem{\"u}ller}}]{Franz2024Observation}%
  \BibitemOpen
  \bibfield  {author} {\bibinfo {author} {\bibfnamefont {T.}~\bibnamefont {Franz}}, \bibinfo {author} {\bibfnamefont {S.}~\bibnamefont {Geier}}, \bibinfo {author} {\bibfnamefont {C.}~\bibnamefont {Hainaut}}, \bibinfo {author} {\bibfnamefont {A.}~\bibnamefont {Braemer}}, \bibinfo {author} {\bibfnamefont {N.}~\bibnamefont {Thaicharoen}}, \bibinfo {author} {\bibfnamefont {M.}~\bibnamefont {Hornung}}, \bibinfo {author} {\bibfnamefont {E.}~\bibnamefont {Braun}}, \bibinfo {author} {\bibfnamefont {M.}~\bibnamefont {G{\"a}rttner}}, \bibinfo {author} {\bibfnamefont {G.}~\bibnamefont {Z{\"u}rn}},\ and\ \bibinfo {author} {\bibfnamefont {M.}~\bibnamefont {Weidem{\"u}ller}},\ }\bibfield  {title} {\bibinfo {title} {Observation of anisotropy-independent magnetization dynamics in spatially disordered {Heisenberg} spin systems},\ }\href {https://doi.org/10.1103/PhysRevResearch.6.033131} {\bibfield  {journal} {\bibinfo  {journal} {Phys. Rev. Res.}\ }\textbf {\bibinfo {volume} {6}},\ \bibinfo {pages} {033131} (\bibinfo {year}
  {2024})}\BibitemShut {NoStop}%
\bibitem [{\citenamefont {Signoles}\ \emph {et~al.}(2021)\citenamefont {Signoles}, \citenamefont {Franz}, \citenamefont {Ferracini~Alves}, \citenamefont {G{\"a}rttner}, \citenamefont {Whitlock}, \citenamefont {Z{\"u}rn},\ and\ \citenamefont {Weidem{\"u}ller}}]{Signoles2021Glassy}%
  \BibitemOpen
  \bibfield  {author} {\bibinfo {author} {\bibfnamefont {A.}~\bibnamefont {Signoles}}, \bibinfo {author} {\bibfnamefont {T.}~\bibnamefont {Franz}}, \bibinfo {author} {\bibfnamefont {R.}~\bibnamefont {Ferracini~Alves}}, \bibinfo {author} {\bibfnamefont {M.}~\bibnamefont {G{\"a}rttner}}, \bibinfo {author} {\bibfnamefont {S.}~\bibnamefont {Whitlock}}, \bibinfo {author} {\bibfnamefont {G.}~\bibnamefont {Z{\"u}rn}},\ and\ \bibinfo {author} {\bibfnamefont {M.}~\bibnamefont {Weidem{\"u}ller}},\ }\bibfield  {title} {\bibinfo {title} {Glassy dynamics in a disordered {Heisenberg} quantum spin system},\ }\href {https://doi.org/10.1103/PhysRevX.11.011011} {\bibfield  {journal} {\bibinfo  {journal} {Phys. Rev. X}\ }\textbf {\bibinfo {volume} {11}},\ \bibinfo {pages} {011011} (\bibinfo {year} {2021})}\BibitemShut {NoStop}%
\bibitem [{\citenamefont {Braemer}\ \emph {et~al.}(2022)\citenamefont {Braemer}, \citenamefont {Franz}, \citenamefont {Weidem{\"u}ller},\ and\ \citenamefont {G{\"a}rttner}}]{Braemer2022Pair}%
  \BibitemOpen
  \bibfield  {author} {\bibinfo {author} {\bibfnamefont {A.}~\bibnamefont {Braemer}}, \bibinfo {author} {\bibfnamefont {T.}~\bibnamefont {Franz}}, \bibinfo {author} {\bibfnamefont {M.}~\bibnamefont {Weidem{\"u}ller}},\ and\ \bibinfo {author} {\bibfnamefont {M.}~\bibnamefont {G{\"a}rttner}},\ }\bibfield  {title} {\bibinfo {title} {Pair localization in dipolar systems with tunable positional disorder},\ }\href {https://doi.org/10.1103/PhysRevB.106.134212} {\bibfield  {journal} {\bibinfo  {journal} {Phys. Rev. B}\ }\textbf {\bibinfo {volume} {106}},\ \bibinfo {pages} {134212} (\bibinfo {year} {2022})}\BibitemShut {NoStop}%
\bibitem [{\citenamefont {M{\"o}gerle}\ \emph {et~al.}(2025)\citenamefont {M{\"o}gerle}, \citenamefont {Brechtelsbauer}, \citenamefont {Gea-Caballero}, \citenamefont {Prior}, \citenamefont {Emperauger}, \citenamefont {Bornet}, \citenamefont {Chen}, \citenamefont {Lahaye}, \citenamefont {Browaeys},\ and\ \citenamefont {B{\"u}chler}}]{Mogerle2025Spin}%
  \BibitemOpen
  \bibfield  {author} {\bibinfo {author} {\bibfnamefont {J.}~\bibnamefont {M{\"o}gerle}}, \bibinfo {author} {\bibfnamefont {K.}~\bibnamefont {Brechtelsbauer}}, \bibinfo {author} {\bibfnamefont {A.~T.}\ \bibnamefont {Gea-Caballero}}, \bibinfo {author} {\bibfnamefont {J.}~\bibnamefont {Prior}}, \bibinfo {author} {\bibfnamefont {G.}~\bibnamefont {Emperauger}}, \bibinfo {author} {\bibfnamefont {G.}~\bibnamefont {Bornet}}, \bibinfo {author} {\bibfnamefont {C.}~\bibnamefont {Chen}}, \bibinfo {author} {\bibfnamefont {T.}~\bibnamefont {Lahaye}}, \bibinfo {author} {\bibfnamefont {A.}~\bibnamefont {Browaeys}},\ and\ \bibinfo {author} {\bibfnamefont {H.~P.}\ \bibnamefont {B{\"u}chler}},\ }\bibfield  {title} {\bibinfo {title} {Spin-1 {Haldane} phase in a chain of {Rydberg} atoms},\ }\href {https://doi.org/10.1103/PRXQuantum.6.020332} {\bibfield  {journal} {\bibinfo  {journal} {PRX Quantum}\ }\textbf {\bibinfo {volume} {6}},\ \bibinfo {pages} {020332} (\bibinfo {year} {2025})}\BibitemShut {NoStop}%
\bibitem [{\citenamefont {Weber}\ \emph {et~al.}(2017)\citenamefont {Weber}, \citenamefont {Tresp}, \citenamefont {Menke}, \citenamefont {Urvoy}, \citenamefont {Firstenberg}, \citenamefont {B{\"u}chler},\ and\ \citenamefont {Hofferberth}}]{Weber2017Calculation}%
  \BibitemOpen
  \bibfield  {author} {\bibinfo {author} {\bibfnamefont {S.}~\bibnamefont {Weber}}, \bibinfo {author} {\bibfnamefont {C.}~\bibnamefont {Tresp}}, \bibinfo {author} {\bibfnamefont {H.}~\bibnamefont {Menke}}, \bibinfo {author} {\bibfnamefont {A.}~\bibnamefont {Urvoy}}, \bibinfo {author} {\bibfnamefont {O.}~\bibnamefont {Firstenberg}}, \bibinfo {author} {\bibfnamefont {H.~P.}\ \bibnamefont {B{\"u}chler}},\ and\ \bibinfo {author} {\bibfnamefont {S.}~\bibnamefont {Hofferberth}},\ }\bibfield  {title} {\bibinfo {title} {Calculation of {Rydberg} interaction potentials},\ }\href {https://doi.org/10.1088/1361-6455/aa743a} {\bibfield  {journal} {\bibinfo  {journal} {J. Phys. B: At. Mol. Opt. Phys.}\ }\textbf {\bibinfo {volume} {50}},\ \bibinfo {pages} {133001} (\bibinfo {year} {2017})}\BibitemShut {NoStop}%
\bibitem [{\citenamefont {Bornet}\ \emph {et~al.}(2024)\citenamefont {Bornet}, \citenamefont {Emperauger}, \citenamefont {Chen}, \citenamefont {Machado}, \citenamefont {Chern}, \citenamefont {Leclerc}, \citenamefont {G{\'e}ly}, \citenamefont {Chew}, \citenamefont {Barredo}, \citenamefont {Lahaye}, \citenamefont {Yao},\ and\ \citenamefont {Browaeys}}]{Bornet2024Enhancing}%
  \BibitemOpen
  \bibfield  {author} {\bibinfo {author} {\bibfnamefont {G.}~\bibnamefont {Bornet}}, \bibinfo {author} {\bibfnamefont {G.}~\bibnamefont {Emperauger}}, \bibinfo {author} {\bibfnamefont {C.}~\bibnamefont {Chen}}, \bibinfo {author} {\bibfnamefont {F.}~\bibnamefont {Machado}}, \bibinfo {author} {\bibfnamefont {S.}~\bibnamefont {Chern}}, \bibinfo {author} {\bibfnamefont {L.}~\bibnamefont {Leclerc}}, \bibinfo {author} {\bibfnamefont {B.}~\bibnamefont {G{\'e}ly}}, \bibinfo {author} {\bibfnamefont {Y.~T.}\ \bibnamefont {Chew}}, \bibinfo {author} {\bibfnamefont {D.}~\bibnamefont {Barredo}}, \bibinfo {author} {\bibfnamefont {T.}~\bibnamefont {Lahaye}}, \bibinfo {author} {\bibfnamefont {N.~Y.}\ \bibnamefont {Yao}},\ and\ \bibinfo {author} {\bibfnamefont {A.}~\bibnamefont {Browaeys}},\ }\bibfield  {title} {\bibinfo {title} {Enhancing a many-body dipolar {Rydberg} tweezer array with arbitrary local controls},\ }\href {https://doi.org/10.1103/PhysRevLett.132.263601} {\bibfield  {journal} {\bibinfo  {journal} {Phys. Rev.
  Lett.}\ }\textbf {\bibinfo {volume} {132}},\ \bibinfo {pages} {263601} (\bibinfo {year} {2024})}\BibitemShut {NoStop}%
\bibitem [{\citenamefont {Emperauger}\ \emph {et~al.}(2025{\natexlab{b}})\citenamefont {Emperauger}, \citenamefont {Qiao}, \citenamefont {Chen}, \citenamefont {Caleca}, \citenamefont {Bocini}, \citenamefont {Bintz}, \citenamefont {Bornet}, \citenamefont {Martin}, \citenamefont {G{\'e}ly}, \citenamefont {Klein}, \citenamefont {Barredo}, \citenamefont {Chatterjee}, \citenamefont {Yao}, \citenamefont {Mezzacapo}, \citenamefont {Lahaye}, \citenamefont {Roscilde},\ and\ \citenamefont {Browaeys}}]{Emperauger2025Tomonaga}%
  \BibitemOpen
  \bibfield  {author} {\bibinfo {author} {\bibfnamefont {G.}~\bibnamefont {Emperauger}}, \bibinfo {author} {\bibfnamefont {M.}~\bibnamefont {Qiao}}, \bibinfo {author} {\bibfnamefont {C.}~\bibnamefont {Chen}}, \bibinfo {author} {\bibfnamefont {F.}~\bibnamefont {Caleca}}, \bibinfo {author} {\bibfnamefont {S.}~\bibnamefont {Bocini}}, \bibinfo {author} {\bibfnamefont {M.}~\bibnamefont {Bintz}}, \bibinfo {author} {\bibfnamefont {G.}~\bibnamefont {Bornet}}, \bibinfo {author} {\bibfnamefont {R.}~\bibnamefont {Martin}}, \bibinfo {author} {\bibfnamefont {B.}~\bibnamefont {G{\'e}ly}}, \bibinfo {author} {\bibfnamefont {L.}~\bibnamefont {Klein}}, \bibinfo {author} {\bibfnamefont {D.}~\bibnamefont {Barredo}}, \bibinfo {author} {\bibfnamefont {S.}~\bibnamefont {Chatterjee}}, \bibinfo {author} {\bibfnamefont {N.~Y.}\ \bibnamefont {Yao}}, \bibinfo {author} {\bibfnamefont {F.}~\bibnamefont {Mezzacapo}}, \bibinfo {author} {\bibfnamefont {T.}~\bibnamefont {Lahaye}}, \bibinfo {author} {\bibfnamefont {T.}~\bibnamefont
  {Roscilde}},\ and\ \bibinfo {author} {\bibfnamefont {A.}~\bibnamefont {Browaeys}},\ }\bibfield  {title} {\bibinfo {title} {{Tomonaga-Luttinger} liquid behavior in a {Rydberg}-encoded spin chain},\ }\href {https://doi.org/10.1103/qfnp-6dpz} {\bibfield  {journal} {\bibinfo  {journal} {Phys. Rev. X}\ }\textbf {\bibinfo {volume} {15}},\ \bibinfo {pages} {031021} (\bibinfo {year} {2025}{\natexlab{b}})}\BibitemShut {NoStop}%
\bibitem [{\citenamefont {Chen}\ \emph {et~al.}(2023)\citenamefont {Chen}, \citenamefont {Bornet}, \citenamefont {Bintz}, \citenamefont {Emperauger}, \citenamefont {Leclerc}, \citenamefont {Liu}, \citenamefont {Scholl}, \citenamefont {Barredo}, \citenamefont {Hauschild}, \citenamefont {Chatterjee}, \citenamefont {Schuler}, \citenamefont {L{\"a}uchli}, \citenamefont {Zaletel}, \citenamefont {Lahaye}, \citenamefont {Yao},\ and\ \citenamefont {Browaeys}}]{Chen2023Continuous}%
  \BibitemOpen
  \bibfield  {author} {\bibinfo {author} {\bibfnamefont {C.}~\bibnamefont {Chen}}, \bibinfo {author} {\bibfnamefont {G.}~\bibnamefont {Bornet}}, \bibinfo {author} {\bibfnamefont {M.}~\bibnamefont {Bintz}}, \bibinfo {author} {\bibfnamefont {G.}~\bibnamefont {Emperauger}}, \bibinfo {author} {\bibfnamefont {L.}~\bibnamefont {Leclerc}}, \bibinfo {author} {\bibfnamefont {V.~S.}\ \bibnamefont {Liu}}, \bibinfo {author} {\bibfnamefont {P.}~\bibnamefont {Scholl}}, \bibinfo {author} {\bibfnamefont {D.}~\bibnamefont {Barredo}}, \bibinfo {author} {\bibfnamefont {J.}~\bibnamefont {Hauschild}}, \bibinfo {author} {\bibfnamefont {S.}~\bibnamefont {Chatterjee}}, \bibinfo {author} {\bibfnamefont {M.}~\bibnamefont {Schuler}}, \bibinfo {author} {\bibfnamefont {A.~M.}\ \bibnamefont {L{\"a}uchli}}, \bibinfo {author} {\bibfnamefont {M.~P.}\ \bibnamefont {Zaletel}}, \bibinfo {author} {\bibfnamefont {T.}~\bibnamefont {Lahaye}}, \bibinfo {author} {\bibfnamefont {N.~Y.}\ \bibnamefont {Yao}},\ and\ \bibinfo {author} {\bibfnamefont
  {A.}~\bibnamefont {Browaeys}},\ }\bibfield  {title} {\bibinfo {title} {Continuous symmetry breaking in a two-dimensional {Rydberg} array},\ }\href {https://doi.org/10.1038/s41586-023-05859-2} {\bibfield  {journal} {\bibinfo  {journal} {Nature}\ }\textbf {\bibinfo {volume} {616}},\ \bibinfo {pages} {691} (\bibinfo {year} {2023})}\BibitemShut {NoStop}%
\bibitem [{\citenamefont {Homeier}\ \emph {et~al.}(2025)\citenamefont {Homeier}, \citenamefont {Hollerith}, \citenamefont {Geier}, \citenamefont {Chiu}, \citenamefont {Browaeys},\ and\ \citenamefont {Pollet}}]{Homeier2025Supersolidity}%
  \BibitemOpen
  \bibfield  {author} {\bibinfo {author} {\bibfnamefont {L.}~\bibnamefont {Homeier}}, \bibinfo {author} {\bibfnamefont {S.}~\bibnamefont {Hollerith}}, \bibinfo {author} {\bibfnamefont {S.}~\bibnamefont {Geier}}, \bibinfo {author} {\bibfnamefont {N.-C.}\ \bibnamefont {Chiu}}, \bibinfo {author} {\bibfnamefont {A.}~\bibnamefont {Browaeys}},\ and\ \bibinfo {author} {\bibfnamefont {L.}~\bibnamefont {Pollet}},\ }\bibfield  {title} {\bibinfo {title} {Supersolidity in {Rydberg} tweezer arrays},\ }\href {https://doi.org/10.1103/PhysRevA.111.L011305} {\bibfield  {journal} {\bibinfo  {journal} {Phys. Rev. A}\ }\textbf {\bibinfo {volume} {111}},\ \bibinfo {pages} {L011305} (\bibinfo {year} {2025})}\BibitemShut {NoStop}%
\bibitem [{\citenamefont {Mukherjee}\ \emph {et~al.}(2026)\citenamefont {Mukherjee}, \citenamefont {Barghathi}, \citenamefont {Del~Maestro},\ and\ \citenamefont {Mukherjee}}]{Mukherjee2026Quantum}%
  \BibitemOpen
  \bibfield  {author} {\bibinfo {author} {\bibfnamefont {K.}~\bibnamefont {Mukherjee}}, \bibinfo {author} {\bibfnamefont {H.}~\bibnamefont {Barghathi}}, \bibinfo {author} {\bibfnamefont {A.}~\bibnamefont {Del~Maestro}},\ and\ \bibinfo {author} {\bibfnamefont {R.}~\bibnamefont {Mukherjee}},\ }\bibfield  {title} {\bibinfo {title} {Quantum simulation of {Motzkin} spin chains with {Rydberg} atoms},\ }\href {https://doi.org/10.1103/ph91-6pg2} {\bibfield  {journal} {\bibinfo  {journal} {Phys. Rev. Lett.}\ }\textbf {\bibinfo {volume} {137}},\ \bibinfo {pages} {150601} (\bibinfo {year} {2026})}\BibitemShut {NoStop}%
\bibitem [{\citenamefont {Tang}\ \emph {et~al.}(2013)\citenamefont {Tang}, \citenamefont {Khatami},\ and\ \citenamefont {Rigol}}]{Tang2013Short}%
  \BibitemOpen
  \bibfield  {author} {\bibinfo {author} {\bibfnamefont {B.}~\bibnamefont {Tang}}, \bibinfo {author} {\bibfnamefont {E.}~\bibnamefont {Khatami}},\ and\ \bibinfo {author} {\bibfnamefont {M.}~\bibnamefont {Rigol}},\ }\bibfield  {title} {\bibinfo {title} {A short introduction to numerical linked-cluster expansions},\ }\href {https://doi.org/10.1016/j.cpc.2012.10.008} {\bibfield  {journal} {\bibinfo  {journal} {Comput. Phys. Commun.}\ }\textbf {\bibinfo {volume} {184}},\ \bibinfo {pages} {557} (\bibinfo {year} {2013})}\BibitemShut {NoStop}%
\bibitem [{\citenamefont {Friedli}\ and\ \citenamefont {Velenik}(2017)}]{Friedli2017Statistical}%
  \BibitemOpen
  \bibfield  {author} {\bibinfo {author} {\bibfnamefont {S.}~\bibnamefont {Friedli}}\ and\ \bibinfo {author} {\bibfnamefont {Y.}~\bibnamefont {Velenik}},\ }\href@noop {} {\emph {\bibinfo {title} {Statistical Mechanics of Lattice Systems: A Concrete Mathematical Introduction}}}\ (\bibinfo  {publisher} {Cambridge University Press},\ \bibinfo {year} {2017})\BibitemShut {NoStop}%
\bibitem [{\citenamefont {Zhao}\ \emph {et~al.}(2022)\citenamefont {Zhao}, \citenamefont {Chen}, \citenamefont {Wang}, \citenamefont {Yan}, \citenamefont {Cheng},\ and\ \citenamefont {Meng}}]{Zhao2022Measuring}%
  \BibitemOpen
  \bibfield  {author} {\bibinfo {author} {\bibfnamefont {J.}~\bibnamefont {Zhao}}, \bibinfo {author} {\bibfnamefont {B.-B.}\ \bibnamefont {Chen}}, \bibinfo {author} {\bibfnamefont {Y.-C.}\ \bibnamefont {Wang}}, \bibinfo {author} {\bibfnamefont {Z.}~\bibnamefont {Yan}}, \bibinfo {author} {\bibfnamefont {M.}~\bibnamefont {Cheng}},\ and\ \bibinfo {author} {\bibfnamefont {Z.~Y.}\ \bibnamefont {Meng}},\ }\bibfield  {title} {\bibinfo {title} {Measuring {R\'enyi} entanglement entropy with high efficiency and precision in quantum {Monte Carlo} simulations},\ }\href {https://doi.org/10.1038/s41535-022-00476-0} {\bibfield  {journal} {\bibinfo  {journal} {npj Quantum Mater.}\ }\textbf {\bibinfo {volume} {7}},\ \bibinfo {pages} {69} (\bibinfo {year} {2022})}\BibitemShut {NoStop}%
\bibitem [{\citenamefont {Herdman}\ \emph {et~al.}(2014)\citenamefont {Herdman}, \citenamefont {Inglis}, \citenamefont {Roy}, \citenamefont {Melko},\ and\ \citenamefont {Del~Maestro}}]{herdman2014path}%
  \BibitemOpen
  \bibfield  {author} {\bibinfo {author} {\bibfnamefont {C.~M.}\ \bibnamefont {Herdman}}, \bibinfo {author} {\bibfnamefont {S.}~\bibnamefont {Inglis}}, \bibinfo {author} {\bibfnamefont {P.-N.}\ \bibnamefont {Roy}}, \bibinfo {author} {\bibfnamefont {R.~G.}\ \bibnamefont {Melko}},\ and\ \bibinfo {author} {\bibfnamefont {A.}~\bibnamefont {Del~Maestro}},\ }\bibfield  {title} {\bibinfo {title} {Path-integral {Monte Carlo} method for {R{\'e}nyi} entanglement entropies},\ }\href@noop {} {\bibfield  {journal} {\bibinfo  {journal} {Phys. Rev. E}\ }\textbf {\bibinfo {volume} {90}},\ \bibinfo {pages} {013308} (\bibinfo {year} {2014})}\BibitemShut {NoStop}%
\bibitem [{\citenamefont {Luitz}\ \emph {et~al.}(2014)\citenamefont {Luitz}, \citenamefont {Plat}, \citenamefont {Laflorencie},\ and\ \citenamefont {Alet}}]{luitz2014improving}%
  \BibitemOpen
  \bibfield  {author} {\bibinfo {author} {\bibfnamefont {D.~J.}\ \bibnamefont {Luitz}}, \bibinfo {author} {\bibfnamefont {X.}~\bibnamefont {Plat}}, \bibinfo {author} {\bibfnamefont {N.}~\bibnamefont {Laflorencie}},\ and\ \bibinfo {author} {\bibfnamefont {F.}~\bibnamefont {Alet}},\ }\bibfield  {title} {\bibinfo {title} {Improving entanglement and thermodynamic {R{\'e}nyi} entropy measurements in quantum {Monte Carlo}},\ }\href@noop {} {\bibfield  {journal} {\bibinfo  {journal} {Phys. Rev. B}\ }\textbf {\bibinfo {volume} {90}},\ \bibinfo {pages} {125105} (\bibinfo {year} {2014})}\BibitemShut {NoStop}%
\bibitem [{\citenamefont {D'Emidio}(2020)}]{d2020entanglement}%
  \BibitemOpen
  \bibfield  {author} {\bibinfo {author} {\bibfnamefont {J.}~\bibnamefont {D'Emidio}},\ }\bibfield  {title} {\bibinfo {title} {Entanglement entropy from nonequilibrium work},\ }\href@noop {} {\bibfield  {journal} {\bibinfo  {journal} {Phys. Rev. Lett.}\ }\textbf {\bibinfo {volume} {124}},\ \bibinfo {pages} {110602} (\bibinfo {year} {2020})}\BibitemShut {NoStop}%
\bibitem [{\citenamefont {Wang}\ \emph {et~al.}(2025{\natexlab{b}})\citenamefont {Wang}, \citenamefont {Wang}, \citenamefont {Ding}, \citenamefont {Mao},\ and\ \citenamefont {Yan}}]{wang2025bipartite}%
  \BibitemOpen
  \bibfield  {author} {\bibinfo {author} {\bibfnamefont {Z.}~\bibnamefont {Wang}}, \bibinfo {author} {\bibfnamefont {Z.}~\bibnamefont {Wang}}, \bibinfo {author} {\bibfnamefont {Y.-M.}\ \bibnamefont {Ding}}, \bibinfo {author} {\bibfnamefont {B.-B.}\ \bibnamefont {Mao}},\ and\ \bibinfo {author} {\bibfnamefont {Z.}~\bibnamefont {Yan}},\ }\bibfield  {title} {\bibinfo {title} {Bipartite reweight-annealing algorithm of quantum {Monte Carlo} to extract large-scale data of entanglement entropy and its derivative},\ }\href@noop {} {\bibfield  {journal} {\bibinfo  {journal} {Nat. Commun.}\ }\textbf {\bibinfo {volume} {16}},\ \bibinfo {pages} {5880} (\bibinfo {year} {2025}{\natexlab{b}})}\BibitemShut {NoStop}%
\bibitem [{\citenamefont {Ding}\ \emph {et~al.}(2025)\citenamefont {Ding}, \citenamefont {Tang}, \citenamefont {Wang}, \citenamefont {Wang}, \citenamefont {Mao},\ and\ \citenamefont {Yan}}]{ding2025tracking}%
  \BibitemOpen
  \bibfield  {author} {\bibinfo {author} {\bibfnamefont {Y.-M.}\ \bibnamefont {Ding}}, \bibinfo {author} {\bibfnamefont {Y.}~\bibnamefont {Tang}}, \bibinfo {author} {\bibfnamefont {Z.}~\bibnamefont {Wang}}, \bibinfo {author} {\bibfnamefont {Z.}~\bibnamefont {Wang}}, \bibinfo {author} {\bibfnamefont {B.-B.}\ \bibnamefont {Mao}},\ and\ \bibinfo {author} {\bibfnamefont {Z.}~\bibnamefont {Yan}},\ }\bibfield  {title} {\bibinfo {title} {Tracking the variation of entanglement {R{\'e}nyi} negativity: A quantum {Monte Carlo} study},\ }\href@noop {} {\bibfield  {journal} {\bibinfo  {journal} {Phys. Rev. B}\ }\textbf {\bibinfo {volume} {111}},\ \bibinfo {pages} {L241108} (\bibinfo {year} {2025})}\BibitemShut {NoStop}%
\bibitem [{\citenamefont {Ding}\ \emph {et~al.}(2024)\citenamefont {Ding}, \citenamefont {Sun}, \citenamefont {Ma}, \citenamefont {Pan}, \citenamefont {Cheng},\ and\ \citenamefont {Yan}}]{ding2024reweight}%
  \BibitemOpen
  \bibfield  {author} {\bibinfo {author} {\bibfnamefont {Y.-M.}\ \bibnamefont {Ding}}, \bibinfo {author} {\bibfnamefont {J.-S.}\ \bibnamefont {Sun}}, \bibinfo {author} {\bibfnamefont {N.}~\bibnamefont {Ma}}, \bibinfo {author} {\bibfnamefont {G.}~\bibnamefont {Pan}}, \bibinfo {author} {\bibfnamefont {C.}~\bibnamefont {Cheng}},\ and\ \bibinfo {author} {\bibfnamefont {Z.}~\bibnamefont {Yan}},\ }\bibfield  {title} {\bibinfo {title} {Reweight-annealing method for evaluating the partition function via quantum {Monte Carlo} calculations},\ }\href@noop {} {\bibfield  {journal} {\bibinfo  {journal} {Phys. Rev. B}\ }\textbf {\bibinfo {volume} {110}},\ \bibinfo {pages} {165152} (\bibinfo {year} {2024})}\BibitemShut {NoStop}%
\bibitem [{\citenamefont {Jiang}\ \emph {et~al.}(2026)\citenamefont {Jiang}, \citenamefont {Pan}, \citenamefont {Wang}, \citenamefont {Mao}, \citenamefont {Shen},\ and\ \citenamefont {Yan}}]{jiang2026uncovering}%
  \BibitemOpen
  \bibfield  {author} {\bibinfo {author} {\bibfnamefont {W.}~\bibnamefont {Jiang}}, \bibinfo {author} {\bibfnamefont {G.}~\bibnamefont {Pan}}, \bibinfo {author} {\bibfnamefont {Z.}~\bibnamefont {Wang}}, \bibinfo {author} {\bibfnamefont {B.-B.}\ \bibnamefont {Mao}}, \bibinfo {author} {\bibfnamefont {H.}~\bibnamefont {Shen}},\ and\ \bibinfo {author} {\bibfnamefont {Z.}~\bibnamefont {Yan}},\ }\bibfield  {title} {\bibinfo {title} {Uncovering entanglement entropy near {Gross-Neveu} criticality by a high-efficiency fermionic quantum {Monte Carlo} scanning},\ }\href@noop {} {\bibfield  {journal} {\bibinfo  {journal} {Commun. Phys.}\ }\textbf {\bibinfo {volume} {9}},\ \bibinfo {pages} {258} (\bibinfo {year} {2026})}\BibitemShut {NoStop}%
\end{thebibliography}%

\end{document}